\documentclass[12pt]{article}
\usepackage{amsmath,amssymb,cite,float,latexsym,color,graphicx,caption,hyperref,mathtools,scalerel,comment}
\usepackage{tikz}
\usetikzlibrary{decorations.markings, arrows.meta}
\numberwithin{equation}{section}
\newcommand{\mO}{{\mathcal O}}
\newcommand{\N}{{\mathcal N}}
\renewcommand{\tfrac}[2]{{\textstyle{\frac{#1}{#2}}}}
 
\newcommand{\beq}{\begin{equation}}
\newcommand{\be}{\begin{equation}}
\newcommand{\ee}{\end{equation}}
\newcommand{\bea}{\begin{eqnarray}}
\newcommand{\eea}{\end{eqnarray}}

\newcommand{\pa}{\partial}
\newcommand{\pab}{\bar{\partial}}

\newcommand{\nn}{\nonumber}

\newcommand{\ti}[1]{\tilde{#1}}

\newcommand{\zb}{\bar{z}}

\newcommand{\bv}{\bar{v}}

\newcommand{\qb}{\bar{q}}
\newcommand{\hti}{\tilde{h}}
\newcommand{\pt}{\tilde{p}}

\newcommand{\vs}[1]{\vspace{#1pt}}
\newcommand{\hs}[1]{\hspace{#1pt}}

\begin{document}
\begin{titlepage}
\thispagestyle{empty}
\begin{center}

\hfill \\
\hfill \\
\vskip 0.75in
{\Large 
{\bf Structure Constant Deformation in \\[10pt]Symmetric Product Orbifold
Conformal Field Theories}
}\\

\vskip 0.4in

{\large Giorgio Belleri${}^{a}$, Benjamin A. Burrington${}^{b}$, and Ida G.~Zadeh${}^{a}$
}\\
\vskip 4mm

${}^{a}$
{\it Mathematical Sciences and STAG Research Centre, University of Southampton, Highfield, Southampton SO17 1BJ, U.K.} \vskip 1mm
${}^{b}$
{\it Department of Physics and Astronomy, Hofstra University, Hempstead, NY 11549, USA} \vskip 1mm
\end{center}

\vskip 0.35in

\begin{center} {\bf Abstract } \end{center}
We consider conformal perturbation theory in $S_N$ orbifold CFTs at large $N$ using covering space techniques.  We focus on changes to structure constants to first order in coupling constant $\lambda$, and consider cases where the deformation operator is in a single-cycle twist sector.  Structure constant deformations can be computed via an integrated 4-point function, which reduces to an integration over the cross ratio $\zeta$, suitably regulated.  In the examples studied here we find that the cross ratio may be written as a function $\zeta(v)$ of a covering map parameter $v$, and integrating over $v$ simplifies the computation substantially.  We first consider an infinite class of examples from the D1-D5 CFT where the 4-point function has group theoretically limited crossing channels.  This simplification allows for a fully analytic treatment of the integrals which give the perturbed structure constant.  We proceed with one other example from the D1-D5 CFT, showing how a hybrid analytic/numeric technique can be used to find the perturbed structure constants in cases without the group theoretic simplification. 
\vfill

\noindent December 17, 2026 

\end{titlepage}

\setcounter{page}{1}
\setcounter{tocdepth}{2}

\tableofcontents

\section{Introduction}

Conformal perturbation theory has proven to be an important method to explore the moduli space of holographic conformal field theories (CFTs). In the context of the AdS$_3$/CFT$_2$ holographic correspondence, conformal perturbation theory has been performed at different points in the moduli space which describe the dual spacetime CFT and the string theory sides of the duality, and has led to novel results about the spectrum, anomalous dimensions, correlation functions, and integrable structure of the dual theories \cite{Gava:2002xb,Pakman:2009mi,Avery:2010er, Avery:2010hs,Gaberdiel:2013jpa,Carson:2014yxa,Berenstein:2014cia,Carson:2014ena,Burrington:2014yia,Gaberdiel:2015uca,Carson:2015ohj,Carson:2016uwf,Bashmakov:2017rko,Eberhardt:2021vsx,Apolo:2022fya,Apolo:2022pbq,Fiset:2022erp,Hikida:2023jyc,Gaberdiel:2023lco,Frolov:2023pjw,Yu:2024kxr,Gaberdiel:2024nge,Gaberdiel:2024dfw,Fabri:2025rok,Yu:2025qnw,Gaberdiel:2025smz}. These results go beyond matching the quantities which are protected by supersymmetry \cite{Gaberdiel:2007vu,Dabholkar:2007ey,Taylor:2007hs,Dei:2019osr,Dei:2022pkr,Gaberdiel:2022oeu}, and provide non-trivial perturbative checks of various incarnations of the AdS$_3$/CFT$_2$ correspondence. The majority of the perturbative analysis has focused on the changes to the 2-point functions, namely the anomalous conformal dimensions of the fields in the theory under consideration. Much less work has been done on the perturbation of the 3-point functions, namely changes to the structure constants, partly due to technical difficulties associated with evaluating the integrals involved -- see \cite{Behan:2017mwi,Lima:2020boh,Lima:2020nnx,Lima:2020kek,Eberhardt:2021vsx,Apolo:2022pbq} for some results in 2 dimensions and \cite{Bzowski:2012ih} in higher dimensions. It remains an important task to systematically analyze dynamical properties of the CFTs along the paths in the moduli space which connect different descriptions in the duality. The purpose of this paper is indeed to perform a systematic analysis of changes to the structure constants at the first order in conformal perturbation theory in holographic CFTs appearing in the AdS$_3$/CFT$_2$ correspondence.

Even though computing perturbation terms along a generic path in a given moduli space becomes a difficult task at higher orders, already performing the first few orders of perturbation makes possible to obtain key information about the kinetic and dynamic properties of generic unknown CFTs in this space, and about the geometric properties of the moduli space itself \cite{Cardy:1987vr,Kutasov:1988xb,Dijkgraaf:1987jt,Yang:1988bi,Hassan:1992gi,Eberle:2001jq,Chaudhuri:1988qb,Ranganathan:1992nb,Ranganathan:1993vj,Gaberdiel:2008fn,Keller:2019suk,Keller:2019yrr,Benjamin:2020flm,Keller:2023ssv}. Rather than considering generic CFTs and their moduli spaces, symmetric product orbifold CFTs offer an interesting middle ground, where enough computational power remains from the seed theory, but enough complexity emerges after orbifolding.  Further, symmetric product orbifold of certain non-linear sigma-models are believed to be in the moduli space of various string theory setups used in the AdS$_3$/CFT$_2$ correspondence \cite{Maldacena:1997re,Giveon:1998ns,Seiberg:1999xz,Aharony:1999ti,Larsen:1999uk,Jevicki:1998bm,David:2002wn,Gukov:2004ym,Gaberdiel:2010pz,Gaberdiel:2012uj,Gaberdiel:2013vva,Gaberdiel:2014cha,Belin:2014fna,Eberhardt:2017pty,Gaberdiel:2018rqv,Giribet:2018ada,Eberhardt:2018ouy,Belin:2019rba,Eberhardt:2019ywk,Li:2019qzx,Belin:2020nmp,Eberhardt:2020bgq}. Conformal perturbation of the symmetric product orbifold CFT has uncovered aspects of operator mixing and lifting of the states as one deforms away from the orbifold point towards the string theory description \cite{Burrington:2012yq,Burrington:2017jhh,Hampton:2018ygz,Guo:2019ady,Lima:2020boh,Guo:2020gxm,Lima:2020kek,Lima:2021wrz,Benjamin:2021zkn,Guo:2022and,Guo:2022ifr,Hughes:2023apl,Hughes:2023fot}.

Conformal perturbation theory has also revealed a new, and somewhat surprising, aspect of the already well-known symmetric product orbifold CFT of $T^4$: it turns out that not all the states that are expected to acquire anomalous dimensions away from the orbifold point do so \cite{Benjamin:2021zkn,Bintanja:2026uwk}. More concretely, some 1/4-BPS states in the short representations of the contracted large $\N=4$ superconformal algebra that {\it can} combine with other short representations to make long representations and get lifted, do not get lifted up to the second order in perturbation theory -- see also \cite{Giusto:2026rpl} for a similar observation in K3 CFTs. It is therefore important at this time to understand better properties of 1/4-BPS states, in particular the behaviour of their structure constants under deformation. The methods developed in this paper provide the first step to perform this analysis and may help us to understand this puzzle.

\begin{figure}[ht]
\begin{center}
\begingroup%
  \makeatletter%
  \providecommand\color[2][]{%
    \errmessage{(Inkscape) Color is used for the text in Inkscape, but the package 'color.sty' is not loaded}%
    \renewcommand\color[2][]{}%
  }%
  \providecommand\transparent[1]{%
    \errmessage{(Inkscape) Transparency is used (non-zero) for the text in Inkscape, but the package 'transparent.sty' is not loaded}%
    \renewcommand\transparent[1]{}%
  }%
  \providecommand\rotatebox[2]{#2}%
  \newcommand*\fsize{\dimexpr\f@size pt\relax}%
  \newcommand*\lineheight[1]{\fontsize{\fsize}{#1\fsize}\selectfont}%
  \ifx\svgwidth\undefined%
    \setlength{\unitlength}{256.05648972bp}%
    \ifx\svgscale\undefined%
      \relax%
    \else%
      \setlength{\unitlength}{\unitlength * \real{\svgscale}}%
    \fi%
  \else%
    \setlength{\unitlength}{\svgwidth}%
  \fi%
  \global\let\svgwidth\undefined%
  \global\let\svgscale\undefined%
  \makeatother%
  \begin{picture}(1,0.33261303)%
    \lineheight{1}%
    \setlength\tabcolsep{0pt}%
    \put(0,0){\includegraphics[width=\unitlength,page=1]{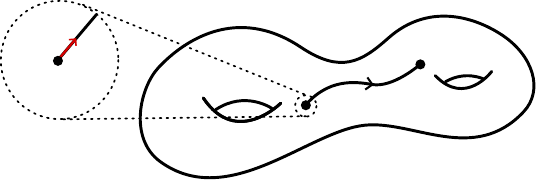}}%
    \put(0.57550591,0.02411402){\color[rgb]{0,0,0}\makebox(0,0)[lt]{\lineheight{1.25}\smash{\begin{tabular}[t]{l}$\mathcal{M}$\\\end{tabular}}}}%
    \put(0.12282547,0.20426236){\color[rgb]{1,0,0}\makebox(0,0)[lt]{\lineheight{1.25}\smash{\begin{tabular}[t]{l}$\lambda\mathcal{O}_D$\\\end{tabular}}}}%
  \end{picture}%
\endgroup%

\caption{The moduli space, with curve parameterized by $\lambda$, and the deformation operator $\mO_D$ applied at the base point to begin the curve.\label{ModuliSpaceFig}}
\end{center}
\end{figure}

In conformal perturbation theory, one considers a CFT with a moduli space, focusing on a specific curve along this moduli space parameterized by $\lambda$. Considering this curve near a given point, which we take to be $\lambda=0$, gives $\lambda$ as a perturbative parameter.  In the operator language, the deformation away from $\lambda=0$ is given by an exactly marginal operator with conformal dimensions $(h,\ti{h})=(1,1)$, which we call the deformation operator ${\mO_D}$.  See diagram \ref{ModuliSpaceFig}.

\vs{-15}
We consider a generic correlation function of quasi primary operators $\phi_i$ and expand in $\lambda$ to first order\vs{-5}
\be\vs{-5}\begin{split}\label{PertExpandPI}
\langle \phi_{1,\lambda}(z_1)\; \phi_{2,\lambda}(z_2)\; \cdots\; \phi_{\ell,\lambda}(z_{\ell}) \rangle_{\lambda} = \,
&\langle \phi_{1}(z_1)\; \phi_{2}(z_2)\; \cdots \;\phi_{\ell}(z_{\ell}) \rangle\\[2pt]
&\kern-8em+\lambda \Big(\langle \delta \phi_1(z_1)\; \phi_2(z_2)\; \cdots \;\phi_{\ell}(z_{\ell})\rangle + 
\langle \phi_1(z_1)\; \delta \phi_2(z_2) \;\cdots\; \phi_{\ell}(z_{\ell})\rangle+\cdots\Big)  \\
&\kern-8em-\lambda\int d^2z_D\; \langle \phi_1(z_1)\, \phi_2(z) \;\cdots\; \phi_{\ell}(z_{\ell})\;\mathcal{O}_D(z_D)\rangle  +O(\lambda^2)\ .
\end{split}\ee
The first term on the right hand size is the $0^{\rm th}$ order term, the first set of $O(\lambda)$ terms are possible counter terms for the operator insertions, and second $O(\lambda)$ term may be thought of as the perturbation to the action, when an action description is available. A crucial observation is that the integrated term\vs{-5}
\vs{-5}\be\label{PertIntgen}
-\lambda \int d^2z_D \langle \phi_1(z_1)\; \phi_2(z_2) \;\cdots\; \phi_{\ell}(z_{\ell})\;\mathcal{O}_D(z_D)\rangle\vs{-5}
\ee
must be regulated.  A common scheme is to use a hard-disk regulator, where disks with radius $\epsilon$ are excised around each fixed operator insertion $\phi_i(z_i)$.  One may then cancel the $\epsilon\!\rightarrow\!0$ divergences using the counter terms $\delta \phi_i$.  These counter terms were first constructed for the 2-point function using an approximation in \cite{Dijkgraaf:1987jt}, and are sufficient to regulate the perturbed 2-point functions only.  The exact counter terms have been worked out in \cite{Burrington:2023vei}, which are sufficient for any perturbed $\ell$-point function at first order in $\lambda$.

The most important perturbed $\ell$-point functions to consider are the perturbed 2-point function, which gives the change to the conformal dimensions \cite{Dijkgraaf:1987jt}, and the perturbed 3-point function, which gives the corrections to the structure constants of the theory and is the focus of the present work \cite{Behan:2017mwi,Burrington:2023vei}.  While the basic steps are similar in these two cases, there are some important differences.

We start with the 2-point function, which leads to the integrated 3-point function,  $\ell\!=\!2$ in \eqref{PertIntgen}.  One uses $sl(2)$ maps to map the operators $\phi_1$ and $\phi_2$ to $\infty$ and $0$, respectively.  Since the 3-point function has a known form, the integral \eqref{PertIntgen} in the $\ell\!=\!2$ case has a known form, and we perform the $sl(2)$ transformation as a change of integration variable.  Through this change of variables, we must track the $\epsilon$ excisions in the original $z_D$ coordinate to the new coordinate, and these provide the new bounds of integration.  In this case, the new domain of integration is approximately an annulus.  Performing the integral, and then taking the limit $\epsilon\!\rightarrow\!0$, one extracts the $\ln(\epsilon)$ divergent piece.  This gives the first order change to the conformal dimension, i.e. the anomalous dimension, as
\vs{-5}\be
\delta h_i=\delta \ti{h}_i=2\pi \lambda C_{D,i,i} \ .\vs{-5}
\ee    
Above, one must diagonalize the structure constant matrix $C_{D,i,j}$ for the space of quasi primary operators where $\phi_i$ and $\phi_j$ have the same conformal dimensions, i.e. $h_i\!=\!h_j$, $\ti{h}_i\!=\!\ti{h}_j$.   

The $\ell\!=\!3$ case unfolds similarly, although with some additional subtleties.  First, we take the form of the 4-point function as
\vs{-5}\be\vs{-5}\begin{split}\label{Oppp}
&\langle \mathcal{O}_D(z_D,\zb_D)\; \phi_1(z_1,\zb_1)\; \phi_2(z_2,\zb_2)\; \phi_3(z_3,\zb_3)\rangle  \\[3pt]
=&\Big(\frac{z_{23}}{z_{12}z_{13}}\Big)^{h_1}\Big(\frac{z_{13}}{z_{12}z_{23}}\Big)^{h_2}
\Big(\frac{z_{12}}{z_{13}z_{23}}\Big)^{h_3} \Big(\frac{z_{12}z_{13}}{(z_1-z)^2z_{23}}\Big)^{h_D}\;\times\; ({\rm a.h.})\;\times\; f(\zeta,\bar{\zeta})\ ,
\end{split}\ee
which fixes our convention defining the function $f(\zeta,\bar{\zeta})$ of the cross ratio  
\vs{-5}\be
\zeta=-\frac{z_{12}(z_D-z_3)}{z_{23}(z_D-z_1)}  \ .\label{CrossRatIntro}\vs{-5}
\ee
In \eqref{Oppp}, (a.h.) refers to the anti-holomorphic counterpart of the function of $z_{12}, z_{23}, z_{13}$ and $z_1-z_D$ that serves as the prefactor. We change variables in \eqref{PertIntgen}, using $\zeta$ as the new integration variable, and obtain
\vs{-5}\be\begin{split}
&-\lambda \int d^2z_D\;
\langle \mathcal{O}_D(z_D,\zb_D)\; \phi_1(z_1,\zb_1)\; \phi_2(z_2,\zb_2)\; \phi_3(z_3,\zb_3)\rangle  \\
=& -\lambda \Big(\frac{z_{23}}{z_{12}z_{13}}\Big)^{h_1}\Big(\frac{z_{13}}{z_{12}z_{23}}\Big)^{h_2}
\Big(\frac{z_{12}}{z_{13}z_{23}}\Big)^{h_3}( {\rm a. h.} ) \int d^2\zeta f(\zeta,\bar{\zeta}) \ . \label{transInt}
\end{split}\ee
We may regulate this integral by mapping the $\epsilon$ excisions in the original $z_D$ plane through the change of variables \eqref{CrossRatIntro}.  In this case, the change to the structure constant is contained in the $\epsilon^0$ piece of the integral
\vs{-5}\be
I_0=\left[-\int d^2\zeta\, f(\zeta,\bar{\zeta})\right]_{\epsilon^0} \ .\vs{-5}
\ee 
This is almost the correct form for the change to the structure constant, however, the $\epsilon^0$ piece of the above integral may have some polynomials in the $z_{ij}$ as well as the sought after constant terms.  The polynomial pieces may be removed using order $\epsilon^0$ counter terms which have been explicitly worked out \cite{Burrington:2023vei}.  In the computations performed in our current work, the $\epsilon^0$ part of the above integral will only have constant pieces, and there will be no polynomials to remove.  Therefore, we may simply write
\vs{-5}\be
\delta C_{1,2,3}=\lambda\left[-\int d^2\zeta\, f(\zeta,\bar{\zeta})\right]_{\epsilon^0} \ , \label{pertIntegral}\vs{-5}
\ee 
keeping in mind the domain of integration in $\zeta$ must be carefully tracked to give the $\epsilon$ dependence of the right hand side, and allow the identification of the $\epsilon^0$ term.

\subsection{\texorpdfstring{$\delta C_{1,2,3}$ in}{TEXT} symmetric product orbifold CFTs}
In this paper we focus on the problem of perturbing the structure constants in symmetric product orbifold CFTs, Sym$^N(T^4)$, which appears in the context of the AdS$_3$/CFT$_2$ correspondence.  Concretely, we will consider the case where the exactly marginal deformation operator $\mO_D$ is in the twist-2 sector of the theory, as it is in the D1-D5 CFT \cite{David:2002wn}.  However, our method may be applied to symmetric product orbifold CFTs with deformation operators in any single-cycle twisted sector, such as some of the theories studied in \cite{Apolo:2022fya}.

Rather than tackling the entire problem, in this work we focus on computing the perturbation of structure constants in Sym$^N(T^4)$ to first order in $\lambda$ and at leading order in $1/N$ in the large $N$ limit.  We do this by evaluating the perturbation integral \eqref{pertIntegral} at leading order in $1/N$, and extracting the $\epsilon^0$ term. The integrand is a 4-point function of four single-cycle twist operators \eqref{transInt}, one of which is the single-cycle deformation operator. There is a great body of work dedicated to the computation of higher-point functions in symmetric product orbifold CFTs -- see \cite{Hamidi:1986vh,Lunin:2000yv,Lunin:2001pw,Burrington:2012yn,Dei:2019iym,Lima:2020nnx,Burrington:2022dii,Burrington:2022rtr} for some references. Similar to many of these references, we use the covering space technique of Lunin and Mathur \cite{Lunin:2000yv,Lunin:2001pw} to compute the 4-point function integrands. The leading order in $1/N$ corresponds to sphere covering spaces.

For the examples explored in this work, the covering space maps are known explicitly \cite{Burrington:2025xsp}
\vs{-5}\be\vs{-5}\begin{split}\label{mapIntro}
 \hat{z}=\frac{f_2(t)}{f_1(t)}\ ,\quad &f_2=t^{w_0}P^{(w_0),-(w_1+1)}_{\left(\frac{-w_0+w_1+
w_{\infty}}{2}\right)}(1-2t) +vt^{w_0+1}P^{(w_0+1),-(w_1)}_{\left(\frac{-w_0+w_1+w_{\infty}-2}{2}\right)}(1-2t)\ ,\\[3pt]
& f_1=P^{-(w_0),-(w_1+1)}_{\left(\frac{w_0+w_1-w_{\infty}}{2}\right)} (1-2t) 
+vP^{-(w_0+1),-(w_1)}_{\left(\frac{w_0+w_1-w_{\infty}}{2}\right)}(1-2t)\ ,
\end{split}\ee
where $P^{\alpha,\beta}_{\gamma}$ are the Jacobi polynomialas and $v$ is a map parameter, effectively parameterizing the cross ratio as we will see momentarily.  The integers $w_0$, $w_1$, and $w_{\infty}$ are integers which specify the lengths of the single-cycle twist operators at $\hat{z}=0$, $\hat{z}=1$ and $\hat{z}=\infty$ respectively.  These correspond to the ramified points in the map $t=0$, $t=1$, and $t=\infty$ respectively, which have ramifications $r_i=w_i-1$.  In addition, there is another ramified point in the map at the location $t=t_2$ where
\vs{-5}\be
t_2=\frac{\left(\frac{w_0-w_1+w_{\infty}}{2}+w_0v\right) }{(1+v)\left(\left(\frac{w_0-w_1+w_{\infty}}{2}\right)-
\left(\frac{-w_0+w_1+w_{\infty}}{2}\right)v\right)} \ . \label{t2ofvintro}\vs{-5}
\ee 
This point has a ramification of $r=1$ and so corresponds to a twist-2 operator, and $t_2$ is the lone ramified preimage of the location of this operator on the covering space.  To find the location of the cross ratio on the base $\hat{z}$ space, given $t_2$, one simply evaluates
\vs{-5}\be
\zeta(v)= \hat{z}(t_2(v))=\frac{f_2(t_2(v))}{f_1(t_2(v))}\ ,\vs{-5}
\ee
which is clearly a rational function of $v$.  We see that the equation  
\vs{-5}\be
\zeta(v)=\zeta_0 \label{DegHeq}\vs{-5}
\ee
is a polynomial equation, and several values of $v$ give the same cross ratio $\zeta$.

For correlators with more than three twist insertions, the covering map is not unique, and the above maps are just one example of all possible maps. The number of such maps is called the \emph{Hurwitz number}, $H$. Some detailed discussions of Hurwitz theory in symmetric product orbifolds can also be found in \cite{Pakman:2009ab, Pakman:2009zz,AlvesLima:2022elo}.  The authors of \cite{Liu:2006psh} find that the Hurwitz number in the case of four single-cycle insertions and a genus zero covering space is given by
\vs{-5}\be
H=\min\limits_{i}\! \big(w_i(s+1-w_i)\big)\ ,\qquad\qquad i=\{1,\ldots,4\}\ ,\vs{-5}
\ee
where $s$ is the total number of copy indices permuted by the twist operators. The value of $H$ indeed agrees with the degree of the equation \eqref{DegHeq} for the explicit examples we will explore in this paper.  Therefore, the map parameter $v$ parameterizes \emph{all} maps.  Furthermore, by deforming $v$ continuously, we may arrive at all of the other values of $v$ which correspond to the same value of $\zeta$.  Deforming $v$ continuously represents transporting the twist-2 operator around the other operators in the base space.  This explores a group structure called the {\it braid group}, and one of its subgroups called the {\it pure braid group} which we discuss in more detail in section \ref{sec_braid_hurwitz}.  In addition, section \ref{sec_braid_hurwitz} discusses some concepts of Hurwitz theory, including Hurwitz factorizations, Hurwitz equivalence classes, and the Hurwitz number in more detail, making the connection to the maps \eqref{mapIntro} and identification of $\zeta(v)$ more clear.  However, the upshot of this is that by varying the parameter $v$, one explores all branches of the solutions to \eqref{DegHeq}.  This is in fact the statement in \cite{Liu:2006psh} that all Hurwitz factorization equivalence classes lie in one orbit of the pure braid group.  We thus claim that the parameter $v$ parameterizes the remaining Hurwitz space, after $sl(2)$ fixing three of the four operator locations.   

We consequently face one of the main challenges for the computation of the perturbation integral: we need to find $H$ values of the map parameter $v$ for each point of the base space $\zeta$ integral.  These various pieces would be summed over to define the function $f(\zeta,\bar{\zeta})$.   For sufficiently large $H$, solving the polynomial equation is impossible.  However, the discussion in the previous paragraph also suggests a solution.  One should use the map parameter $v$ as the integration variable, as this will naturally explore all of the branches of \eqref{DegHeq}.  For the examples we explore, the explicitly known function $\zeta(v)$ defines this change of variables. 

Our proposed method seems natural from another point of view as well.  Given a covering space map, the correlator of the bare twist operators, that is twisted sector operators which do not carry any bosonic or fermionic excitations,  may be computed \cite{Lunin:2000yv,Lunin:2001pw,Dei:2019iym}.  One simply needs to expand the map near the ramified points at finite locations $t_i$, finding
\vs{-5}\be
\hat{z}(t)=\hat{z}_i + a_i(t-t_i)^{w_i} + O((t-t_i)^{w_i+1})\ ,\vs{-5}
\ee   
as well as the ramified and unramified images of $\hat{z}=\infty$ given by
\vs{-5}\be
\hat{z}(t)= a_{\infty} t^{w_{\infty}} + O(t^{w_{\infty}-1}), \qquad \hat{z}(t)= \frac{C_\rho}{(t-t_{\rho})}+ O((t-t_{\rho})^0)\ .\vs{-5}
\ee
The correlation function of bare twist operators is then given by the formula \cite{Dei:2019iym}
\vs{-5}\be\vs{-5}\begin{split}\label{DeiCorrelatorIntro}
\langle\sigma_{(w_{\infty})}(\infty,\bar{\infty})\;&\sigma_{(w_{\ell-2})}(\hat{z}_{\ell-2},\hat{\zb}_{\ell-2})\;
\cdots \;\sigma_{(w_1)}(\hat{z}_1,\hat{\zb}_1) \sigma_{(w_0)}(\hat{z}_0,\hat{\zb}_0) \rangle \\[3pt]
&\hspace{20pt}= \prod_{i=0}^{\ell-2}w_i^{-\frac{c(w_i+1)}{12}} w_{\infty}^{\frac{c(w_{\infty}+1)}{12}}
\prod_{j=0}^{\ell-2} |a_j|^{-\frac{c(w_j-1)}{12 w_j}} |a_{\infty}|^{\frac{c(w_{\infty}-1)}{12 w_{\infty}}} \prod_{\rho} |C_{\rho}|^{-\frac{c}{6}}\ .
\end{split}\ee
For the maps we consider in \eqref{mapIntro}, the constants $a_i$ and $C_\rho$ are naturally written as functions of $v$, making the above correlator natural to write as a function of $v$, rather than the cross ratio $\zeta$.  One may also dress the bare twist operators with excitations to construct other operators, including the deformation operator $\mO_D$.  However, these operator insertions on the cover will be at $t=0$, $t=1$, $t=\infty$, $t=t_2(v)$, or other preimages of the operator locations, which are also parameterized by $v$.  Therefore, the contributions to the correlator coming from the covering space CFT computations are also naturally functions of $v$.  

Our strategy is now clear: given the maps \eqref{mapIntro}, we consider certain non-vanishing 4-point correlation functions where one of the insertions is a twist-2 sector deformation operator in the Sym$^N(T^4)$ CFT. These correlators may be written in terms of the map parameter $v$, which, through \eqref{t2ofvintro} and \eqref{DegHeq}, define the value of the cross ratio $\zeta(v)$.  Rather than integrating over the cross ratio, we integrate over $v$, bypassing the need to solve the order $H$ polynomial equation coming from $\zeta(v)=\zeta_0$.  Integrating over $v$ naturally takes into account all $H$ solutions to $\zeta(v)=\zeta_0$.  We carefully track the regulator $\epsilon$ through these changes of variables, and find the regulation for the integral over $v$ that comes from the base space $\epsilon$ regulator.  We then extract the $\epsilon^0$ part of the integral, and identify the shift to the structure constant.  While in principle this strategy works generally, we will still encounter the technical issue of performing the integrals, which we explore directly using two example calculations. We consider an infinite class of group theoretically special 4-point functions, where two twist operators may have an arbitrarily large ramification, and extract the shift to the structure constants by computing the perturbation integral analytically 
\vs{-5}\begin{align}\label{nplus2intro}
&\delta C_{\sigma_{n+2},\sigma_n,\mathcal{O}_D} \approx 
-\frac{\lambda}{N}\left[\frac{2\,n^{\frac32}(n+2)^{\frac32}}{(n+1)^{1-\frac{1}{n(n+2)}}}\right] \left[\frac{(n-1)^2(n+2)}{4n(n^2+2n-1)}\right] \left[\frac{\Gamma\left(2-\frac{(n+1)^2}{2n(n+2)}\right)\Gamma\left(1-\frac{(n+1)^2}{4(n+2)} \right)}{\Gamma\left(2-\frac{(n+1)^2}{4n}\right)}\right]\!\nn  \\
& \left[2\sin\left(\frac{\pi (n+1)^2}{4(n+2)}\right)\right] \left[-\frac{(n+2)(n-1)^2}{2n^2(n^2-2n-7)}\right] \left[\frac{\Gamma\left(2-\frac{(n+1)^2}{4(n+2)}\right)\Gamma\left(\frac{(n+1)^2}{4n}-1\right) }{\Gamma\left(\frac{(n+1)^2}{2n(n+2)}\right)}\right] \ ,
\end{align}
where $\approx$ refers to the leading order in large $N$ --  see \eqref{nplus2_int} and \eqref{nplus2}.
We also consider a specific 4-point function with more generic group structure, and use a hybrid analytic/numeric technique to perform the integral and compute the shift to the structure constant -- see \eqref{4pf_534}.

The rest of the paper is organized as follows.  In section \ref{OrbBraidSection}, we introduce symmetric product orbifold CFTs more thoroughly, and review related covering space techniques.  Readers familiar with these topics can safely skip to section \ref{sec_braid_hurwitz}. In section \ref{sec_braid_hurwitz}, we first explain how the braid group arises from transport of group element specific operators around each other in a correlator, and how this relates to counting different covering maps. We then show how to calculate correlation functions in terms of the covering map data, and set up the perturbation integrals. In section \ref{deltaC} we first 
discuss the general integration strategy to extract the $\epsilon^0$ term. We then perform the integration explicitly for some specific examples. We conclude with a summary and discussion in section \ref{DiscSection}.  The main text is supported by several appendices. In appendix \ref{app_def} we define the twist operators which show up in our perturbation correlation functions. Appendices \ref{Rtheta} and \ref{Rtheta2} provide the integration bounds around the excised disks in the space of the map parameter for perturbation integrals in sections \ref{3pf235} and \ref{3pf534}, respectively. Finally, in appendix \ref{HandoffConstants} we present the technical details of the hybrid analytic/numeric method of computing the perturbation integral.

\section{Symmetric product orbifold CFT and covering spaces} \label{OrbBraidSection}

In this section we will review the covering space techniques in symmetric product orbifold CFTs. We will start in section \ref{sec_orb_SN} by recalling the structure of symmetric product orbifold CFTs and their field content. In section \ref{sec_orb_cover} we will consider the covering space method first introduced in \cite{Lunin:2000yv,Lunin:2001pw} for computing correlation functions.

\subsection{Basics of symmetric product orbifold CFT}\label{sec_orb_SN}
Orbifold CFTs are in general constructed by modding out a CFT by a discrete global symmetry.  For symmetric product orbifolds, this is accomplished by first considering a \emph{seed} CFT with central charge $c$, and copying it $N$ times.  The resulting CFT has an obvious symmetric group ($S_N$) action which interchanges the copies.  Modding out by this symmetry would then give the symmetric product orbifold CFT, which we sometimes refer to as the $S_N$ orbifold.  The modding out is a gauging of this symmetry, and so it is now considered a redundancy in the theory. 

Modding out by the $S_N$ symmetry has two effects: it projects out certain states; and it admits new sectors with newly admissible boundary conditions for the fields.  Let us first consider the projection of states.  In the $N$-copy CFT (prior to orbifolding), one may consider a primary operator from one of the copies, say from the first copy $\phi_1$.  In the $S_N$ orbifold CFT $\phi_1\equiv\phi_a$, where $a$ is any of the copy numbers.  Therefore, before modding out by $S_N$, the $N$-copy CFT has $N$ states associated with the $N$ primary fields $\phi_a$.  However, after modding out, there is only one state, labeled by the equivalence class of the orbit of $\phi_1$ under $S_N$.  One may consider instead constructing the orbifold invariant operator
\vs{-5}\be
\phi=\frac{1}{\sqrt{N}} \left(\phi_1+\phi_2+\ldots+\phi_N\right) \ .\vs{-5}
\ee     
We may therefore think the copied CFT with copied state space, and project down to the orbifold invariant states or operators.

\begin{figure}[ht]
\begin{center}
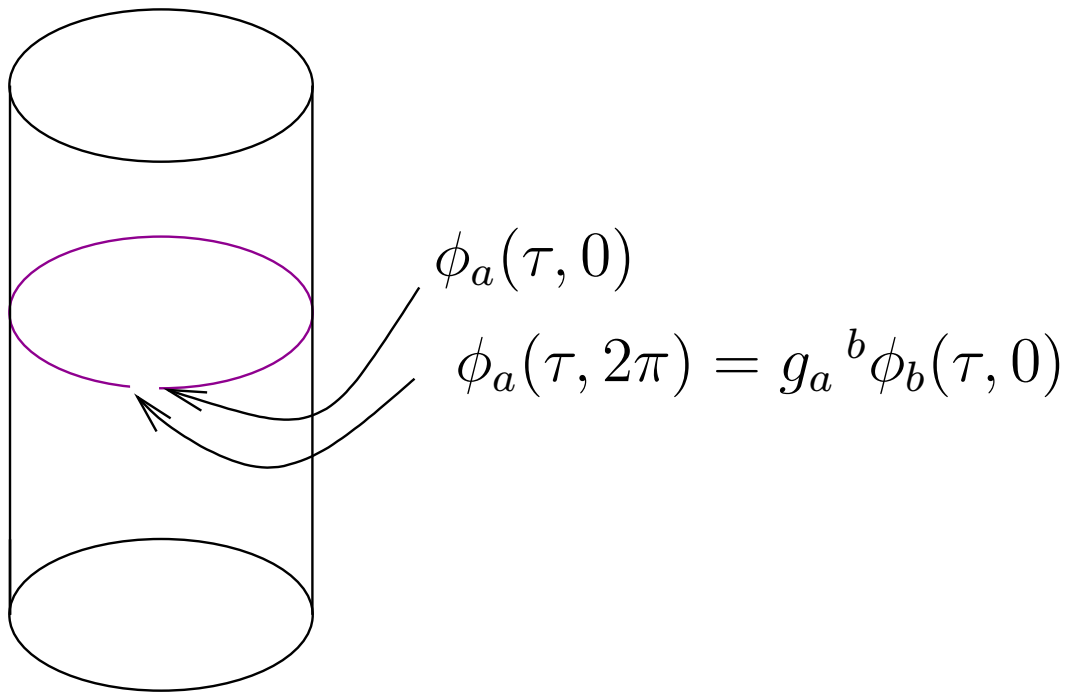
\end{center}
\caption{Twisted boundary conditions on the cylinder. \label{twistbndy}}  
\end{figure}

In addition to the projected states, we have the admissible boundary conditions on the cylinder.  If we consider a field $\phi_a$ in a particular copy, then upon going around the cylinder, the usual boundary condition is that $\phi_a(\tau,2\pi)\!=\!\phi_a(\tau,0)$.  However, we recall that fields in different copies are orbifold equivalent, and so $\phi_a\!=\!g_{a}\,^b \phi_b$ where $g$ is a permutation matrix (i.e. a group element of $S_N$).  Thus, we must admit $\phi_a(\tau,2\pi)\!=\!g_{a}\,^b \phi_b(\tau,0)$ as a possible boundary condition.  Such boundary conditions are called {\it twisted} boundary conditions, and have associated twisted states and twisted sector operators.  See figure \ref{twistbndy}. 

We now observe that we may also redefine all fields at the meeting point by $\phi_a=h_a \,^b \phi_b$ by the orbifold equivalence, arriving at
\vs{-5}\be
h_a\,^b\phi_b(\tau,2\pi)=g_{a}\,^b h_b\,^c\phi_c(\tau,0)\ ,\vs{-5}
\ee 
or, by inverting the matrix $h$, we have
\vs{-5}\be
\phi_a(\tau,2\pi)=\left(h^{-1} g h\right)_a\,^b \phi_b(\tau,0) \ .\vs{-5}
\ee
Thus, the  twisted boundary conditions are not labeled by the group action represented by $g$, but rather by the conjugacy class of $g$.  Therefore, the twisted sector states, and associated operators, are labeled by the conjugacy classes of $S_N$, which we label as $\mathcal{C}_i$.  Similar to the untwisted sector, we may construct the conjugacy class operator
\vs{-3}\be\label{ConjugacyClassOp}
\mathcal{O}_{\mathcal{C}_i} = \frac{1}{\sqrt{|\mathcal{C}_i|}} \sum_{g\in \mathcal{C}_i} \mathcal{O}_{g}\vs{-3}
\ee
where $|\mathcal{C}_i|$ is the number of elements in the conjugacy class, and $\mathcal{O}_{g}$ are normalized operators which specify boundary conditions for a specific group element $g$.  These are normalized such that $\langle \mathcal{O}_{g^{-1}}(1) \mathcal{O}_g(0)\rangle=1$.   

To construct correlation functions of the twisted sector operators on the Riemann sphere, one specifies the conjugacy classes $\mathcal{C}_i$, and then expands the sums
\vs{-5}\be\vs{-5}\begin{split}\label{ClassProductCorrelator}
\langle \mathcal{O}_{\mathcal{C}_{1}}(z_1)\;& \mathcal{O}_{\mathcal{C}_{2}}(z_2)\; \mathcal{O}_{\mathcal{C}_{3}}(z_3)\;
\cdots\; \mathcal{O}_{\mathcal{C}_{\ell}}(z_\ell) \rangle \\[-2pt]
& = \prod_{i=1}^\ell \frac{1}{\sqrt{|\mathcal{C}_{i}|}}\sum_{g_1\in \mathcal{C}_{1}, g_2\in\mathcal{C}_{2},\cdots} 
\hs{-10}\langle \mathcal{O}_{g_1}(z_1)\; \mathcal{O}_{g_2}(z_2)\; \mathcal{O}_{g_3}(z_3)\;\cdots\;\mathcal{O}_{g_\ell}(z_\ell)\rangle \ . 
\end{split}\ee
Implicit here is that any point without a twisted sector operator insertion has standard boundary conditions, including the point at infinity.  Further, if the boundary conditions specified by a given ordered list of $g_i$ are impossible to satisfy, then that individual correlator vanishes: there are no field configurations which satisfy the given boundary conditions.  Therefore, the correlators on the right hand side of \eqref{ClassProductCorrelator} vanish unless $g_1 g_2 g_3 \cdots g_{\ell}\!=\!e$ where $e$ is the identity, such that the point at infinity has no twist operator insertion.

This type of problem is well known in the mathematical literature.  Given an ordered list of $\ell$ conjugacy classes $\mathcal{C}_i$, we say that a set of conjugacy class representatives $g_i\in \mathcal{C}_i$ which have $g_1 g_2 \cdots g_\ell=e$ is a {\it Hurwitz factorization} (of the identity) for the given conjugacy classes.  Different choices of $g_i$ from the conjugacy classes are considered different factorizations, and these directly correspond to the distinct non-zero terms appearing in \eqref{ClassProductCorrelator}.  

Thus, we have reduced the problem to computing correlators of operators where the boundary conditions are given by specific group elements which product to the identity,
\vs{-5}\be \label{FactorizationCorrelatorMain}
\langle \mathcal{O}_{g_1}(z_1) \mathcal{O}_{g_2}(z_2) \mathcal{O}_{g_3}(z_3)\cdots\mathcal{O}_{g_\ell}(z_\ell)\rangle \ ,\vs{-5}
\ee
and then summing over all such terms (all Hurwitz factorizations) in \eqref{ClassProductCorrelator}.  In the group $S_N$, any group element may be written as a product of disjoint cycles, making the single-cycles the relevant ``building blocks'' for the group.  This suggests the single-cycle twist operators as building blocks for other twisted sector operators, and it is on these operators that we focus our attention.  More specifically, in this paper we compute 4-point functions of single-cycle twist operators with specified group elements which multiply to the identity.  Specializing further, there is a lowest conformal dimension operator for each twisted boundary condition, called the \emph{bare twist}, which we denote by $\sigma$.  For a single-cycle twist operator of length $n$ in the group $S_N$, the number of group elements in the conjugacy class is
\be\label{norm}
|\mathcal{C}_{N,n}|= \binom{N}{n}(n-1)!=\frac{N!}{n(N-n)!}=\frac{(N-n+1)_{(n)}}{n}\ ,
\ee
determining the normalization factor in \eqref{ConjugacyClassOp} in this case.

To compute the correlation functions of the bare twist operators, we now turn to using the covering space techniques of Lunin and Mathur \cite{Lunin:2000yv,Lunin:2001pw}.

\subsection{Covering space method}\label{sec_orb_cover}
\begin{figure}[ht!]
\begin{center}
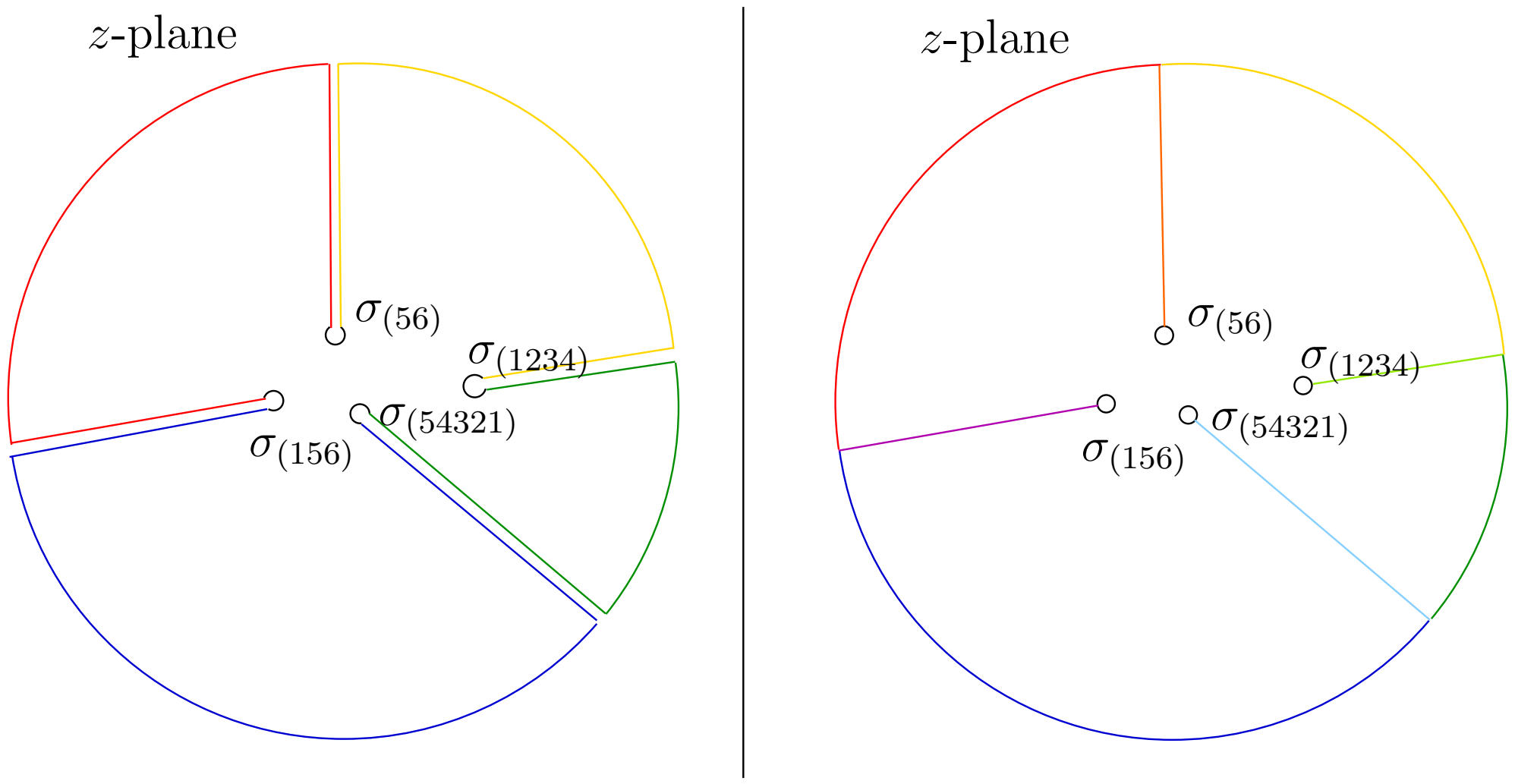  
\end{center}
\caption{An example simply connected patch for the group product $(54321)(156)(56)(1234)=e$, where the area inside the ``clover leaf'' is included, and the point at infinity and the slits are excluded.  On the left, we have denoted the cuts by the double lines which make crossing the cut clear which group element to apply.  For example, when crossing from the green line to the yellow line, the boundary condition $1\rightarrow 2 \rightarrow 3 \rightarrow 4 \rightarrow 1$ is imposed, i.e. the cycle $(1234)$ acts on the copy indices.  Crossing the opposite way implements the inverse group element.  On the right, we have simplified notation by taking the limit as the slits become infinitesimal, and use a single line notation to indicate the cut.  The single line is often more convenient because it is easier to draw, while the double line notation is more complete, making it clear which direction a given cut is being crossed, and so whether to apply the group element or its inverse.  One should also think of the diagram in the limit where the outer circular border is taken to infinity.  \label{SimplyConnectedDig}}
\end{figure}

To begin with, we must specify {\it where} the boundary conditions are to be implemented when circling each operator.  For this, we introduce the simply connected patch of the Riemann sphere, where cuts from each twist sector operator are taken outward to infinity.  When circling the operator counter clockwise, the twisted boundary conditions are imposed at the location of the cut.  See figure \ref{SimplyConnectedDig}. Similar diagrams have appeared earlier in the literature \cite{Pakman:2009zz,Burrington:2012yn,Dei:2019iym}.
Importantly, before the cuts, we use the usual radial ordering as the natural ordering of the operators in the correlator.  However, the choice of simplified patch also imposes an ordering:  at very large distances in the $z$-plane, circling counterclockwise will encounter the cuts in a specific order, and this defines a group product ordering as well.  We take the choice of cuts such that the usual radial ordering agrees with the ordering arising from the choice of simply connected patch as well.  
  
We note that when circling a $w$-cycle twist operator, the field boundary condition returns to the original field copy index after circling the twist operator $w$ times.  This suggests that the above may be thought of as a branch cut, and one may map the problem of the twisted boundary conditions to one of finding a map from a covering surface.  On the covering surface, there is only one copy of the field, and there are many pre-images of the simply connected patch. This is the essence of the covering space technique.  In the neighborhood of a $w$-cycle twist, one has $w$ fields that have twisted boundary conditions.  The pre-image of this on the cover is a single field with ordinary boundary conditions, but there are $w$ pre-images of the neighborhood which come together at a point. Each pre-image on the cover contributes one copy of the field when mapping back to the base space, and the ordinary boundary conditions on the cover descend to twisted boundary conditions on the base space for the $w$ pre-images which come together at this point on the cover.  Any other pre-images give fields with ordinary boundary conditions. This is a statement about how field configurations on the cover descend to field configurations on the base space with twisted boundary conditions.  We therefore expect this to be a statement which relates path integrals, and so also relates correlations functions.  This is the central observation in \cite{Lunin:2000yv,Lunin:2001pw} used to construct twist operator correlators.  The twisted boundary conditions around each twist operator are now encoded in the map from the covering surface.

One may compute the genus of the covering surface, given the information about the particular group product being considered.  For a single-cycle twist-$w_i$, we define the ramification
\vs{-10}\be
r_i=w_i-1\ .
\ee
The total number of copy indices appearing in the group product is denoted by  $s$.  For group elements that are not single-cycle, the total ramification is the sum of the ramifications of the disjoint cycles composing the group element. Given this information, the genus of the cover, $\ti{g}$, is computed using the Riemann-Hurwitz formula
\vs{-5}\be\label{RHformula}
\sum_{i} \frac{r_i}{2} -s+1=\ti{g}\ .\vs{-5}
\ee
For a review of Hurwitz theory see \cite{cavalieri2016riemann}. In \cite{Lunin:2000yv}, it was shown that the case with genus zero covering surface gives the leading order large $N$ contributions for twist correlators.  We will exclusively consider the case of genus zero covering surfaces henceforth.

\begin{figure}[ht!]
\begin{center}
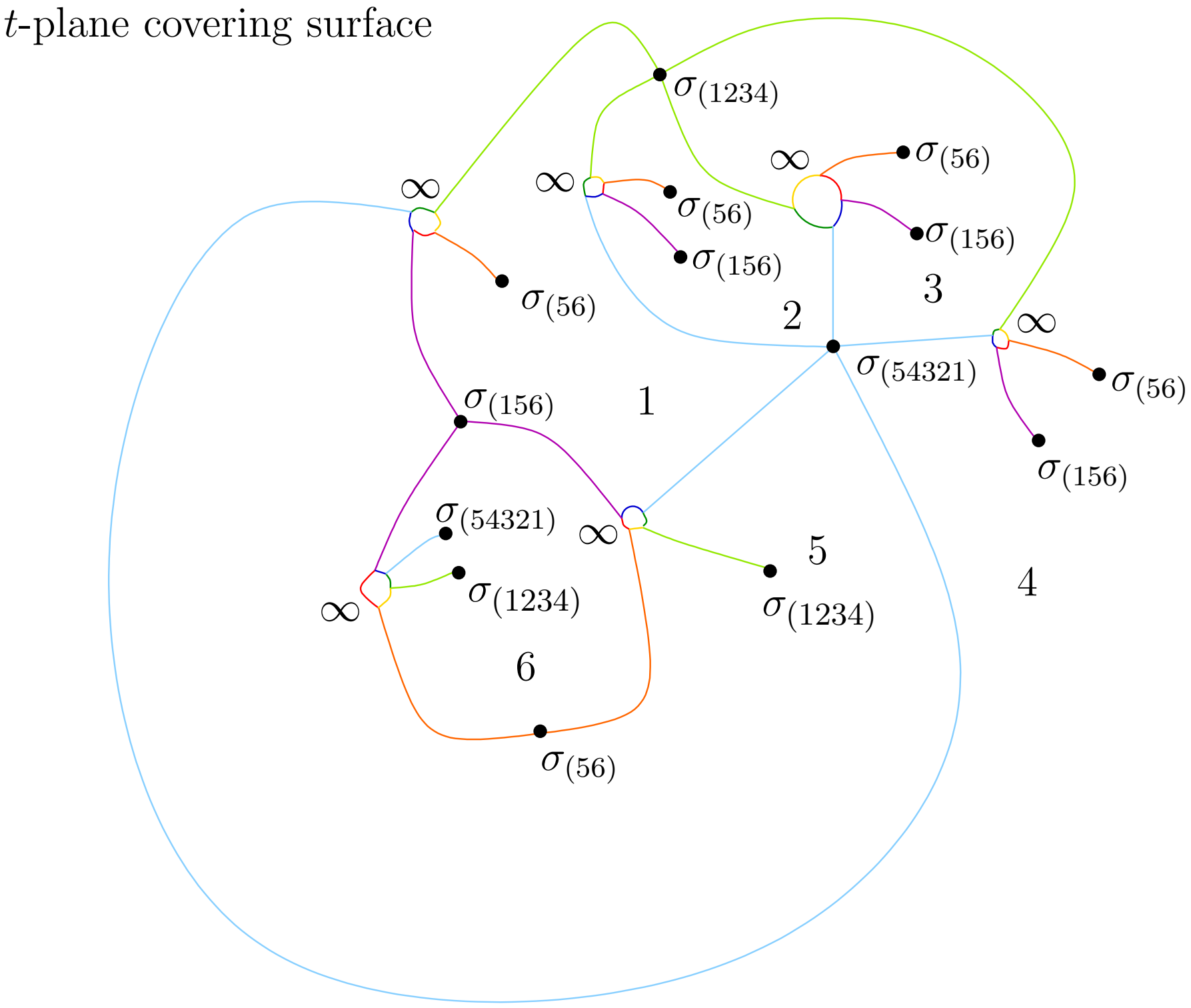  
\end{center}
\caption{A sketch of the covering surface for the example group product $(54321)(156)(56)(1234)=e$. Each pre-image patch of the simply connected patch has been labeled $1-6$, and each of these patches is topologically a disk, including patch $4$ which wraps the point at $t=\infty$.  We also see $6$ pre-images of the point $z=\infty$ on the $t$ plane, as expected for this ordinary point on the Riemann sphere $z$ space.  The black dots above represent the pre-images of the locations of the twist fields in the $z$ plane, these are both labeled with which operator location they are a preimage of, and follow the color coding of figure \ref{SimplyConnectedDig}.  We can see that the above is a 6-fold copy, corresponding to the 6 copy indices appearing in the product. The ramified points in the map, where multiple sheets come together, are those black dots where more than one copy of the color coded line emerge from the point.  Consider, for example, the black dot with three purple lines emerging from it near the center of the diagram, labeled with $\sigma_{(156)}$.  Circling this point counterclockwise, starting in patch 1, moves from patch $1\rightarrow 5\rightarrow 6\rightarrow 1$ mimicking the group element action of $\sigma_{(156)}$.  This particular point will become a branch point in the map, and so circling the point with $\sigma_{(156)}$ once in the $z$-plane will produce only a $1/3$ of a circling in the covering $t$-plane near this point.  Furthermore, consider the black dot in patch 4 with a single purple line emerging from it, also labeled $\sigma_{(156)}$.  While circling this point counterclockwise, one remains in patch 4, again mimicking the group element $(156)$ under which copy index $4$ is inert.  Similar considerations apply to the other black dots. \label{CoverExampleDig}}
\end{figure}

In our example from figure \ref{SimplyConnectedDig}, a twist-5, twist-3, twist-2, twist-4 product, we see that there are $s\!=\!6$ total sheets (6 distinct copy indices).  The covering surface for this example therefore has a genus
\be
\ti{g}=\frac{4+2+1+3}{2}-6+1=0 \ .
\ee
Thus, the covering surface (with coordinate $t$) can be sketched on the Riemann sphere, which we do in figure \ref{CoverExampleDig}, helping visualize the map.  

We next consider deforming the cuts on the $z$-plane.  Consider a field configuration that matches the boundary conditions specified by the twist fields.  A small counterclockwise deformation of the purple cut in diagram \ref{SimplyConnectedDig} will simply relabel some of the field configuration: it will relabel the part from copy 1 as now part of copy 5, and part of what was copy 5 as now part of copy 6, and what was part of copy 6 as now part of copy 1.  This does not really change the configuration of the fields, just our labeling of them, and this is clear on the covering surface. A given field configuration on the cover is simply a field configuration with ordinary boundary conditions, and moving the cuts around in the base space moves the pre-images on the cover, but does not change the given field configuration. A deformation of the cut in clockwise direction is simply a relabeling according to the inverse group element.  This type of cut deformation is illustrated in figure \ref{SimplePatch2} for general group element.

We note one other interesting feature.  If one conjugates all group elements appearing in twists by the same group element, then the resulting product of group elements is still the identity.  This global relabeling does not affect the type of field configurations that are available, and may be seen as simply a relabeling of the preimages on the cover.  In our example in figure \ref{SimplyConnectedDig}, we could conjugate by the simple group element $(123)$, which would give the product 
\vs{-5}\be
(54132)(256)(56)(2314)=e\ .
\label{prod=e}
\ee
Any field configuration on the covering surface from figure \ref{CoverExampleDig} is still a valid field configuration: we simply swap the labels on the patches $1\rightarrow 2 \rightarrow 3\rightarrow 1$. One need not even restrict to the first $6$ copies, and one could conjugate by $(1,17)$ for example.  In any case, this new group product comes from the same map, and so the same field configurations are available on the cover, just giving different assignments to copy indices from the labeling of the patches.  Thus, we expect the correlation function to have exactly the same value.

\section{Braiding, Hurwitz factorizations, and correlators}
\label{sec_braid_hurwitz}

In this section we will first discuss how the braid group and the pure braid group emerge from the motion of twist operators in the base space. We will then obtain in section \ref{sec_orb_corr} all covering space maps we use in our example calculations. We will furthermore show how to compute a correlation function given the maps, including the overall combinatoric factors dressing it. 

\subsection{Braid group}\label{sec_orb_braid}
After the review of the covering space techniques in section \ref{sec_orb_cover}, we have the ingredients necessary to describe the braid group associated with transporting twist operators around other twist operators.  This monodromy of twist operators has been discussed before in the literature \cite{Dei:2019iym}, but is important enough for our discussion to demonstrate it in detail here.  

We consider a general correlator with general group elements, and choose two operators with neighboring cuts and with group elements $g_1$ and $g_2$.  
\begin{figure}[h!]
\begin{center}
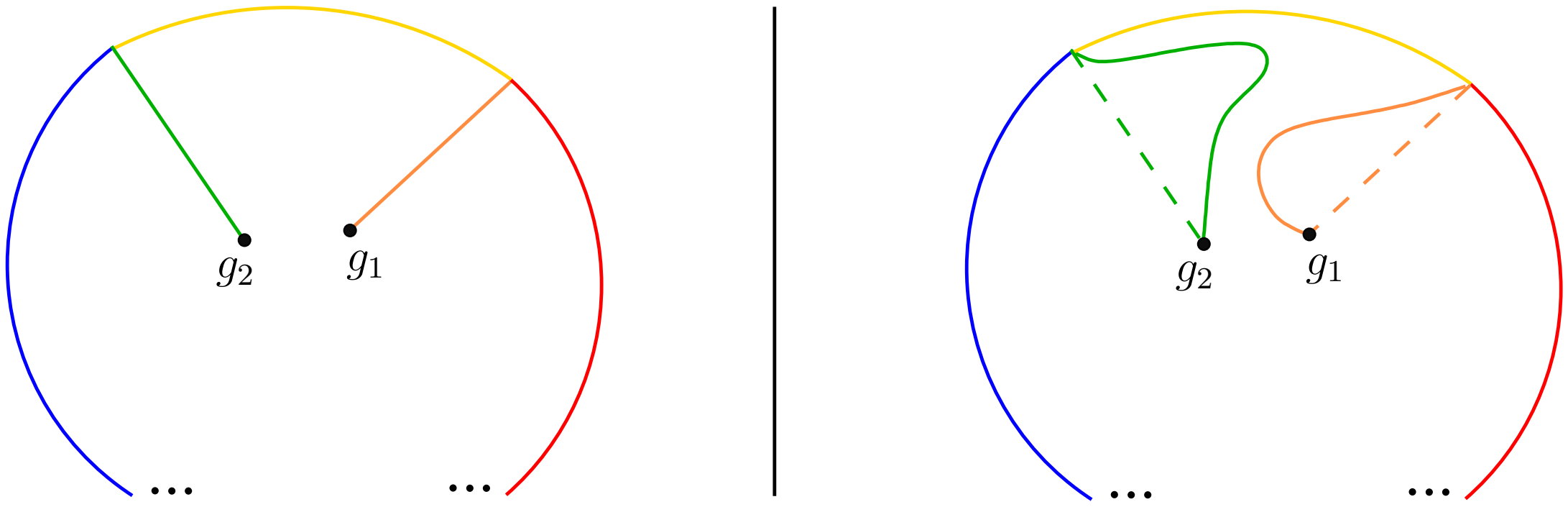
\caption{\label{SimplePatch2}On the left, the $z$ plane with a choice of simply connected patch, considering two neighboring operators with associated group elements $g_1$ and $g_2$.  The $\cdots$ on either side represent other operators that may be present in the correlator. On the right, we have a different choice of simply connected patch, deforming the cuts.  Such deformations are just reassignments of which part of the field configuration are assigned to which copy: in a case where $g_1=(123)$, some of a field configuration from copy 1 is used to extend the corresponding field configuration from copy 2, some of copy 2 is used to extend copy 3, and some of copy 3 is used to extend copy 1.  This doesn't change the field configuration, just the index naming, and so does not affect the correlator.}
\end{center}
\end{figure}
We next consider how to exchange the location of the two operators.  One may push $g_1$ over top of $g_2$, or push $g_1$ under $g_2$ as they exchange locations.  These two operations will turn out to be inverses of each other.   Before we transport the operators, we start with figure \ref{SimplePatch2}, and deform the contours to those of figure \ref{SimplePatch5} part 1.  We then continuously transport the operators such that the locations interchange, as in part 2 of figure \ref{SimplePatch5}, with $g_1$ going underneath $g_2$.  
\begin{figure}[h!]
\begin{center}
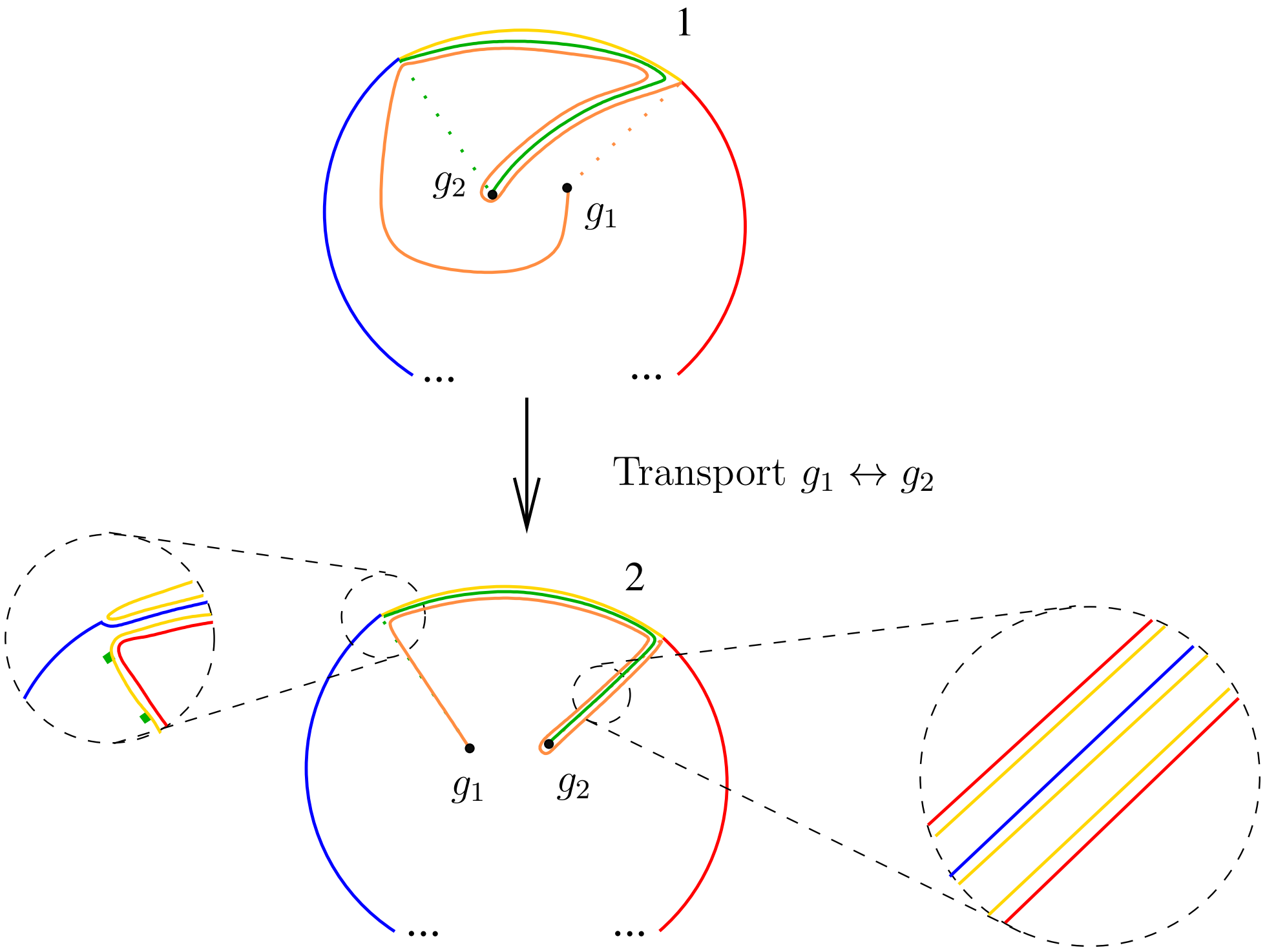
\caption{\label{SimplePatch5} In part 1, the $z$ plane is shown with new choices for the simply connected patch simply by deforming the location of the cuts in figure \ref{SimplePatch2}. In part 2, the locations of the operators have been continuously deformed such that we have interchanged the location of the operators: it is clear that $g_1$ has gone underneath $g_2$ in this process.  The cutouts depict replacing the branch cuts by their double line structure to better understand the boundary conditions, and so the new composite group structure of the composite cuts.}
\end{center}
\end{figure}
The new composite cuts are consistent with radial ordering, given the earlier locations and ordering of operators in figure \ref{SimplePatch2}.  Using the cutouts in figure \ref{SimplePatch5} part 2, we see that going around the point labeled with $g_1$ we only encounter the orange line, and it is in the order red-yellow, giving that the boundary condition around this point is just applying $g_1$ to the copy indices.  However, the point labeled $g_2$ has a new composite cut.  When circling counterclockwise, the lines are encountered in the order red-yellow, yellow-blue, yellow-red, giving the composite boundary condition $g_1^{-1}g_2g_1$, and so we see that $g_2$ which ``hopped over'' $g_1$ effectively ``ran into'' the cut emerging from $g_1$.  Thus, the transformation of moving operators past each other may be accomplished by considering the correlator 
\vs{-5}\be
\Big\langle\cdots \sigma_{g_2}\left(\frac{z}{2} + \frac{z}{2}e^{i\theta},
\frac{\zb}{2} +  \frac{\zb}{2}e^{-i\theta}\right)\; \sigma_{g_1}\left(\frac{z}{2} - \frac{z}{2}e^{i\theta},
\frac{\zb}{2} -  \frac{\zb}{2}e^{-i\theta}\right) \Big\rangle \label{braidCorrelator}
\ee
and taking $\theta$ from 0 to $-\pi$, and then maintaining radial ordering, giving 
\be
\langle\cdots \sigma_{g_2}(z,\zb) \sigma_{g_1}(0,0) \rangle \rightarrow \langle\cdots \sigma_{g_1}(z,\zb) \sigma_{g_1^{-1}g_2 g_1}(0,0)\rangle \ . \label{rule1}\vs{-5}
\ee
One may have also decided to transport $g_2$ under $g_1$, which is \eqref{braidCorrelator} taking $\theta$ from $0$ to $\pi$ resulting in
\vs{-5}\be
\langle\cdots \sigma_{g_2}(z,\zb) \sigma_{g_1}(0,0) \rangle \rightarrow \langle\cdots \sigma_{g_2 g_1g_2^{-1}}(z,\zb) \sigma_{g_2}(0,0)\rangle \ .  \label{rule2}
\ee
These two operations can be seen to be inverses of each other, as one would expect.  Note, in either rule the product of these neighboring group elements remains unchanged, i.e. $g_1(g_1^{-1}g_2g_1)=g_2g_1$ for \eqref{rule1} and  $(g_2 g_1g_2^{-1})g_2=g_2g_1$ for \eqref{rule2}.

One may also continuously transport the operators around each other, but eventually return them to their original positions, always transporting in the same direction in one of two ways: either always clockwise or always counterclockwise.  This is accomplished by applying \eqref{rule1} twice, or by applying \eqref{rule2} twice.   Doing so continuously, the branch cuts become ``swirled''.  To make the cuts once again agree with radial normal ordering, we should smooth the cuts back to their original locations.  Applying \eqref{rule2} twice, we find
\be
\langle\cdots \sigma_{g_2}(e^{2\pi i}z,e^{-2\pi i}\zb) \sigma_{g_1}(0,0) \rangle = \langle\cdots \sigma_{g_2 g_1 g_2 g_1^{-1} g_2^{-1}}(z,\zb) \sigma_{g_2 g_1g_2^{-1}}(0,0)\rangle \ .\vs{-5}
\ee
One can calculate this graphically using a series of steps analogous to those used in figure \ref{SimplePatch5}. 
The result is that, under transport, the correlator has transformed to
\vs{-5}\be
\langle \cdots \sigma_{g_2}(e^{2\pi i}z,e^{-2\pi i}\zb)\sigma_{g_1}(0,0) \rangle=\langle \cdots \sigma_{(g_2g_1)g_2(g_2g_1)^{-1}}(z,\zb)\sigma_{(g_2g_1)g_1(g_2g_1)^{-1}}(0,0) \rangle \label{DoubleRule}\vs{-5}
\ee
which is a new correlator using different representatives from the two conjugacy classes $\mathcal C_{1}$ and $\mathcal C_{2}$.  This is not generically a global reassignment, i.e. a global conjugation, and so is not simply a relabeling of the patches on the cover.  In the special case of a 3-point function, the third operator must be a twist-$(g_2g_1)^{-1}$, which commutes with the above conjugation, and so yields an overall conjugation, i.e. a relabeling of the pre-images on the cover.  In 4-point functions or higher this is not the case, and the local conjugation of these two group elements represents a non-trivial relationship between different conjugacy class representative products.  

Similar to \eqref{rule1} and \eqref{rule2}, we note that, applying \eqref{DoubleRule}, the product group element of these neighboring operators is not affected, i.e. 
\vs{-5}\be \label{conjByProd}
(g_2g_1)g_2(g_2g_1)^{-1}(g_2g_1)g_1(g_2g_1)^{-1}=g_2g_1 \ .\vs{-5}
\ee
Therefore, repeated transport of the operators around each other leads to further conjugations by $(g_2g_1)$.  Since the orbifold group is a finite group, $(g_2g_1)^{{\rm Ord}(g_2g_1)}=e$ for some lowest integer ${\rm Ord}(g_2g_1)$, called the order of the group element.  For single-cycle twists ${\rm Ord}((1,2,3,4,\dots, n))=n$ is just the length of the cycle.  This will help us later when identifying singularity structures in certain OPE limits.  Applying the inverse transformation \eqref{rule1} twice is simply the inverse operation,  corresponding to clockwise transport, i.e. $\theta$ goes from $ 0$ to $ -2\pi$, and so conjugates instead by $(g_2g_1)^{-1}$ giving the inverse operation of \eqref{DoubleRule}.    

We have therefore encountered the following structure.  We consider strings of group elements which multiply to the identity, i.e. an ordered list $(g_1, g_2,\ldots, g_\ell)$ with $g_1g_2\ldots g_\ell=e$.  One may consider the \emph{braid group} where this list transforms as
\vs{-5}\be\label{BraidRule}
(g_1,g_2,\ldots, g_{k}, g_{k+1},\ldots, g_\ell)
\rightarrow (g_1,g_2,\ldots, g_{k+1}, (g_{k+1}^{-1} g_{k}g_{k+1}),\ldots, g_\ell)\vs{-5}
\ee
which has inverse transformation
\vs{-5}\be\label{BraidRuleInv}
(g_1,g_2,\ldots, g_{k}, g_{k+1},\ldots, g_\ell)
\rightarrow (g_1,g_2,\ldots, (g_kg_{k+1}g_k^{-1}), g_{k},\ldots, g_\ell)\vs{-5}
\ee
for any pair of nearest neighbors.  The braid group is constructed by applying any number of the above generators to any number of adjacent pairs in any order.  We have identified the above transformation already as the way twist operators transform under continuous transport around their nearest neighbors.  

The {\it pure braid group} is constructed from the elements of the full braid group where any number of \eqref{BraidRule} or \eqref{BraidRuleInv} have been applied, in any order, using any adjacent pairs, but where the terms are eventually returned to their original order in the list.  One example of such a transformation is our earlier example of applying \eqref{BraidRule} twice, 
\vs{-5}\be\vs{-5}\begin{split}\label{PureBraidRule}
(g_1,g_2,\ldots, g_{k}, &g_{k+1},\ldots, g_\ell) \\
&\rightarrow (g_1,g_2,\ldots, (g_{k}g_{k+1})^{-1}g_{k}(g_{k}g_{k+1}), (g_{k}g_{k+1})^{-1}g_{k+1}(g_{k}g_{k+1}),\ldots, g_\ell)  \vs{-5}
\end{split}\ee
which corresponds to transporting two neighboring twist operators around each other, but returning to their original locations.  Considering a general pure braid group element, we can see that since the braid \eqref{BraidRule} and anti-braid \eqref{BraidRuleInv} generators of the braid group act by conjugation of the elements moving past each other, once the elements are returned to their original positions in the list they may not be the same group elements.  Rather, each position is occupied by a group element that is in the same conjugacy class as the original group element which occupied that position.  This will not generically leave any pair of adjacent group elements the same, nor will it leave the product of the new adjacent group elements the same.

This new string of group elements again products to the identity, but drawn from different members of the same ordered set of conjugacy classes.  The pure braid group therefore has an action on the Hurwitz factorization, generically transforming the list of group elements to a distinct factorization.  Importantly, the pure braid group cannot introduce or remove any copy indices that were not already present, and so the action of the pure braid group relates different Hurwitz factorizations with the same genus.  Further, the braid group does not affect the connectedness of a given index to other indices, and so not only is the genus left intact, each connected component is left intact.  Therefore, the braid group relates products of group elements associated with the same covering surface topology, and so does the pure braid group because it is a subgroup of the braid group. 

We next consider an equivalence class amongst the Hurwitz factorizations.  Consider the equivalence by overall conjugation, i.e. given any group element $h$, we take the equivalence relation
\vs{-10}\be\label{EquivRel} 
(g_1,\ldots, g_{k}, g_{k+1},\ldots, g_\ell) \cong 
(hg_1 h^{-1},\ldots, hg_{k} h^{-1}, hg_{k+1} h^{-1},\ldots, hg_\ell h^{-1}) \ .\vs{-5}
\ee
We may group the Hurwitz factorizations into equivalence classes under this equivalence relation.  In the covering space, this action is regarded as just relabeling the covering space pre-images of the simply connected patch, as we saw in an earlier example -- see the discussion around \eqref{prod=e}.  This relabeling is not generating a new type of map.  Looking at all possible types of transport, up to the above equivalence, generates the pure braid group orbit connected to the original list $(g_1,g_2,\cdots, g_{k}, g_{k+1},\cdots, g_\ell)$.  For the genus zero single-cycle cases, the case of interest for us here, it has been shown that there is only one pure braid group orbit, and the corresponding geometric statement is that genus zero Hurwitz space constructed only single-cycle group elements is irreducible (connected) -- see \cite[proposition 1.1 and theorem 1.2]{Liu:2006psh}.  

Thus, by the connectedness of the Hurwitz space, the transport of the twist operators around each other will generate \emph{all} branched coverings, up to global relabeling of copy indices: the transport of twist operators will produce all equivalence classes.  However, for fixed locations of the branch points on the base space, one may still have several maps (i.e. several branched coverings) which are distinct, even though they are related by continuous transport.  As we have seen in the example pure braid transformation \eqref{DoubleRule}, the explicit transport of one twist around its neighbor may give a Hurwitz factorization in a different equivalence class.  The number of distinct branched coverings for fixed locations of the branch points on the base space is called the \emph{Hurwitz number}, and in this case it is called the \emph{connected Hurwitz number} because the Hurwitz space consists of one connected piece.  The Hurwitz number is also the number of distinct equivalence classes for the Hurwitz factorization -- see \cite{cavalieri2016riemann,Liu:2006psh} and references therein.  

The authors of \cite{Liu:2006psh} find that the Hurwitz number in the genus zero case with four single-cycles is given by
\vs{-5}\be\label{hurwn}
H=\min\limits_{i}\! \big(w_i(s+1-w_i)\big)\ ,\qquad\qquad i=\{1,\ldots,4\}\ ,\vs{-5}
\ee
where $w_i$ is the length of each cycle and $s$ is the total number of indices appearing in the group product -- c.f. \eqref{RHformula}.  Given the list of cycle lengths $w_i$, $s$ must be chosen such that the genus in \eqref{RHformula} is zero, and so is not independent of the choice of $w_i$.  The simplicity of the 3-point function, giving $H=1$ for genus zero single-cycle twists, is lemma 2.1 in \cite{Liu:2006psh}.  This is the same as our earlier statements after \eqref{DoubleRule} concerning the transport of neighboring operators.  In the case of the 3-point function, the group structure is given by $(g_1,  g_2, (g_1 g_2)^{-1})$, and conjugation of any two neighboring group elements by their product is equivalent to overall conjugation, and so there is only one braid group element up to overall conjugation.

\begin{figure}[ht]
\begin{center}
\resizebox{0.7\textwidth}{!}{
    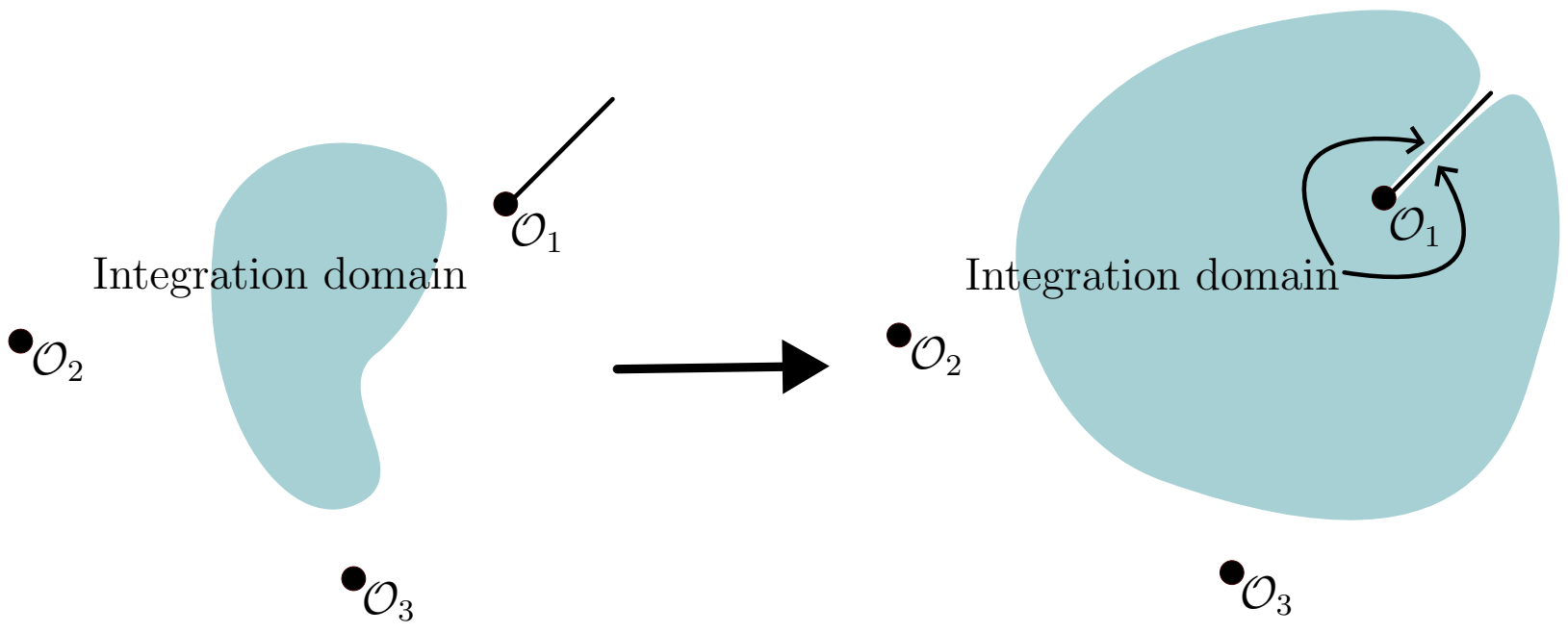
}
\end{center}
\caption{Perturbation theory integration leading to pure braid group exploration. \label{IntegrationBraidFig}}
\end{figure}

The integrand of the perturbation integral \eqref{transInt} is expanded out in terms of conjugacy classes as in \eqref{ClassProductCorrelator}.  Many of the terms are in the same Hurwitz equivalence class, which correspond to the same maps with relabeling, and so would give the same value for these different group specific correlators \eqref{FactorizationCorrelatorMain}.  The correlators which give different values of \eqref{FactorizationCorrelatorMain} are those in different Hurwitz equivalence classes, corresponding to different maps.  The integral over $\zeta$ explores these multiple branches. We can imagine slowly expanding the integration domain, and eventually approaching the excision disks from two opposite sides, as depicted in figure \ref{IntegrationBraidFig}. This corresponds to approaching two different branches, related by pure braid group. However, this merely permutes the contributions in the
sum over the conjugacy classes in eq.~\eqref{ClassProductCorrelator}, leaving the sum invariant and making
the full integrand single-valued. 

Indeed, as noted earlier, the correlation function may allow for several maps which correspond to the same value of $\zeta_0$ in eq.~\eqref{DegHeq}.  In our case of interest, this is the statement that $\zeta(v)=\zeta_0$ has $H$ solutions.  These $H$ solutions will correspond to different group products in the expansion of \eqref{ClassProductCorrelator} corresponding to Hurwitz factorizations from different equivalence classes.  Thus, we must sum over these different maps, and so sum over the various solutions to $\zeta(v)=\zeta_0$.  This will account for part of the sum in \eqref{ClassProductCorrelator}.

So, are there any problems?  Well, finding the solutions to
a degree $H$ polynomial equation to define the sum over these distinct Hurwitz equivalence
class pieces is impossible for sufficiently large $H$.  However, we may take advantage of the fact that, in the single-cycle case, there is only one pure braid group orbit. If we can find the degree $H$ polynomial equation we need to solve to find the $H$ covering maps, we can then simply change the integration variable in \eqref{transInt} to the independent variable we would be solving for: this variable would range over all of the members of the orbit of the braid group, accounting for all of the terms in \eqref{ClassProductCorrelator} which correspond to different Hurwitz equivalence classes.  

Indeed, in the genus zero single-cycle case, the pure braid group can be used to reach each of the equivalence classes of Hurwitz factorizations.  Another way of saying this is, up to overall conjugation, there is only one pure braid group orbit \cite{Liu:2006psh}.  Therefore, each term corresponding to the connected genus zero part of the sum in \eqref{ClassProductCorrelator} may be reached by considering only one term, and applying either overall conjugation, or by transporting the operators around each other, exploring the pure braid group orbit.  Next, we show that the equivalence classes of Hurwitz factorizations that are in one pure braid group orbit all have the same number of elements.  

First, it is easy to see that overall conjugation commutes with the braid group generators, i.e. that 
\vs{-5}\be \label{commuteDiag}
\begin{matrix}
(g_1,g_2,\dots,g_k, g_{k+1},\dots,g_{\ell})  & \rightarrow_{k,k+1}   & (g_1,g_2,\dots,g_{k+1}, (g_{k+1}^{-1} g_{k} g_{k+1}),\dots,g_{\ell})                     \\
  \downarrow_{h} &                      & \downarrow_{h}\\
  (\ti{g}_1,\ti{g}_2,\dots,\ti{g}_k,\ti{g}_{k+1},\dots,\ti{g}_{\ell}) &  \rightarrow_{k,k+1}  & (\ti{g}_1 ,\ti{g}_2,\dots,\ti{g}_{k+1}, (\ti{g}_{k+1}^{-1}\ti{g}_k \ti{g}_{k+1}),\dots,\ti{g}_{\ell})           
\end{matrix}
\ee
where $\ti{g}_i=hg_ih^{-1}$.  The action of the full braid group on Hurwitz factorizations therefore commutes with overall conjugation.  The pure braid group, which is a subgroup of the full braid group, therefore also acts on the Hurwitz factorizations in such a way that it commutes with overall conjugation.  

We next take advantage of the fact that the pure braid group acts as a group, and so the action can be inverted.  One may consider a specific member of the pure braid group, and one can transform a given Hurwitz factorization ${\mathcal F}_1=(g_1,g_2,\dots,g_{\ell})$ under this pure braid group element, giving ${\mathcal F}_1\rightarrow {\mathcal F}_2$ where ${\mathcal F}_2$ is possibly a different factorization.  Now consider the entire equivalence class of ${\mathcal F}_1$ , which we denote $\{{\mathcal F}_1\}$.  Transforming each distinct member of $\{{\mathcal F}_1\}$ using the same pure braid group element will give members of $\{{\mathcal F}_2\}$ because the pure braid group commutes with overall conjugation.  Further, the members of $\{{\mathcal F}_2\}$ produced in this way must all be distinct because the braid group action is invertible.  Using the inverse pure braid group element the members of $\{{\mathcal F}_2\}$ will result in distinct members of $\{{\mathcal F}_1\}$ in the same way.  Therefore, the pure braid group element that maps ${\mathcal F}_1\rightarrow {\mathcal F}_2$ provides a bijection between the two equivalence classes $\{{\mathcal F}_1\}$ and $\{{\mathcal F}_2\}$, and so these two equivalence classes must have same number of elements. This gives that any two equivalence classes that are related by the pure braid group must have the same number of elements.     

Therefore, the connected genus zero terms in \eqref{ClassProductCorrelator} are accounted for by connectedness under the pure braid group, along with a combinatoric factor.  We next compute this overall combinatoric factor.  First, we recall that the correlators corresponding to individual factorizations \eqref{FactorizationCorrelatorMain} have a fixed number of copy indices $s$ appearing in their single-cycle twists.  The pure braid group acts by conjugation of group elements that are already present in the correlator, and so cannot introduce any new indices. Furthermore, since the braid group generators are invertible, it may not remove any copy indices either.  Therefore, the equivalence class of a particular factorization breaks into $\binom{N}{s}$ sets, each of which have the same number of elements, just differing by the choice of which indices were chosen.  We look at the first block, there are $s$ indices chosen to be $1,2,3,\ldots,s$.  This block is equivalent to looking at \eqref{ClassProductCorrelator} restricted to $S_s$ being drawn from the first $s$ indices, and finding the Hurwitz factorizations of the identity in this restricted case.  The longest cycle $W$ will have all of its conjugacy class appear in this product, and so we may use overall conjugation to bring this to a fixed form $(W,W-1,\cdots,2,1)$, of which there are $|\mathcal{C}_{W}|=\binom{s}{W}(W-1)!$ terms in this conjugacy class, and so there are $\binom{s}{W}(W-1)!$ equivalent terms.  Finally, any given product can now be conjugated by the $W$ cycle $(W,W-1,\cdots,2,1)$ and any permutation orthogonal to this (i.e. the stabilizer subgroup of $(W,W-1,\cdots,2,1)$ in $S_s$), and so gives another factor of $W\times (s-W)!$ members of this equivalence class.  In the explicit 4-point function cases discussed below, it is not too hard to see that the other single-cycle terms are mapped to distinct factorizations under this centralizer subgroup -- see \cite{Liu:2006psh} for the enumeration of the types of these elements.  No other conjugations remain which act globally, and we find
\vs{-5}\be\label{hequiv}
\binom{N}{s}\binom{s}{W}(W-1)!W(s-W)!=\frac{N!}{(N-s)!}=(N-s+1)_{(s)}\vs{-5}
\ee    
is the number of elements in any Hurwitz factorization equivalence class.  

Therefore, the connected genus zero part of the sum in \eqref{ClassProductCorrelator} may be thought of as an overall combinatoric factor, calculated above, times $H$ functions; each function corresponds to one of the $H$ equivalence classes $\{{\mathcal F}_i\}$, which all have the same number of elements.  While these functions are distinct, they are related by transport of the operators.

\subsection{Covering maps, correlation functions, and integrands}\label{sec_orb_corr}
At this point, we have not explicitly considered how one finds the covering space maps, nor how to extract the correlator from the map. The maps for the 3-point function of single-cycle operators was worked out originally in  \cite{Lunin:2000yv}, and are written as ratios of Jacobi polynomials when the three branch points on the base space are $sl(2)$ mapped to $\hat{z}=0,1,\infty$, and the three ramified points in the covering space are mapped to $t=0,1,\infty$.  In two of the authors' previous work, the general map for three long cycles and then an arbitrary number of 2-cycle insertions was worked out as a ratio of sums of Jacobi polynomials \cite{Burrington:2025xsp}.  In other recent approaches, \cite{SouzaAlves:2026usp} uses multiple hypergeometric functions in limits where they become polynomials to express the covering maps for cases where the group elements $g$ are not single-cycle: we will see the appearance of related functions in the current work as well, although we will not rely on them very heavily.

Most important for us will be the case where we have three long twists, and a single twist-2.  This is the $\Delta N\!=\!1$ case in the notation of \cite{Burrington:2025xsp}.  The covering space map in this case is given by a ratio of linear combinations of Jacobi polynomials, 
\be\begin{split} \label{mapSec3}
\hs{-5}\hat{z}=\frac{f_2(t)}{f_1(t)}\ ,\quad &f_2=b_{w_0-1}\,
t^{w_0}P^{(w_0),-(w_1+1)}_{\left(\frac{-w_0+w_1+w_{\infty}}{2}\right)}(1-2t) +b_{w_0}t^{w_0+1}
P^{(w_0+1),-(w_1)}_{\left(\frac{-w_0+w_1+w_{\infty}-2}{2}\right)}(1-2t)\ ,\\[0.3cm]
& f_1=b_{w_0-1}\,P^{-(w_0),-(w_1+1)}_{\left(\frac{w_0+w_1-w_{\infty}}{2}\right)} (1-2t) 
+b_{w_{0}}P^{-(w_0+1),-(w_1)}_{\left(\frac{w_0+w_1-w_{\infty}}{2}\right)}(1-2t)\ ,
\end{split}\ee
where $w_0$ is the length of the twist at $(t=0,\hat{z}=0)$, $w_1$ is the length of the twist at $(t=1,\hat{z}=1)$, and $w_{\infty}$ is the length of the twist at $(t=\infty,\hat{z}=\infty)$.  Following \cite{Burrington:2025xsp}, if the subscript of any Jacobi polynomial is negative, it is to be set to 0.  One should note that the integers $w_i$ must be chosen such that the sum $w_0+w_1+w_{\infty}$ is even: this is a group theoretic constraint which can be seen from the fact that identity element $e$ is an even member of $S_N$ and the remaining 2-cycle is an odd element (remember that the evenness or oddness of a single-cycle group element in $S_N$ is dictated by the evenness or oddness of the ramification $r_i=w_i-1$, not $w_i$ itself).  The parameters $b_{w_0-1}$ and $b_{w_0}$ are complex and may vary, however, they only appear in the covering map as the ratio $b_{w_0}/b_{w_0-1}\equiv v$.  This single complex number parameterizes the space of covering maps.  This parameter controls the location of one of the ramified points on the cover, and is given by \cite{Burrington:2025xsp}
\vs{-5}\be
t_2=\frac{\left(\frac{w_0-w_1+w_{\infty}}{2}+w_0v\right) }{(1+v)\left(\left(\frac{w_0-w_1+w_{\infty}}{2}\right)-\left(\frac{-w_0+w_1+w_{\infty}}{2}\right)v\right)} \ . \label{t2ofv}\vs{-5}
\ee
Knowing $t_2$, we may plug this into the covering map, and obtain the location of the additional twist-2 on the base space.  However, the location of the additional twist-2 on the base space is the cross ratio $\zeta$ for the corresponding 4-point function in the CFT: recall that we have $sl(2)$ mapped three of the operators to $0,1,\infty$ in the $\hat{z}$ base space.  

Therefore, we have that
\be
\hat{z}\big|_{t=t_2}=\frac{f_2(t_2)}{f_1(t_2)}=\zeta(v)\ .
\ee      
It is clear that $\zeta(v)$ is a rational function of $v$, given that $f_2$ and $f_1$ are polynomials, and $t_2(v)$ itself is a rational function of $v$.  In the examples that follow, we will see that the equation
\vs{-5}\be
\zeta(v)=\zeta_0\vs{-5}
\ee
is a degree $H$ equation in $v$, i.e. the number of different choices of $v$ that correspond to the same $\zeta_0$ is exactly the Hurwitz number: we have found \emph{all} maps.  Furthermore, continuous variation of $v$ allows for the continuous variation of $\zeta$, but also continuously varies $t_2$.  This allows us to transport the twist-2 operator on the base space around the other twist operators, effectively exploring the braid group related Hurwitz factorizations, and by connectedness (or the uniqueness of the pure braid group orbit up to overall conjugation), we can access each of the equivalence classes.  This gives a continuous transformation of the branch points in the base space, and along with $sl(2)$ transformations, allows complete control of all of the branch points.  This space is called the Hurwitz space.  We therefore claim that $v$ is a parametrization of the remaining Hurwitz space, after $sl(2)$ fixing three of the branch point locations, and this is just one connected piece in the present case.  Indeed, from \cite{Burrington:2025xsp}, we see that the map parameter $v$ contains not only the information about $\zeta$, but also about what type of crossing channel is being probed in various OPE limits as $v$ is varied:  see table 1 in \cite[section 3.1]{Burrington:2025xsp}.  One would expect this for a parameter that has access to Hurwitz factorizations from different equivalence classes.  We will make this much more concrete below with the examples considered.   

However, before doing so, we consider how to extract the correlation function from the map data to conclude the general discussion.  For bare twists, the operators lift to the identity operator on the cover, and so one is left with computing the conformal anomaly via the Liouville action, given the map.  This was the original approach of \cite{Lunin:2000yv}.  However, another approach is to use the fractional Virasoro algebra \cite{Burrington:2018upk,Burrington:2022dii}, which has null states.  This can be leveraged into finding the general form of the correlators by writing the null state constraint as a differential operator, then solving, and normalizing using crossing channels \cite{Dei:2019iym}.  Using this approach, one obtains the expansions near ramified points
\vs{-5}\be
\hat{z}(t)=z_i + a_i (t-t_i)^{w_i} + O((t-t_i)^{w_i+1})\vs{-5}
\ee 
with $w_i\geq 2$.  One must also find the expansion near infinity, for both ramified and unramified images of $\hat{z}=\infty$, giving
\vs{-5}\be
\hat{z}(t)=a_\infty (t)^{w_{\infty}} + O(t^{w_{\infty}-1}), \qquad \hat{z}(t)= \frac{C_{\rho}}{(t-t_{\rho})}+ O((t-t_{\rho})^0)\ ,\vs{-5}
\ee
where the expression on the right must have only simple pole terms to have the point at $\hat{z}=\infty$ correspond to a single-cycle twist.  Given the set of constants $a_i$, $a_{\infty}$, and $C_{\rho}$, and the central charge $c$ of the seed CFT, we have for the $\ell$-point function \cite{Dei:2019iym}
\vs{-5}\be\vs{-5}\begin{split}\label{DeiCorrelator}
\langle\sigma_{(w_{\infty})}(\infty,\bar{\infty})\;&\sigma_{(w_{\ell-2})}(\hat{z}_{\ell-2},\hat{\zb}_{\ell-2})\;
\cdots \;\sigma_{(w_1)}(\hat{z}_1,\hat{\zb}_1) \sigma_{(w_0)}(\hat{z}_0,\hat{\zb}_0) \rangle \\[3pt]
&= \prod_{i=0}^{\ell-2}w_i^{-\frac{c(w_i+1)}{12}} w_{\infty}^{\frac{c(w_{\infty}+1)}{12}}
\prod_{j=0}^{\ell-2} |a_j|^{-\frac{c(w_j-1)}{12 w_j}} |a_{\infty}|^{\frac{c(w_{\infty}-1)}{12 w_{\infty}}} \prod_{\rho} |C_{\rho}|^{-\frac{c}{6}}\ .
\end{split}\ee
So, for the bare twists, the map information contains all that is needed to compute the correlator.  Although, as already discussed, there may be more than one map for the specified conjugacy classes.  Really the above should be read as the answer for one of the equivalence classes of the Hurwitz factorization, which corresponds to one of the maps with the specified branch points $\hat{z}_{i}$.

Additional information may also be specified for the operators, constructing excited twists \cite{Lunin:2001pw} which have non-trivial operator insertions on the cover.  The bare twist computation \eqref{DeiCorrelator} is equivalent to a computation using the conformal anomaly \cite{Lunin:2000yv}, and so corresponds to a change in the measure of the path integral. One may therefore compute general correlators from pieces of the form
\vs{-5}\be
\big\langle \prod_{i} \mathcal{O}_{i,w_i}(z_i,\zb_i) \big\rangle = \big\langle \prod_{i}\sigma_{(w_i)}
\big\rangle \big\langle \prod_{i} \mathcal{O}^{\uparrow}_{i,w_i}(t_i,\bar{t}_i)\big\rangle_{t}\ ,\vs{-5}
\ee 
where the first correlator on the right hand side is simply the correlation of bare twists, while $\mathcal{O}^{\uparrow}_{i,w_i}(t_i,\bar{t}_i)$ is the lift of the operator at $z_i$ to a preimage on the cover $t_i$, and $\langle \cdots \rangle_t$ is the correlator of these lifted operators on the covering surface.  Knowledge of the lifted operators, therefore, allows one to compute the correlation functions: the lifted operators completely characterize the excitation.  Often times the lifted operators may be produced algebraically by applying modes of symmetry currents or fundamental fields \cite{Lunin:2001pw,Burrington:2018upk,DeBeer:2019oxm,Burrington:2022dii,SouzaAlves:2026usp}.

However, there still seems to be an impediment.  For any sufficiently large $H$, the equation $\zeta(v)=\zeta_0$ will be impossible to solve, and so part of the sum in \eqref{ClassProductCorrelator} appears to be impossible to construct.  We will not need to do this directly in our current work: being able to construct $\zeta(v)$ will be all that is needed.
The knowledge of $\zeta(v)$ will allow a change of variables, making the integration variable $v$ instead of $\zeta$ in the integrated correlators \eqref{pertIntegral}.

We now consider directly the correlation functions explored in this work, and will point out how various parts of the discussion about the braid group are encoded.

\subsubsection{ The  $w_0=4, w_1=3, w_\infty=5$ case}\label{sec435Correlator}

We consider the correlator with $w_0=4, w_1=3, w_\infty=5$ and the covering space map \eqref{mapSec3}. We consider this case first because it gives a more generic behavior for the correlators of twist operators, and the OPE limits, while still being relatively simple to analyze.  The correlators we will explore in the next subsection \ref{sec_np2_n_2_Correlator} have some simplification due to some group theoretic restrictions on the crossing channels, and so are less generic in this way.  

We consider a specific 3-point function with this twist profile, 
\vs{-5}\be
\langle \sigma_{5}(z_1,\zb_1)\;\sigma_3(z_2,\zb_2)\;\mO_4(z_3,\zb_3)\rangle=0\vs{-5}
\ee
where $\mO_4$ is defined in appendix \ref{app_def}.  The operator $\mO_4$ has conformal dimensions $\left(\frac54,\frac54\right)$ and R-charge $(0,0)$. The bare twists $\sigma_a$ have conformal dimensions $((6/24)(a-1/a),(6/24)(a-1/a))$, and R-charge $(0,0)$.  
The above 3-point function vanishes due to the group selection law, i.e. that the identity $e$ is an even member of the group, whereas all group products for the  conjugacy classes are odd.  The correlator is, however,  perturbatively corrected, given by the integral
\vs{-5}\be\label{3234}
\int d^2z_D\; \big\langle  \sigma_{5}(z_1,\bar{z}_1)\;\mO_D(z_D,\bar{z}_D)\;
\sigma_3(z_2,\bar{z}_2)\;  \mO_4(z_3,\bar{z}_3)\big\rangle\ ,
\ee
where we can change variables as in the second line of \eqref{transInt}.  Substituting $w_0=4, w_1=3, w_\infty=5$ into \eqref{mapSec3}, and setting $b_3=1, b_4=v$ (since only their ratio appears), we find 
\vs{-5}\be\label{5324map}
\hat{z}(t)=\frac{f_2}{f_1}, \qquad f_1=6(v+1)t-(4v+3), \qquad f_2=t^4\big((-4v+6)t^2+(6v-181)t+15v\big)\ .\vs{-5}
\ee 
Note, for a generic value $\hat{z}_0$, the equation $\hat{z}(t)=\hat{z}_0$ is an order $6$ equation, giving that the total number of sheets in the covering surface is $s=6$.  The Wronskian is
\vs{-5}\be
W=f_2'f_1-f_2f_1'= -60t^3(t-1)^2\big((v+1)(2v-3)t+4v+3\big)\ .\vs{-5}
\ee
We find therefore that the location of the ramified point controlled by $v$ is
\vs{-5}\be\label{t2Ovnew}
t_2= -\frac{4v+3}{(v+1)(2v-3)}\ ,\vs{-5}
\ee
agreeing with the general expression \eqref{t2ofv}.  Evaluating the cross ratio $\zeta(v)=\hat{z}(t_2)$, we find
\be\vs{-5}\begin{split}\label{zetaOvnew}
\zeta(v)&=-\frac{(4v+3)^3(3v^2+2v-3)}{(v+1)^6(2v-3)^4}\ ,\\
\zeta(v)-1&=-\frac{v^4(2v+3)^2(4v^4-12v^3-3v^2+26v+15)}{(v+1)^6(2v-3)^4} \ . 
\end{split}\ee
We note that the equation $\zeta(v)=\zeta_0$ yields a polynomial equation of order $10$, agreeing with the result of \cite{Liu:2006psh} for the connected Hurwitz number $H=\!\!\!\min\limits_{i=0,\cdots,3}\! \big(w_i(s+1-w_i)\big)=10$. 

Next, we are able to identify certain aspects of the pure braid group emerging from the expressions for $\zeta(v)$ and $\zeta(v)-1$.  These correspond to various OPE limits summarized in table 1 of \cite{Burrington:2025xsp}, but are easy to identify above.  First, we see that as $v\rightarrow -3/4$, we have that $\zeta\rightarrow 0$, and so corresponds to an OPE limit where the twist-2 is approaching the twist-4 at the origin.  However, we see that in the neighborhood of $v=-3/4$, there are three values of $v$ near $v=-3/4$ for every one value of $\zeta$ near 0.  Consider $v=-3/4 + re^{i\theta}$ with small $r$: this gives the same $\zeta$ to leading order in $r$ for three distinct angles: $\theta=\theta_0,\theta_0+2\pi/3,\theta_0+4\pi/3$.  Continuously varying $\theta$ from $\theta=\theta_0$ to $\theta=\theta_0+2\pi/3$ causes $\zeta$ to never leave the neighborhood of $\zeta=0$, but continuously transforms $\zeta$ such that it circles $\zeta=0$ once.  This explores the pure braid group element of the type \eqref{PureBraidRule}, and so should correspond to conjugation by the product group element.  However, we can see that the order of the product group element is ${\rm Ord}(g_1g_2)=3$: if you circle three times, $v$ returns to the original value, and so the original map.  This corresponds to the same Hurwitz factorization.  We therefore identify the $v\rightarrow-3/4$ limit as producing a product group element that is a 3-cycle, i.e. the OPE limit has the twist-2 approach the twist-4 at the origin, and twist it down into a twist-3.  This is exactly the identification of the OPE limit in table 1 of \cite{Burrington:2025xsp}.

Similarly, one can see the other approaches. We list them all below for completeness
\vs{-10}\begin{enumerate}
\item  $v\rightarrow \infty$ corresponds to $\zeta\rightarrow 0$, the twist-2 approaches the twist-4 at $\hat{z}=0$, and the $1/v^5$ identifies this as the ``twist up'' product resulting in a 5-cycle.\label{item1}\vs{-5}
\item $v\rightarrow -3/4$ corresponds to $\zeta\rightarrow 0$, the twist-2 approaches the twist-4 at $\hat{z}=0$, and the $(4v+3)^3$ identifies this as the ``twist down'' product resulting in a 3-cycle.\label{item2}\vs{-5}
\item  $v\rightarrow 0$ corresponds to $\zeta \rightarrow 1$, the twist-2 approaches the twist-3 at $\hat{z}=1$, and the $v^4$ identifies this as the ``twist up'' product resulting in a 4-cycle.\label{item3}\vs{-5}
\item $v\rightarrow -3/2$ corresponds to $\zeta\rightarrow 1$, the twist-2 approaches the twist-3 at $\hat{z}=1$, and the $(2v+3)^2$ identifies this as the ``twist down'' product resulting in 2-cycle.\label{item4}\vs{-5}
\item $v\rightarrow -1$ corresponds to $\zeta\rightarrow \infty$, the twist-2 approaches the twist-5 at $\hat{z}=\infty$, and the $(v+1)^6$ identifies this as the ``twist up'' product resulting in a 6-cycle.\label{item5}\vs{-5}
\item $v\rightarrow 3/2$ corresponds to $\zeta \rightarrow \infty$, the twist-2 approaches the twist-5 at $\hat{z}=\infty$, and the $(2v-3)^4$ identifies this as the ``twist-down'' product resulting in a 4-cycle.\label{item6}\vs{-5}
\end{enumerate}  
These perfectly agree with the identifications in table 1 of \cite{Burrington:2025xsp} where these identifications were made directly using the covering space maps, using Jacobi polynomial identities.  

One can also see some ``inert'' types of OPE limits.  For example, in the expression for $\zeta(v)$ in \eqref{zetaOvnew}, there is a polynomial $(3v^2+2v-3)$.  The zeros of this polynomial correspond to $\zeta=0$, however, we note that $t_2$ does not approach any of the special points $t=0,1,\infty$ in this limit.  Rather, $t_2$ becomes some distinct value.  This is a limit where none of the copy indices of the twist-2 coincide with the indices of the twist-4 at the origin, and so the product group element is simply the product of two disjoint cycles.  Under transport, the conjugation of each cycle by the product group element results in the same Hurwitz factorization.  This is why the zeros of $(3v^2+2v-3)$ have multiplicity 1: transport around these points in $v$ space is one-to-one with transport around $\zeta=0$ in $\zeta$ space.  

Counting the multiplicities of the $\zeta\rightarrow 0$ limit, we see that we have $5$ from item \ref{item1}, 3 from item \ref{item2}, and we have 2 more associated with the zeros of $(3v^2+2v-3)$.  This gives the $H=10$ total types of approaches. 

We next consider the expansions so that we may compute the correlator \eqref{DeiCorrelator}.  We expand near $t=0$, $t=1$, $t=t_2$, and $t=\infty$ finding
\vs{-5}\begin{align}
& z(t)=0-\frac{15}{4v+3}t^4 \cdots\ ,\nn\\
& z(t)=1-20\frac{v}{2v+3}(t-1)^3+\cdots\ ,\\
& z(t)=-\frac{(4v+3)^3(3v^2+2v-3)}{(v+1)^6(2v-3)^4}+30\frac{v^2(4v+3)}{(v+1)^4(2v-3)^2}
\left(t+\frac{4v+3}{(v+1)(2v-3)}\right)^2+\cdots\ ,\nn \\
& z(t)=-\frac{2v-3}{3(v+1)}t^5 + \cdots\ ,\nn
\end{align}
identifying the $a_i$ in \eqref{DeiCorrelator} as the leading order coefficients of the powers of $(t-t_i)^{w_i}$.  We also expand near the simple pole term 
\vs{-5}\be
z(t)=\frac{5(2v+3)^3(4v+3)^4}{2^6 3^7(v+1)^7} \bigg(t-\frac{4v+3}{6(v+1)}\bigg)^{-1}+\cdots
\vs{-5}\ee
and so we identify the lone $C_\rho$ in \eqref{DeiCorrelator} as
\be
C_1=\frac{5(3+2v)^3(3+4v)^4}{2^6 3^7(v+1)^7} \ .
\vs{-5}\ee
Setting the central charge of the seed to be $c=6$, and plugging the above $a_i$ and $C_{\rho}$ into \eqref{DeiCorrelator} gives the correlator of the bare twists
\be\vs{-5}\begin{split}\label{5234b}
&\langle\sigma_{5}(\infty,\bar{\infty})  \sigma_{2}(\zeta(v),\bar{\zeta}(\bar{v})) \sigma_3(1,1) \sigma_{4}(0,0) \rangle= \\[5pt]
&\hs{50} 2^{-\frac{17}{12}}3^{\frac{159}{40}}5^{\frac{25}{24}}\;
\frac{(v+1)^{\frac{19}{5}}(2v-3)^{\frac{9}{20}}}{v^{\frac{5}{12}}(2v+3)^{\frac{4}{3}}(4v+3)^{\frac{31}{16}}} \;\,
\frac{(\bv+1)^{\frac{19}{5}}(2\bv-3)^{\frac{9}{20}}}{\bv^{\frac{5}{12}}(2\bv+3)^{\frac{4}{3}}(4\bv+3)^{\frac{31}{16}}}\ .
\end{split}\ee

One can analyze this correlator using the OPE limits.  For example, as $v\rightarrow -4/3$, we have identified this as an approach were the twist-2 approaches the twist-4 at the origin, and twisting it down into a twist-3 -- see item \ref{item2}.  The lowest conformal dimension operator that can be produced in this limit is a bare twist, and so the OPE is of the form
\be
\sigma_2(\zeta,\bar{\zeta}) \sigma_{4}(0,0)\sim \zeta^{\Delta h}\bar{\zeta}^{\Delta h} \sigma_{3}(0,0) +\cdots\vs{-5}
\ee
at leading order.  The total conformal dimension of the operators on the left is $h_{\rm tot}=\ti{h}_{\rm tot}=6/24(2-1/2)+6/24(4-1/4)=21/16$, while the produced $\sigma_3$ has conformal dimension $h_{\sigma_3}=\ti{h}_{\sigma_3}=6/24(3-1/3)=2/3$.  To account for the extra scaling dimensions, we have that $\Delta h=2/3-21/16=-31/48$, and so there should be a divergence of the form $\zeta^{-31/48}\bar{\zeta}^{-31/48}$ in the correlator.  We remember that in this limit $\zeta\rightarrow 0$ as $(3v+4)^3$, and so we expect a divergence of the form $((3v+4)^3)^{-31/48}((3\bar{v}+4)^3)^{-31/48}=(3v+4)^{-31/16}(3\bar{v}+4)^{-31/16}$, exactly what is observed in \eqref{5234b}.
\footnote{One can check the other singularity structures similarly.  One must be careful with $\zeta\rightarrow \infty$, remembering the above correlator has been dressed by some factors to move an operator to infinity.  It is best to start with \eqref{Oppp} and the definition of the cross ratio \eqref{CrossRatIntro}, and recognize that we are really counting powers of $z-z_1$ when exploring the $\zeta\rightarrow \infty$ singularity structure.\label{footnoteInfty}} 

In addition, we must dress the even bare twists to construct $\mathcal{O}_D$ and $\mathcal{O}_4$ in the integrand of \eqref{3234} -- see appendix \ref{app_def} for the lifts of these operators.  On the covering surface, we find
\vs{-5}\be\vs{-5}\begin{split}\label{5234e}
 \langle \mathcal{O}^\uparrow_D(t_2) \mathcal{O}^\uparrow_4(0)\rangle_t & =
\frac{1}{|a_{t_2}|^{\frac{5}{4}} |a_0|^{\frac{5}{8}}}\;\frac{1}{t_2^{\frac{5}{2}}\bar{t}_2^{\frac{5}{2}}} \\
& = 2^{-\frac{5}{4}}3^{-\frac{15}{8}}5^{-\frac{15}{8}}\;
\frac{(v+1)^5(2v-3)^{\frac{15}{4}}}{v^{\frac{5}{4}}(4v+3)^{\frac{45}{16}}}\;\,
\frac{(\bv+1)^5(2\bv-3)^{\frac{15}{4}}}{\bv^{\frac{5}{4}}(4\bv+3)^{\frac{45}{16}}} \ .
\end{split}\ee
Multiplying \eqref{5234b} and \eqref{5234e}, we find the correlator
\vs{-5}\be\vs{-5}\begin{split}\label{5234t}
&\langle\sigma_{5}(\infty,\bar{\infty})  {\mathcal{O}_D}(\zeta(v),\bar{\zeta}(\bv))
\sigma_3(1,1) \mathcal{O}_{4}(0,0) \rangle=\\
&2^{-\frac{8}{3}}3^{\frac{21}{10}}5^{-\frac{5}{6}} \;
\frac{(v+1)^{\frac{44}{5}}(2v-3)^{\frac{21}{5}}}{v^{\frac{5}{3}}(2v+3)^{\frac{4}{3}}(4v+3)^{\frac{19}{4}}}\;\,
\frac{(\bv+1)^{\frac{44}{5}}(2\bv-3)^{\frac{21}{5}}}{\bv^{\frac{5}{3}}(2\bv+3)^{\frac{4}{3}}(4\bv+3)^{\frac{19}{4}}} \ .\end{split}\ee

One may again check the powers of the linear polynomials in $v$ by looking at the lowest dimension output operator when certain OPE limits occur.  For example, when $v\rightarrow-3/4$ and the twist-4 is twisted down to a twist-3 (item \ref{item2}), the lowest dimension operator that can occur is a bare twist-3 because the operators on the cover for $\mO_D$ and $\mO_4$ are conjugates of each other, and so can annihilate, leaving an identity insertion on the cover.  The OPE has the general structure
\be
\mathcal{O}_D(\zeta)\;\mathcal{O}_4(0)\sim \zeta^{\Delta h} \bar{\zeta}^{\Delta\ti{h}} \sigma_{3}+\dots
\ee
up to an overall constant, where $\zeta^{\Delta h} \bar{\zeta}^{\Delta\ti{h}}$ must account for the scaling.  The left hand side has total conformal dimension $h_{\rm tot}=\tilde h_{\rm tot}=1+5/4=9/4$, while the bare twist-3 has conformal dimension $h_{\sigma_3}=\bar h_{\sigma_3}=(3-1/3)/4=2/3$. Thus, $\Delta h=\Delta\ti{h}=2/3-9/4=-19/12$.  However, because $\zeta\sim (4v+3)^3$, we expect a divergence of the form $(4v+3)^{-19/4}(4\bv+3)^{-19/4}$, exactly the singularity structure observed in \eqref{5234t}.  Similar considerations apply to the other limits.

We now state the perturbative integral to be performed.  Using \eqref{zetaOvnew} and \eqref{5234t}, we find 
\vs{-5}\be\begin{split}\label{vintgral435}
&\int d^2\zeta \langle\sigma_{5}(\infty,\bar{\infty})\;{\mathcal{O}_D}(\zeta(v),\bar{\zeta}(\bv))\; 
\sigma_3(1,1)\;\mathcal{O}_{4}(0,0) \rangle= \\
&\int d^2v\; (2)^{\frac{4}{3}}(3)^{\frac{41}{10}}(5)^{\frac{7}{6}} 
\frac{(v+1)^{\frac{9}{5}}v^{\frac{4}{3}}}{(2v+3)^{\frac{1}{3}}(4v+3)^{\frac{11}{4}}(3-2v)^{\frac{4}{5}}}\;
\frac{(\bv+1)^{\frac{9}{5}}\bv^{\frac{4}{3}}}{(2\bv+3)^{\frac{1}{3}}(4\bv+3)^{\frac{11}{4}}(3-2\bv)^{\frac{4}{5}}} \ .
\end{split}\ee
In section \ref{3pf534}, we directly address how to regularize the above integral, and extract the $\epsilon^0$ term.  However, the difficulty of performing the above integral leads us to a hybrid analytic/numeric approach, which allows us to analytically identify the divergences in $\epsilon$, even though we cannot analytically evaluate the full integral.  The integrated expression is given in terms of constants which are defined by analytic continuation.  These may be found numerically.  However, because analytic continuation is independent of the cutoffs, this numeric part does not interfere with the identification of the $\epsilon^0$ part of the integrals.   

\subsubsection{ The $w_0=2, w_1=n, w_\infty=n+2$ case}\label{sec_np2_n_2_Correlator}

We now consider an infinite class of correlators which we may integrate using purely analytic techniques. First, we note the simplification that we take advantage of.  Consider the choice $w_0=m$, $w_1=n$, and $w_{\infty}=m+n$, and recall that in perturbation theory, we will have an additional $w_2=2$ twist-2 deformation operator.  We see that we have a situation where the group product can just barely fuse to the identity.  The twists $\sigma_m$, $\sigma_2$, $\sigma_n$ can just barely join into a $\sigma_{m+n}$ to cancel the twist at infinity.  This is a consequence of the total ramifications just barely satisfying $(m-1)+(n-1)+(2-1)\geq m+n-1$, which we referred to as ramification subadditivity\footnote{in \cite{Liu:2006psh}, the same concept is called the index of each group element, and so in their language the terminology would be ``total index subadditivity''.} in \cite{Burrington:2025xsp}.  We refer to the case where this inequality is barely satisfied as the ``saturated case''.  Such examples have been seen in the literature before in the context of $S_N$ orbifold CFTs \cite{Pakman:2009ab}.  In this case, the form of $t_2$ in \eqref{t2ofv} simplifies to
\vs{-5}\be
t_2=\frac{\left(m+mv\right) }{(1+v)\left(m-nv\right)}=\frac{m}{m-nv} \ .
\ee
We see that a factor of $(1+v)$ has canceled, and so the relationship between $t_2$ and $v$ is now one-to-one.  This simplification at its root is the restriction on the type of group products that can occur as the twist-2 approaches the other twists, and limits the possible crossing channels in the 4-point function.  For example, in the product of $\sigma_{m}$, $\sigma_{2}$, $\sigma_{n}$, the $\sigma_{2}$ may not approach the $\sigma_{n}$ and produce a $\sigma_{n-1}$: such a product could then only fuse with the $\sigma_{m}$ and give at most a $\sigma_{m+n-2}$, which cannot cancel the twist $\sigma_{m+n}$ at the remaining point.  Therefore, this crossing channel is excluded, and so the singularity structure of the 4-point function is simpler.  We find even more simplification when we choose $m=2$, and this will allow an analytic treatment.

We consider specifically the first order perturbation of a family of 3-point functions of the form 
\vs{-5}\be\label{3pfn2n2}
\langle \sigma_{n+2}(z_1,\zb_1)\;\sigma_n(z_2,\zb_2)\;\mO_D(z_3,\zb_3)\rangle=0
\ee
where, similar to the last case in section \ref{sec435Correlator}, the above 3-point function is zero only at the orbifold point.  Here, $\mO_D$ is the exactly marginal deformation operator in the twist-2 sector, however, its location is to be fixed.  Further, $\sigma_n$ are bare twist operators, and the integer $n\geq 3$ is chosen to be odd. Even values of $n$ may be analyzed in the same way, taking into account Ramond states on the cover dressed with cocycle factors -- see appendix \ref{app_co} for a brief overview. To explore the important features of the integration over the Hurwitz space, it suffices for us to focus on odd values of $n$ where insertions on the cover are simple.

At first order in perturbation theory, we have to evaluate the integrated correlator
\vs{-5}\be
\int d^2 z_D \langle \mO_D(z_D,\zb_D) \sigma_{n+2}(z_1,\zb_1)\;\sigma_n(z_2,\zb_2)\;\mO_D(z_3,\zb_3)\rangle\ ,\vs{-5}
\ee
and this correlator does not vanish.  As in \eqref{transInt}, we may change integration variables to the cross ratio $\zeta$, giving the perturbed 3-point function at first order
\vs{-5}\be\vs{-5}\begin{split}
&\hs{12}\int d^2z\; \big\langle  \sigma_{n+2}(z_1,\bar{z}_1)\;\mO_D(z_D,\bar{z}_D)\;
\sigma_n(z_2,\bar{z}_2)\;  \mO_D(z_3,\bar{z}_3) \big\rangle= \nn \\
&\left(\frac{z_{23}}{z_{12}z_{13}}\right)^{h_1}\left(\frac{z_{13}}{z_{12}z_{23}}
\right)^{h_2}\left(\frac{z_{12}}{z_{13}z_{23}}\right)^{h_3}
\left(\frac{\zb_{23}}{\zb_{12}\zb_{13}}\right)^{\hti_1}
\left(\frac{\zb_{13}}{\zb_{12}\zb_{23}}\right)^{\hti_2}
\left(\frac{\zb_{12}}{\zb_{13}\zb_{23}}\right)^{\hti_3} \label{5232}\\[2pt]
&\times \int d^2\zeta\;\big\langle \sigma_{n+2}(\infty,\bar{\infty})\;\mO_D(\zeta,\bar{\zeta})\;
\sigma_n(1,1)\; \mO_D(0,0)\big\rangle\ ,\nn
\end{split}\ee
where $\zeta$ is the cross ratio given by \eqref{CrossRatIntro}. 
The conformal dimensions of the three fixed operators $\sigma_{n+2}$, $\sigma_n$, and $\mO_D$ are, respectively
\vs{-5}\be
h_1=\hti_1=\frac{1}{4}\Big(n+2-\frac{1}{n+2}\Big)\ ,\qquad
h_2=\hti_2=\frac{1}{4}\Big(n-\frac{1}{n}\Big)\ ,\qquad h_3=\hti_3=1\ .\vs{-5}
\ee

The covering space map relevant for computing the function of the cross ratios is given by \eqref{mapSec3} and is of the form
\vs{-5}\be\label{eqzt}
\hat{z}(t)=\frac{f_2(t)}{f_1(t)}=1+\frac{(1-t)^n\left(2(t-1)(1+t+nt)-\left(2+nt(2+t+nt)\right)v\right)}{2(1+v)}\ ,\vs{-5}
\ee
where we have already substituted in $b_1=1, b_2=v$, since the covering space map \eqref{mapSec3} only depends on the ratio $b_2/b_1=v$.  Note, the equation $\hat{z}(t)=\hat{z}_0$ generically gives rise to polynomial equation of order $n+2$, and so this is an $s=n+2$ sheeted covering surface.     

Examining the generic case, see \cite[table 1]{Burrington:2025xsp}, there is an OPE limit associated with $v\rightarrow -1$, and is generically the situation where the twist-2 deformation approaches the twist-$(n+2)$ at infinity, twisting it up into a twist $(n+3)$.  This is one of the excluded crossing channels: given that the remaining twists in the correlator, a twist-$n$ and a twist-2, can at most fuse to a twist-$(n+1)$, and so cannot cancel the twist $(n+3)$ at infinity. This is a manifestation of the ramification subadditivity -- see \cite[app. D]{Burrington:2025xsp}.   In \eqref{eqzt}, this limit seems rather ill defined, and so at first one may think this is an excluded limit.  

However, the limit $v\rightarrow -1$ has a new interpretation.  We rewrite the covering map as
\be
\hat{z}(t)=-\frac{(n+1) (n+2) t^2 (t-1)^n}{2 (v+1)}+\Big(1+\frac{1}{2} (t-1)^n (n t (n t+t+2)+2)\Big)\, .
\ee
We see that as $v\rightarrow -1$, the function $\hat{z}(t)$ becomes large, except for values of $t$ where the numerator polynomial of the first term becomes close to 0: i.e. near $t=0$ and $t=1$.  Recall when covering space techniques were introduced \cite{Lunin:2000yv}, the base space $\hat{z}$ sphere is constructed from a pair of disks identified at radius $|\hat{z}|=1/\delta$ where $\delta$ is taken to 0 (and the coordinate transformation between these different discs is given by $\hat{z}=1/(\delta^2\ti{\hat{z}})$).  This patch, while large, can be entirely covered by a small patch near $t=0$, and separately by a patch near $t=1$, for $v$ sufficiently close to $-1$. 

Thus, the pre-images of the disc $|\hat{z}|<1/\delta$ have separated into two separate patches in the $t$ space for $v$ close to $-1$.  Near $t=0$ gives a patch which is a two-fold cover, seen from the $t^2$ behavior near this point, and near $t=1$ gives a patch which is an $n$-fold cover, seen from the $(t-1)^n$ behavior near this point.  This is interpreted as a ``split'' OPE where the twist-2 approaches the twist-$(n+2)$, splitting it into a twist-2 and a twist-$n$.  These separated twist-2 and twist-$n$ each correspond to the inverse group elements of the respective twist-2 and twist-$n$ in the original correlator, and corresponds to a pair of disjoint sphere covering surfaces.  For example, if the group structure appearing in the correlator is the product $(2,1)((n+2),(n+1)\dots 3)(1,3)(1,2,\dots (n+2))=e$, then we may consider the case where the operator associated with $(1,3)$ approaches the operator associated with $(1,2\dots(n+2))$, and in this OPE limit gives the product group element$(1,3)(1,2\dots (n+2))=(1,2)(3,4\dots(n+2))$.  After the limit is taken, the original correlator splits into a correlator with group structure $(2,1)(1,2)=e$ on one covering sphere (associated only with copies 1 and 2), and a correlator with group structure $((n+2),(n+1)\dots 3)(3,4,\dots(n+2))=e$ on a separate covering sphere (associated with the remaining $n$ copies).

Therefore, we see that the limit $v\rightarrow -1$ is an interesting OPE limit, as in \cite{Burrington:2025xsp}, only with a different interpretation from the generic case.  We expect to see the other interesting OPE limits corresponding to \cite[table 1]{Burrington:2025xsp} as well.  This will be easier to analyze momentarily.  For now, we continue analyzing the map.

The Wronskian of the map \eqref{eqzt} is given by
\vs{-5}\be
W=f_2'f_1-f_2f_1'= \frac{1}{2}(n+1)(n+2)(1-t)^{n-1}\,t\,(1+v)\,\bigl(2+t(nv-2)\bigr)\ ,
\ee
giving another way to identify
\vs{-5}\be
t_2 = \frac{2}{2-nv}\ .
\ee
Expanding the map near the ramified points $t=0,1,t_2,\infty$, respectively, we find
\be\begin{split}\label{mapexps}
& \hat{z}(t)=0+\frac{(1+n) (2+n)}{2(1+v)}\,t^2 \cdots\ ,\\
& \hat{z}(t)=1+\frac{(1+n) (2+n)\, v}{2(1+v)}\,(t-1)^n+\cdots\ ,\\
& \hat{z}(t)=1+\frac{n^n v^{n+1}(2+n-nv)}{(1+v)(-2+nv)^{n+1}}-\frac{n^{n-1}(1+n)(2+n) v^{n-1}}{2(1+v)(-2+nv)^{n-1}} \Big(t-\frac{2}{2-nv}\Big)^2+\cdots\ , \\
& \hat{z}(t)=-\frac{(1+n)(2-nv)}{2(1+v)}\,t^{n+2} + \cdots\ .
\end{split}\ee
We may easily read off the coefficients $a_i$ in equation \eqref{DeiCorrelatorIntro} to compute the correlator of the bare twist operators.  On the other hand, there are no coefficients $C_i$ to compute: the denominator polynomial has no zeros, and so the product $\prod |C_i|^{\frac{-c}{6}}$ is an empty product, which should be set to 1. The expansion near $t=t_2$ in \eqref{mapexps} directly gives the value of the cross ratio 
\be\label{zeta}
\zeta(v)= 1+\frac{n^n v^{n+1}(2+n-nv)}{(1+v)(-2+nv)^{n+1}}\ .
\ee
Note that $\zeta$ is controlled by $v$, and that for a given value of $\zeta$, there are generically $n+2$ distinct values of $v$.  This is again the connected Hurwitz number, given by $H=\!\!\!\min\limits_{i=0,\cdots,3}\! \big(w_i(s+1-w_i)\big)=(n+2)$.

One may analyze the above expression for $\zeta(v)$ similar to the last section, identifying other OPE limits.  For example, $v\rightarrow 0$ corresponds to $\zeta\rightarrow 1$, and because of the behavior $v^{n+1}$, we see that this is a case where the twist-2 approaches the twist-$n$, twisting it up to a twist-$(n+1)$.  This matches the identification from table 1 of \cite{Burrington:2025xsp}, and matches the expectations from the pure braid group.  Other limits of this nature can also be explored.  

The relevant $4$-point function of bare twist operators is found by setting $c=6$ in \eqref{DeiCorrelator}, and substituting the $a_i$ identified in \eqref{mapexps}, giving
\vs{-5}\be\vs{-5}\begin{split}\label{bareCorGenn}
&\langle\sigma_{(n+2)}(\infty,\bar{\infty})\;  \sigma_{2}(\zeta(v),\bar{\zeta}(\bar{v}))\; \sigma_n(1,1)\; \sigma_{2}(0,0) \rangle=\\[2pt]
& \frac{(n+2)^{\frac{1}{2}(n+3)}}{2^{3}\,n^{\frac{1}{2}(n+1)}}\left|\tfrac{(1+n)(2+n)}{2(1+v)}\right|^{-\frac{1}{4}}
\left|\tfrac{(1+n) (2+n)\, v}{2(1+v)}\right|^{-\frac{n-1}{2n}}
\left|\tfrac{(1+n)(2+n) (n v)^{n-1}}{2(1+v)(-2+nv)^{n-1}}\right|^{-\frac{1}{4}}\left|\tfrac{(1+n)\,(2-nv)}{2(1+v)}\right|^{\frac{n+1}{2(n+2)}}\ .
\end{split}\ee
The above result may be analyzed similarly to the bare twist correlator from the section \ref{sec435Correlator}, reproducing various OPE limits by considering crossing channels.  The limited operators allowed in the crossing channels may be seen as the absence of certain singularities above, making the correlator simpler.  

To construct deformation operators, we excite normalized (anti-) chiral primary operators at the location of the twist-2 fields with fractional modes of superconformal currents \cite{Lunin:2001pw}. The result is quoted in appendix \ref{app_def}, which gives the lift of the operators to the cover. On the covering space we obtain
\vs{-5}\be\begin{split}\label{CoverCorDD}
 \langle \mathcal{O}^{\uparrow}_D(t_2)\; \mathcal{O}^{\uparrow}_D(0)\rangle_t&=
\frac{1}{|a_{t_2}|^{\frac{5}{4}} |a_0|^{\frac{5}{4}}}\;
\frac{1}{t_2^{\frac{5}{2}}\bar{t}_2^{\frac{5}{2}}}\\[2pt]
&=\left|\frac{(1+n)(2+n) (n v)^{n-1}}{2(1+v)(-2+nv)^{n-1}}\right|^{\frac{5}{4}}\left|\frac{(1+n)(2+n)}{2(1+v)}\right|^{\frac{5}{4}}
\left|\frac{2-nv}{2}\right|^{\frac{5}{2}} \ .
\end{split}\ee
Taking the product of \eqref{bareCorGenn} and \eqref{CoverCorDD}, one finds $\langle \sigma_{n+2}(\infty) \sigma_{n}(1) \mathcal{O}_{D}(\zeta(v)) \mathcal{O}_D(0)\rangle$, which can be checked using OPE limits to reproduce the leading order singularity structure.  Taking into account the change in the measure
\be
\frac{d \zeta}{dv}=\frac{2(n^2+3n+2) (nv)^n}{(1+v)^2(2-nv)^{n+2}} \ ,
\ee
the perturbation integral in the last line of \eqref{5232} reads
\vs{-5}\be\begin{split}\label{rint}
&\int d^2\zeta\; \langle  \sigma_{n+2}(\infty,\bar{\infty})\;\mO_D(\zeta(v),\bar{\zeta}(\bar{v}))\;
\sigma_n(1,1)\;{\mO}_D(0,0) \rangle = \\[-2pt]
 \mathcal{N}_v &\int dv d\bv\; 
\frac{v^{\frac{(1+n)^2}{4n}}}{(1+v)^{\frac{(1+n)^2}{2n(2+n)}}(2-n\,v)^{\frac{(1+n)^2}{4(2+n)}}}\;
\frac{\bv^{\frac{(1+n)^2}{4n}}}{(1+\bv)^{\frac{(1+n)^2}{2n(2+n)}}(2-n\,\bv)^{\frac{(1+n)^2}{4(2+n)}}}\ , 
\end{split}\ee
where
\be
\mathcal{N}_v = 
2^{-\frac{1}{n(n+2)}}\, n\, (n+1)^{\frac{1}{n(n+2)}-1}\,
(n+2)^{\frac{1}{2}\left(n+\frac{1}{n}\right)}\ .
\ee
For later convenience, we define the variable
\vs{-5}\be\label{vq}
q = \frac{2(v+1)}{(n+2)\, v}\vs{-5}
\ee
which makes the integration easier to accomplish. We find
\vs{-5}\be\label{zetaq}
\zeta(q)=1+\frac{n^n((n+2)^2q-4(n+1))}{(n+2)^{n+2}q(q-1)^{n+1}}\ ,\qquad\qquad
t_2(q)=1+\frac{n}{(n+2)(q-1)}\ ,\vs{-5}
\ee
and
\vs{-5}\be\vs{-5}\begin{split}\label{qint}
&\int d^2\zeta\; \big\langle\sigma_{n+2}(\infty,\bar{\infty})\;\mO_D(\zeta(q),\bar{\zeta}(\bar{q}))\; \sigma_n(1,1)\;\mO_D(0,0) \big\rangle=  \\
 \mathcal{N}_q &\int dq d\bar{q}\;
 \frac{1}
     {q^{\frac{(n+1)^2}{2n(n+2)}}(1-q)^{\frac{(n+1)^2}{4(n+2)}}
      \big((n+2)q-2\big)^2}\;
 \frac{1}
     {\qb^{\frac{(n+1)^2}{2n(n+2)}} (1-\qb)^{\frac{(n+1)^2}{4(n+2)}}
     \big((n+2)\qb-2\big)^2}\ ,
\end{split}\ee
with 
\vs{-5}\begin{equation}\label{Nq}
    \mathcal{N}_q = n\,(n+2)\,(n+1)^{\frac{1}{n(n+2)}-1}\ .
\end{equation}

We turn to performing the above integral in the section \ref{3pf235}.  While it is nice to have the above integrand for general odd $n$, we find it more pedagogical to give the calculations for the $n=3$ case.  All steps in the procedure may be learned from this example, and we simply quote the major steps, and final answer for the general odd $n$ case.

\section{Structure Constant Deformations}\label{deltaC}

In this section we present some illustrative examples of deformation of structure constants in the $\mathrm{Sym}^N(T^4)$ CFT. In section \ref{sec_regulator}, we first describe how the excised disks on the base space are tracked onto the new integration variable (either $v$ or $q$), and then present our general strategy for the integration in detail. This strategy is applied to two cases in sections \ref{3pf235} and \ref{3pf534}. 

\subsection{Integration strategy}\label{sec_regulator}

In the previous section we have set up the integrals that must be performed to calculate the shift to the structure constant.  However, as mentioned in the introduction, the integral must be regulated.  We do this in the plane where the three operators are at finite locations, and the location of the deformation operator is parameterized by $z_D$.  The integral is performed over $z_D$ excluding disks of size $\epsilon$ around the three operator insertions.  For this regulator, the counter terms that cancel the $\epsilon$ divergences have been worked out in \cite{Burrington:2023vei}, where tracking this regulator to the $\zeta$ variable was performed in detail. 

However, we are now integrating over the map parameter $v$ \footnote{Or in the case of section \ref{sec_np2_n_2_Correlator}, $q$, which is related to $v$ -- see \eqref{vq}.  However, we call the map parameter ``$v$'' for brevity.} rather than the cross ratio $\zeta$.  Therefore, we must track this regulator carefully to the excisions in $v$ space.  The excluded regions around each of the fixed operator insertions in the $\zeta$ space have well defined pre-images under the change of variables $\zeta(v)$, defining the bounds of integration in the $v$ space.  The regulator $\epsilon$ is the smallest scale in the problem, and so gives a useful way of parameterizing these excisions in the $v$ space.    

To begin, we find it convenient to express the differences of the $z_i$ using magnitude and phase, defining
\vs{-10}\be
z_{12}=|z_{12}|e^{i\phi_{12}} \ , \qquad z_{23}=|z_{23}|e^{i\phi_{23}} \ , 
\qquad z_{13}=|z_{13}|e^{i\phi_{13}} \ .
\ee
Next, recall our definition of the cross ratio \eqref{CrossRatIntro}. 
This we can solve for $z_D$, or more conveniently $z_D-z_i$ where $i=1,2,3$.  
Doing so, we find
\vs{-5}\be\vs{-5}\begin{split}
z_D-z_3&=\frac{|z_{23}||z_{13}|}{|z_{12}|}\frac{e^{i(\phi_{23}+\phi_{13}-\phi_{12})}\zeta}{1+\frac{|z_{23}|}{|z_{12}|}e^{i(\phi_{23}-\phi_{12})}\zeta} \ ,\\
z_D-z_2&=\frac{|z_{23}||z_{12}|}{|z_{13}|}\frac{e^{i(\phi_{23}+\phi_{12}-\phi_{13})}(\zeta-1)}{1+\frac{|z_{23}|}{|z_{13}|}e^{i(\phi_{23}-\phi_{13})} (\zeta-1)}  \label{diskDef} \ ,\\
z_D-z_1&=-\frac{|z_{12}||z_{13}|}{|z_{23}|}\frac{e^{i(\phi_{12}+\phi_{13}-\phi_{23})}\frac{1}{\zeta}}{1+\frac{|z_{12}|}{|z_{23}|} e^{i(\phi_{12}-\phi_{23})}\frac{1}{\zeta}} \ . 
\end{split}\ee
The above allows one to organize expansions around these various points.  One may now substitute in $\zeta(v)$, and obtain a relationship between the disk boundaries $(z_D-z_i)=\epsilon e^{i\phi}$ and the preimages of these contours that we seek in $v$ space.  

Let us focus on the case where $z_{D}-z_3\rightarrow 0$; the other points follow similar arguments.  Since $\zeta(v)$ is known, it is the zeros $v_i$ of this function that need to be expanded around, keeping in mind that one needs to consider $v\rightarrow \infty$ as a possible zero (as it is in our examples).  Consider a zero of $\zeta(v)$ at a finite point, $\zeta(v_i)=0$.  Near this point, $\zeta(v)$ vanishes like a power law $(v-v_i)^k$, where the power is an integer.  This gives that the excised region near $v_i$ is at leading order a disk.  To find higher order corrections, we expand
\be \label{viholeexpand}
(v-v_i)=\delta e^{i\theta}(1+R_{1}\delta+R_2 \delta^2+ R_3\delta^3 \cdots) \ ,\vs{-5}
\ee  
where the $R_i$ are functions of $\theta$ which parameterize the deviation of the hole from being perfectly round, and $\delta$ is the radius of the excision in the $v$ plane at first order. One may then substitute the above expansion for $v$ into 
\be\label{trackExcision3}
|z_D-z_3|^2=\epsilon^2=\bigg(\frac{|z_{23}||z_{13}|}{|z_{12}|}\bigg)^2 \bigg| \frac{\zeta(v)}{1+\frac{|z_{23}|}{|z_{12}|}e^{i(\phi_{23}-\phi_{12})}\zeta(v)}\bigg|^2\ ,
\ee
and expand the right hand side in $\delta$.  The leading order term will give a relationship between $\delta$ and $\epsilon$, allowing us to write $\delta$ as proportional to some power of $\epsilon$.   The parameter $\delta$ acts as the natural control parameter in the $v$ plane.  The higher order functions $R_i$ are determined by requiring that the higher order terms in $\delta$ vanish.

Let us consider a concrete example.  From section \ref{sec435Correlator}, we have that the twist $(5,3,2,4)$ map \eqref{5324map} gives 
\vs{-5}\be \label{zetav_new}
\zeta(v)=-\frac{(4v+3)^3(3v^2+2v-3)}{(v+1)^6(2v-3)^4} \ .
\ee
We take $v_i=-3/4$ in \eqref{viholeexpand} substituted into \eqref{zetav_new}, which is then substituted into \eqref{trackExcision3}, and we expand the resulting expression.  We find at leading order
\be
\epsilon^2= \frac{2^{36}5^2}{3^{12}} \frac{|z_{13}|^2 |z_{23}|^2}{|z_{12}|^2}\delta^6 \ .\vs{-5}
\ee
The power of $\delta^6$ is intuitive: the cross ratio $\zeta\rightarrow 0$ as $(4v+3)^3$, and so the absolute value square goes to zero as $\delta^6$.  This allows us to identify
\vs{-5}\be
\delta=\frac{3^2}{2^6\cdot5^{\frac{1}{3}}} \left(\frac{|z_{12}|}{|z_{13}||z_{23}|}\right)^\frac{1}{3} \epsilon^{\frac{1}{3}} \vs{-5}
\ee
as the control parameter in the $v$ plane.  Expanding out several more terms, we obtain
\be\vs{-5}\begin{split}
& \left(\frac{|z_{23}||z_{13}|}{|z_{12}|}\right)^2 \bigg| \frac{\zeta(v)}{1+\frac{|z_{23}|}{|z_{12}|}e^{i(\phi_{23}-\phi_{12})}\zeta(v)}\bigg|^2
=\epsilon^2 \bigg( 1+ \Big(6R_1-\frac{128\cos(\theta)}{3}\Big)\delta \\[2pt]
& \qquad\qquad\quad + \Big(-\frac{1408}{15}+15R_1^2+6R_2-\frac{896}{3}R_1\cos(\theta)+\frac{49408}{45}\cos^2(\theta)\Big)\delta^2+\cdots\bigg)\ ,
\end{split}\ee
allowing for us to find
\vs{-5}\be
R_1=\frac{64}{9}\cos(\theta)\ , \qquad\qquad R_2= \frac{6016\cos^2(\theta)}{135}+\frac{704}{45}\ .\vs{-5}
\ee
One can iterate this process further to achieve arbitrarily high orders.  In this way, the control parameter $\epsilon$ allows us to find the shape of the excisions in the $v$ plane to any needed precision in (possibly fractional) powers of $\epsilon$.  For the zero of $\zeta(v)$ corresponding to $v=\infty$, one simply uses the expansion
\vs{-10}\be
v=-\frac{1}{\delta e^{i\theta}\left(1+R_1\delta+R_2\delta^2+\cdots\right)}\ ,\vs{-5}
\ee 
and expands similarly. 
This gives an excluded region near $v=\infty$.  

Importantly, none of our integrands have divergences near the zeros of $\zeta(v)$ except those which correspond to $t_2$ approaching one of the other ramified points.  Using the example above, the polynomial $(3v^2+2v-3)$ are locations in $v$ space where $\zeta(v)\rightarrow 0$.  However, these excisions will be $\epsilon^{1}$ sized holes at a place where the integrand is finite, and so correspond to convergent pieces in the integral which vanish as $\epsilon\rightarrow 0$, and can be safely ignored.  There is no possibility of an $\epsilon^0$ piece for these excisions.  

We therefore have an efficient way of parameterizing the excisions in $v$ space, and can expand them to any needed order, allowing us to determine the bounds of integration. 

To organize the integration, we consider doing the perturbation integral first using only the leading order in $\delta$ excisions.  This we will refer to as the \emph{simplified patch}.  After calculating the integral over the simplified patch, we may use the above expansion to calculate any corrections to the integral by correcting the domain of integration.  We outline the procedure below.  

We first consider the integral over the simplified patch, where the excisions are all disks. We note that the form of the integrals is always
\vs{-5}\be
\int d^2v \, f(v) g(\bar{v})\ ,\vs{-5}
\ee
which we address using the divergence theorem in complex coordinates
\be\label{div}
\int_R d^2v \, \left(\pa_v V^v+\pa_{\bar{v}} V^{\bar{v}}\right)=i\oint_{\pa R} \left(V^v d\bar{v}-V^{\bar{v}} dv\right)\ .\vs{-5}
\ee
Above, the boundary integral over $\pa R$ is done piecewise for disjoint boundaries.  If we can find a primitive of $f(v)$, i.e. solve
\be
\pa {\mathcal{F}}(v)=f(v)\ ,
\ee
then we may choose $V^v={\mathcal{F}}(v)g(\bar{v}), V^{\bar{v}}=0$ and obtain
\be
\int d^2v \, f(v) g(\bar{v})= i\oint_{\pa R} {\mathcal{F}}(v)g(\bar{v}) d\bar{v}\ .\vs{-5}
\ee
However, we must be careful when using the above.  If the integration giving ${\mathcal{F}}(v)$ has introduced any branch cuts, or if the integration allows implicit branch cuts in $g(\bar{v})$ to not be cancelled by corresponding cuts in ${\mathcal{F}}(v)$, then we must consider these branch cuts as part of the boundary $\pa R$ and integrate appropriately.  This is the main reason we use the simplified domain first: these branch cuts will connect excisions that are perfectly round disks, and so the analysis of the integrals along these cuts is simplified as much as possible.

Once these integrals are performed, one can then turn to the correction back to the exact domain which is given by a disjoint set of integrals of the form  
\vs{-5}\be\label{coorint}
\int_{{\rm cor},i}\! d^2v f(v) g(\bar{v}) =2 \int_{0}^{2\pi}\!\! d\theta \int_{R(\theta)}^\delta r dr f(v_i+re^{i\theta}) g(\bar{v}_i+re^{-i\theta})\ ,
\ee
where the function
\be
R(\theta)=\delta(1+R_1(\theta) \delta +R_2(\theta) \delta^2 \cdots)\, 
\ee
is the expansion in the neighborhood near $v_i$.  These integrals are localized to the regions near the $v_i$, i.e. the special points where $\zeta(v)$ approaches $0$, $1$, or $\infty$.  One may safely expand the integrand, perform the integral, and find the $\delta^0$ term (which is the same as the $\epsilon^0$ term because $\delta$ is proportional to a power of $\epsilon$).  This will give the correction back to the exact domain.  Similar considerations apply for excisions near $v=\infty$.

Of the two parts to the procedure, the integration over the simplified domain is more difficult because it contains more global concerns.  The correction back to the exact domain is in principle always possible, and uses controlled expansions.  We therefore analyze the integral \eqref{qint} first: these were chosen precisely because the primative of $f(v)$ can be found analytically. We will then consider the more subtle integral \eqref{vintgral435} in section \ref{3pf534}.

\subsection{\texorpdfstring{$\delta C_{\sigma_{n+2},\sigma_n,{\mathcal{O}_D}}$}{TEXT}}
\label{3pf235}

We start with the perturbation integral \eqref{qint} to be performed in the case from section \ref{sec_np2_n_2_Correlator}, which we repeat below for convenience
\vs{-5}\be\begin{split}\label{int_neq3}
 &\int d^2\zeta\; \big\langle\sigma_{n+2}(\infty,\bar{\infty})\;\mO_D(\zeta(q),\bar{\zeta}(\bar{q}))\;
 \sigma_n(1,1)\;\mO_D(0,0) \big\rangle=n\,(n+2)\,(n+1)^{\frac{1}{n(n+2)}-1}\\
 \times&\hs{-3}\int\hs{-3} dq d\bar{q}\;
\frac{1}
     {q^{\frac{(n+1)^2}{2n(n+2)}}(1-q)^{\frac{(n+1)^2}{4(n+2)}}
      \big((n+2)q-2\big)^2}\;
 \frac{1}
     {\qb^{\frac{(n+1)^2}{2n(n+2)}} (1-\qb)^{\frac{(n+1)^2}{4(n+2)}}
     \big((n+2)\qb-2\big)^2}\ .
\end{split}\ee

While one may perform the expansions and integrals for general odd values of $n$, we find it more instructive to set $n\!=\!3$.  All of the general features of the calculation are present in this case, and so it gives the essentials of the calculation without the need to manipulate cumbersome expressions.  
We will give the major milestones of the general $n$ calculation, and quote the final answer in section \ref{genn}.

Using \eqref{zetaq}, and setting $n=3$, we obtain
\begin{align} \label{zetaq_nis3}
\zeta(q)&=\frac{(5q-2)^3(25q^2-70q+54)}{3125q(q-1)^4}\ ,  &\zeta(q)-1=\frac{27(25q-16)}{3125q(q-1)^4}\ , \nn \\
t_2(q)&=\frac{(5q-2)}{5(q-1)}\ , & t_2(q)-1=\frac{3}{5(q-1)}\ . \vs{-5}
\end{align}
We see that the interesting points for the case at hand are at $q=0$, $q=2/5$, $q=1$, and $q=\infty$.  We use the procedure from section \ref{sec_regulator} to track the expansions in $\epsilon$ and find the excisions near these points.  The results are given in appendix \ref{Rtheta}.

\subsubsection{Integral over the simplified domain}\label{int_q_simp}

\begin{figure}[ht!]
\centering
\begin{tikzpicture}[scale=1.8, >=Stealth]

\definecolor{softblue}{RGB}{0, 105, 210}   

\tikzset{
    midarrow/.style={postaction={decorate, decoration={markings, mark=at position #1 with {\arrow{Stealth[length=1.5mm]}}}}},
    midarrow/.default=0.5,
    revarrow/.style={postaction={decorate, decoration={markings, mark=at position #1 with {\arrow{Stealth[length=1.5mm, reversed]}}}}},
    revarrow/.default=0.5
}

\def\eps{0.061}       
\def\epsii{0.06*3} 
\def\epsiii{0.06*4.5} 
\def\offset{0.03}    
\def\R{2.2}          

\fill[softblue!75, opacity=0.15, even odd rule] 
    (0,0) circle (\R)               
    (0,0) circle (\eps)             
    (2/5,0) circle (\epsii)         
    (1,0) circle (\epsiii)          
    (\epsiii+1, -\offset) rectangle (\R, \offset);

\draw[->, color=black, very thin] (-\R-0.3, 0) -- (\R+0.3, 0) node[right, color=black] {\small Re$\,(q)$};
\draw[->, color=black, very thin] (0, -\R-0.3) -- (0, \R+0.3) node[above, color=black] {\small Im$\,(q)$};

\filldraw[black] (0,0) circle (0.5pt);
\filldraw[black] (2/5,0) circle (0.5pt) node at (2/5, 0.07) {\tiny $2/5$};
\filldraw[black] (1,0) circle (0.5pt) node at (1, 0.1) {\scriptsize $1$};

\node[scale=0.7, red] at (16/25, 0) {$\times$};
\node[scale=0.7, red] at (7/5, {1/sqrt(5)}) {$\times$};
\node[scale=0.7, red] at (7/5, {-1/sqrt(5)}) {$\times$};

\draw[blue, thick, revarrow=0.3] (0,0) circle (\eps);
\node[blue] at (\eps-0.02, -\eps-0.05) {\scriptsize $\epsilon$};

\draw[blue, thick, revarrow=0.3] (2/5,0) circle (\epsii);
\node[blue] at (2/5+\epsii-0.02, -\epsii-0.04) {\scriptsize $\epsilon^{1\!/\!3}$};

\draw[blue, thick, revarrow=0.3] (1,0) circle (\epsiii);
\node[blue] at (1+\epsiii-0.02, -\epsiii) {\scriptsize $\epsilon^{1\!/\!4}$};

\draw[blue, thick, midarrow=0.15] (\R,0) arc (0:360:\R);
\node[blue] at (\R*0.69-\eps, \R*0.69-\eps){\scriptsize $1\!/\!\epsilon$};

\draw[softblue, thick, midarrow=0.6] (\epsiii+1, \offset) -- (\R, \offset);
\draw[softblue, thick, revarrow=0.4] (\epsiii+1, -\offset) -- (\R, -\offset);

\end{tikzpicture}
\caption{Integration domain over the $q$-plane. The shaded region indicates the domain of integration enclosed by the contours, excluding the singularities and the branch cuts. The red crosses indicate the ramification points at $\{\frac{16}{25}, \frac{7}{5}\pm\frac{i}{\sqrt{5}}\}$, whose associated contour contributions will be shown to vanish.}
\label{figcontourExact}
\end{figure}
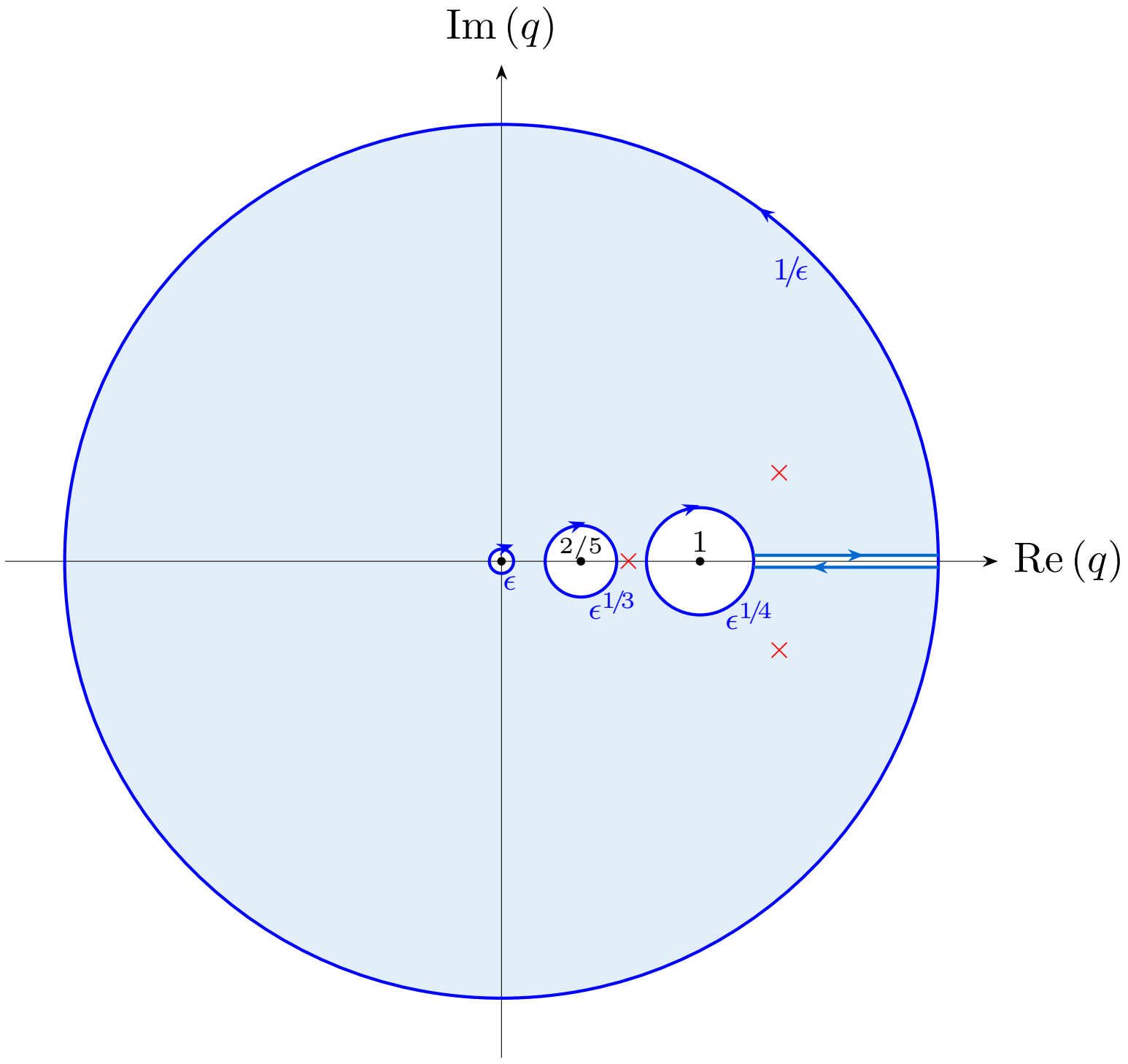
We now turn to performing the integral over the simplified domain, focusing on the $\epsilon^0$ part. We directly integrate the holomorphic function in \eqref{int_neq3} for $n=3$, and obtain
\be
\frac{1}{q^{\frac{8}{15}}(1-q)^{\frac{4}{5}}(2-5q)^2} =\pa_q\mathcal{F}(q)=\pa_q \bigg(\frac{5}{42}
\bigg(q^{\frac{7}{15}}F\bigg(\genfrac{}{}{0pt}{}{\frac{7}{15},\frac{4}{5}}{\frac{22}{15}};q\bigg)+
7\frac{q^{\frac{7}{15}}(1-q)^{\frac{1}{5}}}{(2-5q)}\bigg)\bigg)\ ,\label{qderiv}
\ee
where $F\left(\genfrac{}{}{0pt}{}{a,b}{c};q\right)$ is the hypergeometric function. The non-zero component of the vector appearing in the divergence theorem \eqref{div} is therefore
\be
V^q\equiv\frac{(3)(5)}{(2)^{\frac{28}{15}}}\,
\frac{5}{42} \bigg(q^{\frac{7}{15}}F\bigg(\genfrac{}{}{0pt}{}{\frac{7}{15},\frac{4}{5}}{\frac{22}{15}};q\bigg)+
7\frac{q^{\frac{7}{15}}(1-q)^{\frac{1}{5}}}{(2-5q)}\bigg)
\frac{1}{\qb^{\frac{8}{15}}(1-\qb)^{\frac{4}{5}}(2-5\qb)^2} \label{qint_i} \ .\vs{-5}
\ee
The locations where the hypergeometric function has branch points are at $q=1$ and $q=\infty$. The point at $q=2/5$ is on the real axis between 0 and 1, and has only integer powers of $(2-5q)$ and $(2-5\qb)$ appearing in the integrand, and so this isolated singularity has no branch cuts going through it.  

We define
\vs{-5}\be\begin{split}
V^q=V^q_H+V^q_0\ ,\qquad &V^q_0 =\frac{(3)(5)}{(2)^{\frac{28}{15}}}\,
\frac{5}{6}\,\frac{q^{\frac{7}{15}}(1-q)^{\frac{1}{5}}}{(2-5q)}\;
\frac{1}{\qb^{\frac{8}{15}}(1-\qb)^{\frac{4}{5}}(2-5\qb)^2}\ ,\label{vzHdef}\\[-2pt]
&V^q_H=\frac{(3)(5)}{(2)^{\frac{28}{15}}}\,
\frac{5}{42}\, q^{\frac{7}{15}}F\left(\genfrac{}{}{0pt}{}{\frac{7}{15},
\frac{4}{5}}{\frac{22}{15}};q\right)\frac{1}{\qb^{\frac{8}{15}}(1-\qb)^{\frac{4}{5}}(2-5\qb)^2}\ .
\end{split}\ee
The function $V^q_0$ is well-defined on the entire plane: the powers of $q$ and $(1-q)$ differ from their antiholomorphic counterparts by integers.  Therefore, this part of the integral collapses to line integrals at the boundary of the excisions at $q=0$, $2/5$, 1, and $\infty$.  The function $V^q_H$ has no branch point at $q=0$ because the powers of $q$ and $\qb$ conspire: the difference in the exponents is an integer.  There is no branch point at $q=2/5$ as all powers are integers.  Therefore, we are left to address the branch cut from $q=1$ to $q=\infty$.

We start with an interesting observation. The hypergeometric function $F\left(\genfrac{}{}{0pt}{}{a,b}{c};q\right)$ is one of two solutions to the hypergeometric differential equation
\be
q(1-q) f''(q) + (c-(a+b+1)z)f'-abf=0\ .\vs{-5}
\ee
The other solution, expressed as a power series, is given by $q^{1-c}F\left(\genfrac{}{}{0pt}{}{1+a-c,1+b-c}{2-c};q\right)$.  For our case, this reads $q^{-\frac7{15}}F\left(\genfrac{}{}{0pt}{}{0,\frac{1}{3}}{\frac{8}{15}};q\right)\!=\!q^{-\frac7{15}}$, where the hypergeometric function has collapsed to 1 because a Pochhammer symbol $(0)_\ell=0$ unless $\ell=0$, in which case it is taken to be $(0)_{0}= 1$.  Thus, the other solution to the differential equation corresponds to the integration constant suppressed in \eqref{qderiv}. We note that our expression \eqref{vzHdef} is well adapted for expansion near $q=0$.  
We thus have to address how to expand this expression near $q=2/5$, $q=1,$ and $q=\infty$, and how to perform the integral along the branch cut from $q=1$ to $q=\infty$.

\subsubsection*{Integral along the branch cut}\label{int_branch}

We first consider the branch cut. We will use expressions that relate the local solutions to the hypergeometric equation to each other, known as the Kummer's 24 solutions, along with the associated connection formulas -- see \cite{Olver:2010ouy} in the online format. Using \cite[15.10.21]{Olver:2010ouy} we find
\vs{-5}\be
\!\!F\left(\genfrac{}{}{0pt}{}{\frac{7}{15},\frac{4}{5}}{\frac{22}{15}};q\right)\!=\!
\frac{\Gamma\left(\frac{22}{15}\right)\Gamma\left(\frac{1}{5}\right)}{\Gamma\left(1\right)\Gamma\left(\frac{2}{3}\right)}
F\left(\genfrac{}{}{0pt}{}{\frac{7}{15},\frac{4}{5}}{\frac{4}{5}};1-q\right) +
\frac{\Gamma\left(\frac{22}{15}\right)\Gamma\left(-\frac{1}{5}\right)}{\Gamma\left(\frac{7}{15}\right)
\Gamma\left(\frac{4}{5}\right)}(1-q)^{\frac{1}{5}}
F\left(\genfrac{}{}{0pt}{}{1,\frac{2}{3}}{\frac{6}{5}};1-q\right) \label{hyperID1}\ .
\ee
The first hypergeometric function on the RHS is periodic around $q=1$, while the second term has the appropriate branch cut.   Neither of the hypergeometric functions on the RHS is problematic along the real line from $q=1$ to $q=\infty$.  The only problematic term is $(1-q)^{\frac{1}{5}}$, which must be taken to be along the principle branch in the variable $\ti{q}=1-q$.  This principle branch is such that for $q$ real and slightly less than $1$, $(1-q)^{\frac{1}{5}}=1+\cdots$ is the real fifth root.  It is for this choice of branch that the identity  \eqref{hyperID1} is correct (hypergeometric functions with arguments along the real line between $0$ and 1 are real).

To explore $q>1$ on the real line, we simply interpret switching the variable in the term with the branch cut  
\be
F\left(\genfrac{}{}{0pt}{}{\frac{7}{15},\frac{4}{5}}{\frac{22}{15}};q\right)=
\frac{\Gamma\left(\frac{22}{15}\right)\Gamma\left(\frac{1}{5}\right)}{\Gamma\left(1\right)\Gamma\left(\frac{2}{3}\right)}
F\left(\genfrac{}{}{0pt}{}{\frac{7}{15},\frac{4}{5}}{\frac{4}{5}};1-q\right) +
\frac{\Gamma\left(\frac{22}{15}\right)\Gamma\left(-\frac{1}{5}\right)}{\Gamma\left(\frac{7}{15}\right)
\Gamma\left(\frac{4}{5}\right)}e^{-i \frac{\pi}{5}}(q-1)^{\frac{1}{5}}
F\left(\genfrac{}{}{0pt}{}{1,\frac{2}{3}}{\frac{6}{5}};1-q\right) \label{hyperID2}\ ,\vs{-5}
\ee
where
\vs{-5}\be
q=1+Re^{i\phi} \rightarrow (q-1)^{\frac{1}{5}}=R^{\frac{1}{5}} e^{i\frac{\phi}{5}}\ , \qquad \phi\in (0,2\pi)\ .
\ee
This guarantees that the same branch has been taken: it is real on the real $q$ axis with $q<1$, defined by $\phi=\pi$.  Furthermore, the cut is between $\phi=0$ and $\phi=2\pi$, i.e. the real $q$ axis with $q>1$. In fact, identity \eqref{hyperID2} can be used to find the discontinuity of the hypergeometric function across the real axis $q>1$, which comes only from the second term on the RHS, evaluating at $\phi=0$ and $\phi=2\pi$ and taking the difference.  We obtain
\be\vs{-5}\begin{split}
&\lim_{\epsilon\rightarrow 0} \bigg(F\bigg(\genfrac{}{}{0pt}{}{\frac{7}{15},
\frac{4}{5}}{\frac{22}{15}};x+i\varepsilon\bigg)-F\bigg(\genfrac{}{}{0pt}{}{\frac{7}{15},\frac{4}{5}}{\frac{22}{15}};x-i\varepsilon\bigg)\bigg)  \\
&\hs{100}=\frac{\Gamma\left(\frac{22}{15}\right)\Gamma\left(-\frac{1}{5}\right)}
{\Gamma\left(\frac{7}{15}\right)\Gamma\left(\frac{4}{5}\right)}(-2i)\sin\left(\frac{\pi}{5}\right)(x-1)^{\frac{1}{5}}
F\bigg(\genfrac{}{}{0pt}{}{1,\frac{2}{3}}{\frac{6}{5}};1-x\bigg) \ ,
\end{split}\ee  
where we parametrised the real axis as $q=x$ and the above equality holds for $x>1$. It should be noted that this expression is identical to \cite[15.2.3]{Olver:2010ouy}, multiplied by some $\Gamma$ to turn ${\mathbf F}$ into $F$ functions in their notation, and using the identity $\Gamma(-z)=\frac{\pi}{-\sin(\pi z)\Gamma(1+z)}$.

We are more concerned with the change to the function $V^q_H$ \eqref{vzHdef} as we circle the point $q=1$, which has contributions from both the holomorphic and antiholomorphic sides. Inserting eq. \eqref{hyperID2}, we find
\be\begin{split}
V^q_H=\frac{(3)(5)}{(2)^{\frac{28}{15}}}\,&\frac{5}{42}\, q^{\frac{7}{15}}\bigg(
\frac{\Gamma\left(\frac{22}{15}\right)\Gamma\left(\frac{1}{5}\right)}
{\Gamma\left(1\right)\Gamma\left(\frac{2}{3}\right)}
F\bigg(\genfrac{}{}{0pt}{}{\frac{7}{15},\frac{4}{5}}{\frac{4}{5}};1-q\bigg) +\\
&\;\;\;\frac{\Gamma\left(\frac{22}{15}\right)\Gamma\left(-\frac{1}{5}\right)}
{\Gamma\left(\frac{7}{15}\right)\Gamma\left(\frac{4}{5}\right)}e^{-i \frac{\pi}{5}}(q-1)^{\frac{1}{5}}
F\bigg(\genfrac{}{}{0pt}{}{1,\frac{2}{3}}{\frac{6}{5}};1-q\bigg)\bigg) 
 \times \frac{e^{-i\frac{4\pi}{5}}}{\qb^{\frac{8}{15}}(\qb-1)^{\frac{4}{5}}(2-5\qb)^2}\ ,\label{VqH}
\end{split}\ee
where we have adjusted the order of $(1-\qb)$ to $(\qb-1)$ using the same type of branch cut argument from before.  Interestingly, the second term on the RHS is now periodic with $q=1+R e^{i\phi}$ as $\phi$ ranges from $0$ to $2\pi$.  Thus, this term cancels above and below the cut along the real $q$ axis with $q>1$.  The integral along the top of the cut is performed outward, the integral along the bottom of the cut is performed inward, and so the integration from a position near $q=1$ to near $q=\infty$ is done only with the first term on the RHS of \eqref{VqH}
\be
\frac{(3)(5)}{(2)^{\frac{28}{15}}}\,\frac{5}{42}\, x^\frac{7}{15}\; \frac{(-2i)\sin\left(\frac{4\pi}{5}\right)}
{x^{\frac{8}{15}}(x-1)^{\frac{4}{5}}(2-5x)^2}\;\frac{\Gamma\left(\frac{22}{15}\right)
\Gamma\left(\frac{1}{5}\right)}{\Gamma\left(1\right)\Gamma\left(\frac{2}{3}\right)}\;
F\left(\genfrac{}{}{0pt}{}{\frac{7}{15},\frac{4}{5}}{\frac{4}{5}};1-x\right) \ .
\ee
Finally, we notice that the hypergeometric series is particularly simple.  Since $F\left(\genfrac{}{}{0pt}{}{a,b}{b};1-x\right)=x^{-a}$, the integration along the cut has an integrand
\be
\frac{(3)(5)}{(2)^{\frac{28}{15}}}\,\frac{5}{42}\; \frac{(-2i)\sin\left(\frac{4\pi}{5}\right)}
{x^{\frac{8}{15}}(x-1)^{\frac{4}{5}}(2-5x)^2}\;\frac{\Gamma\left(\frac{22}{15}\right)
\Gamma\left(\frac{1}{5}\right)}{\Gamma\left(1\right)\Gamma\left(\frac{2}{3}\right)}\ .\vs{-5}
\ee

Thus, we have that the integral to perform is 
\vs{-5}{\begin{align}\label{VHint}
&\lim_{\varepsilon=0}\int i\big(V^q_H(x+i\varepsilon)- V^q_H(x-i\varepsilon)\big)d\qb \\
&=\frac{(3)(5)}{(2)^{\frac{28}{15}}}\,\frac{5(2)\sin\left(\frac{4\pi}{5}\right)}{42}\;
\frac{\Gamma\left(\frac{22}{15}\right)\Gamma\left(\frac{1}{5}\right)}
{\Gamma\left(1\right)\Gamma\left(\frac{2}{3}\right)}\;
\int_{x_{\rm min}}^{x_{\rm max}}\!\frac{dx }{x^{\frac{8}{15}}(x-1)^{\frac{4}{5}}(2-5x)^2}\nn\\
&=\frac{(3)(5)}{(2)^{\frac{28}{15}}}\,\frac{5(2)\sin\left(\frac{4\pi}{5}\right)}{42}\;
\frac{\Gamma\left(\frac{22}{15}\right)\Gamma\left(\frac{1}{5}\right)}{\Gamma\left(1\right)\Gamma\left(\frac{2}{3}\right)}
\bigg[\frac{5}{18}\bigg((x-1)^{\frac{1}{5}}F\bigg(\genfrac{}{}{0pt}{}{\frac{1}{5},\frac{8}{15}}{\frac{6}{5}};1-x\bigg)+
\frac{3(x-1)^{\frac{1}{5}}x^{\frac{7}{15}}}{5x-2}\bigg)\bigg]_{x_{\rm min}}^{x_{\rm max}}\ ,\nn
\end{align}

\noindent where the bounds on $x$ depend on the excision holes around $q=1$ and $q=\infty$.  These are obtained from \eqref{R1} and \eqref{Rinf}, and are respectively
\begin{align}
x_{\rm min}=1+ \bigg(\frac{3}{5}\bigg)^{\frac{5}{4}}
\bigg( \frac{|z_{23}|}{|z_{13}||z_{12}|}\bigg)^\frac{1}{4}\epsilon^{\frac{1}{4}}\ ,
\qquad\qquad  x_{\rm max}= \bigg(\frac{3}{5}\bigg)^{\frac{3}{4}}
\bigg( \frac{|z_{23}||z_{12}|}{|z_{13}|}\bigg)^\frac{1}{4}\frac{1}{\epsilon^{\frac{1}{4}}}\ ,
\end{align}
for the simplified domain of integration.  We only wish to extract the constant in $\epsilon$ piece of this integral.  We note, at the bottom bound of integration, the integral goes to zero as $\epsilon^{\frac{1}{20}}$ and so does not have any constant in $\epsilon$ piece.  Near $x_{\rm max}$, $x$ is large and we may expand near this point.  We use \cite[15.10.25]{Olver:2010ouy} to find
\be\vs{-5}\begin{split}
F\bigg(\genfrac{}{}{0pt}{}{\frac{1}{5},\frac{8}{15}}{\frac{6}{5}};1-x\bigg)
&=\frac{\Gamma\left(\frac{6}{5}\right)\Gamma\left(\frac{1}{3}\right)}
{\Gamma\left(\frac{8}{15}\right)\Gamma(1)}\, (x-1)^{-\frac{1}{5}}\,
F\bigg(\genfrac{}{}{0pt}{}{\frac{1}{5},0}{\frac{2}{3}};\frac{1}{1-x}\bigg)+\\
&\hs{120}\frac{\Gamma\left(\frac{6}{5}\right)\Gamma\left(-\frac{1}{3}\right)}{\Gamma\left(\frac{1}{5}\right)
\Gamma\left(\frac{2}{3}\right)}\, (x-1)^{-\frac{8}{15}}\,
F\bigg(\genfrac{}{}{0pt}{}{\frac{1}{3},\frac{8}{15}}{\frac{4}{3}};\frac{1}{1-x}\bigg)\ ,
\end{split}\ee
where the branches are chosen so that the hypergeometric function on the left is real when $x$ is real and $x>1$.   
The first term on the RHS, when plugged back into \eqref{VHint}, yields a constant, i.e. $\epsilon^0$, term.
The second term on the RHS, when inserted in \eqref{VHint}, multiplied by $(x-1)^{\frac{1}{5}}$, and combined with $\frac{3(x-1)^{\frac{1}{5}}x^{\frac{7}{15}}}{5x-2}$, gives a function that converges as $x^{-\frac73}$.  
Therefore, this term represents a piece that vanishes as epsilon goes to zero.

The integral \eqref{VHint} thus reduces to
\be\label{int_bcut}
\sim \frac{(3)(5)}{(2)^{\frac{28}{15}}}\,\frac{5}{42}\;
\frac{\Gamma\left(\frac{22}{15}\right)\Gamma\left(\frac{1}{5}\right)}{\Gamma\left(\frac{2}{3}\right)}\;
2\sin\left(\frac{4\pi}{5}\right)\frac{5}{18}\;\left[\frac{\Gamma\left(\frac{6}{5}\right)\Gamma\left(\frac{1}{3}\right)}{\Gamma\left(\frac{8}{15}\right)}\ \right],\vs{-5}
\ee
where $\sim$ means keeping only the $\epsilon^0$ term.  The $x$ integral in \eqref{VHint} does not need to be regulated, and so one may check this part of the computation numerically, and find agreement with $\int_{1}^{\infty}\!\frac{dx }{x^{\frac{8}{15}}(x-1)^{\frac{4}{5}}(2-5x)^2}$ and the term in square brackets in the above result.

\subsubsection*{Integrals around disks}\label{int_disks}

We next perform integrals around the disk excisions, integrating $V^q$ in \eqref{qint_i} along these contours.  We note that the excisions near $q=q_{\pm}$ and $q=16/25$ are small contours, and $V^q$ is finite at these points.  We thus obtain strictly convergent pieces as $\epsilon\rightarrow 0$ for these contours, and so no $\epsilon^0$ contribution.  As for the other excisions, it is shown in appendix \ref{HandoffConstants} that only those with integer power divergences can have $\epsilon^0$ terms -- see the discussion after \eqref{Vvcont}.  However, it is useful to see this come about in some examples, which we do here.  

Consider the excision near $q=0$, given by \eqref{Rzero}
\vs{-5}\be
q=\frac{2^4\,3^3}{5^5}\,\frac{|z_{23}|}{|z_{12}||z_{13}|}\,\epsilon\, e^{i\theta} \ .\vs{-5}
\ee 
Substituting this into $V^q$ \eqref{qint_i} and expanding in $\epsilon$ we find
\vs{-5}\be
d\qb \; V^q =-i\,d\theta\;\frac{(3)(5)}{(2)^{\frac{28}{15}}}\frac{2^4\,3^3}{5^5}\,\frac{|z_{23}|}{|z_{12}||z_{13}|}\,\epsilon\,
e^{-i\theta} \bigg(e^{i\theta}\bigg(\frac{|z_{23}|}{|z_{12}||z_{13}|}\bigg)^{-\frac{1}{15}}
\epsilon^{-\frac{1}{15}}+ \mathcal{O}\Big(\epsilon^{\frac{14}{15}}\Big) \bigg)\ .\vs{-5}
\ee 
This contour therefore contributes terms of the form $\epsilon^{\frac{14}{15}+n}$ where $n$ is a positive integer.  However, no $\epsilon^0$ term appears.

Similar analysis holds at $q=1$ \eqref{R1}. Using
\vs{-5}\be
q=1+\Big(\frac{3}{5}\Big)^{\frac{5}{4}} \left(\frac{|z_{23}|}{|z_{13}||z_{12}|}\right)^{\frac{1}{4}}
\epsilon^{\frac{1}{4}}\, e^{i\theta}\ ,\vs{-10}
\ee
and\vs{-5}\be\vs{-5}\begin{split}
F\left(\genfrac{}{}{0pt}{}{\frac{7}{15},\frac{4}{5}}{\frac{22}{15}};q\right)&=
\bigg(\frac{\Gamma\left(\frac{22}{15}\right)\Gamma\left(\frac{1}{5}\right)}
{\Gamma\left(1\right)\Gamma\left(\frac{2}{3}\right)}
F\left(\genfrac{}{}{0pt}{}{\frac{7}{15},\frac{4}{5}}{\frac{4}{5}};1-q\right)\\
& \hs{70} +\frac{\Gamma\left(\frac{22}{15}\right)
\Gamma\left(-\frac{1}{5}\right)}{\Gamma\left(\frac{7}{15}\right)
\Gamma\left(\frac{4}{5}\right)}e^{-i \frac{\pi}{5}}(q-1)^{\frac{1}{5}}
F\left(\genfrac{}{}{0pt}{}{1,\frac{2}{3}}{\frac{6}{5}};1-q\right)\bigg)\ ,
\end{split}\ee 
we find that $d\qb \; V^q $ has two power series.  Consider the first hypergeometric series above, which again is of the form $F\left(\genfrac{}{}{0pt}{}{a,b}{b};1-x\right)=x^{-a}$, which cancels the power of $q^{\frac{7}{15}}$ in the definition of $V^q$ \eqref{qint_i}.  This effectively makes this term an ``integration constant'', and is a case where the $\Delta C_{ij}$ from appendix \ref{HandoffConstants} may be calculated analytically.  This term leads to a power series of the form $\epsilon^{\frac{1}{20}+\frac{n}{4}}$, and so has no $\epsilon^0$ term.  The other contribution comes from the second hypergeometric series above combined with $7\frac{q^{\frac{7}{15}}(1-q)^{\frac{1}{5}}}{(2-5q)}$ in \eqref{qint_i}.  This series contains terms of the form $\epsilon^{\frac{2}{20}+\frac{n}{4}}$, and so again has no $\epsilon^0$ term.  The branch cut discontinuity at $\theta=0$ does contribute by a multiplicative constant, effectively by integrating over fractional powers of $e^{i\theta}$ around the excision, however, it does not affect the order in $\epsilon$, which is strictly dictated by the fixed radius excisions of the simplified domain.  

Examining $q=\infty$ \eqref{Rinf}, we have
\vs{-5}\be
q=\Big(\frac{3}{5}\Big)^{\frac{3}{4}}\left(\frac{|z_{13}|}{|z_{12}||z_{23}|}\right)^{-\frac{1}{4}}
\epsilon^{-\frac{1}{4}}\, e^{i\theta}\vs{-10}
\ee
and
\be
\hs{-5}F\bigg(\genfrac{}{}{0pt}{}{\frac{7}{15},\frac{4}{5}}{\frac{22}{15}};q\bigg)\!\!=\! 
\frac{\Gamma\left(\frac{22}{15}\right)\Gamma\left(\frac{1}{3}\right)}
{\Gamma\left(\frac{4}{5}\right)\Gamma(1)}e^{i\pi\frac{7}{15}}q^{-\frac{7}{15}}
F\bigg(\genfrac{}{}{0pt}{}{\frac{7}{15},0}{\frac{2}{3}};\frac{1}{q}\bigg)\!+
\frac{\Gamma\left(\frac{22}{15}\right)\Gamma\left(-\frac{1}{3}\right)}
{\Gamma\left(\frac{7}{15}\right)\Gamma\left(\frac{2}{3}\right)}e^{i\pi\frac{4}{5}}q^{-\frac{4}{5}}
F\bigg(\genfrac{}{}{0pt}{}{\frac{1}{3},\frac{4}{5}}{\frac{4}{3}};\frac{1}{q}\bigg)\ .
\ee
The first term on the RHS gives a series with powers $\epsilon^{\frac{7}{12}+\frac{n}{4}}$ in $d\qb \,V^q $, while the second term combines with $7\frac{q^{\frac{7}{15}}(1-q)^{\frac{1}{5}}}{(2-5q)}$ to give a series with powers $\epsilon^{\frac{5}{12}+\frac{n}{4}}$. There is again no $\epsilon^0$ contribution.

As guaranteed from the general analysis in appendix \ref{HandoffConstants}, the only possible contribution to the $\epsilon^0$ term comes from the location $q=2/5$ because this is the only location which has an integer power law divergence: it is the only location which does not suffer ``power law mismatch'' which misses the $\epsilon^0$ term.  Near this point, we have\vs{-5}
\be
q=\frac{2}{5}+\frac{3}{5^{\frac{4}{3}}}\left(\frac{|z_{12}|}{|z_{23}||z_{13}|}\right)^{\frac{1}{3}}\epsilon^{\frac{1}{3}}e^{i\theta} \ .
\ee
Integrating around the contour, we find
\vs{-5}\be
(3)(5)(2)^{-\frac{28}{15}}\,i\int d\qb\; V^q\sim 0\ ,\vs{-5}
\ee
where by $\sim$ we mean keeping the $\epsilon^0$ part, and remembering that we are performing the integral clockwise, from $2\pi$ to $0$ to orient the contour correctly.  This result is not too difficult to understand.  The general expression for $V^q$ is a product between the holomorphic primitive \eqref{qderiv} and $\qb^{-\frac{8}{15}}(1-\qb)^{-\frac{4}{5}}(2-5\qb)^{-2}$.  We consider this antiholomorphic part times the measure of the contour integral $d\qb=-i\delta e^{-i\theta} d\theta$ where $\delta$ is the radius of the excision in the $q$ plane at $q=2/5$.  We see that $\qb^{-\frac{8}{15}}(1-\qb)^{-\frac{4}{5}}(2-5\qb)^{-2}d\qb$ behaves at leading order as $\delta^{-1} e^{i\theta}d\theta$.  The corrections to this from both the holomorphic and antiholomorphic part may be arranged in a power series expansion with terms in the form $(2-5q)^a(2-5\qb)^b\sim \delta^a e^{i\theta a} \delta^{b}e^{-i\theta b}$.  To have both the power of $\delta$ cancel (which is proportional to a power of $\epsilon$) and the Fourier mode be zero to survive the integration, we must take the term $a=0,b=1$. Expanding $\qb^{-\frac{8}{15}}(1-\qb)^{-\frac{4}{5}}$ near $q=2/5$ we have
\vs{-5}\be
\qb^{-\frac{8}{15}}(1-\qb)^{-\frac{4}{5}}=\frac{(5)^{\frac{4}{3}}}{(2)^{\frac{8}{15}}(3)^{\frac{4}{5}}} \Big(1+\frac{25}{9}\Big(\qb-\frac{2}{5}\Big)^2 +\cdots \Big)\vs{-5}
\ee
and so no $\left(\qb-\frac{2}{5}\right)^1$ is present.  This guarantees that the $\epsilon^0$ term will be zero, and in fact this result persists for general values of $n$ because
\vs{-5}\be \label{SimpContourn}
\qb^{\frac{-(n+1)^2}{2n(n+2)}} (1-\qb)^{\frac{-(n+1)^2}{4(n+2)}}=\Big(\frac{2}{n+2}\Big)^{-\frac{(n+1)^2}{2n(n+2)}}\Big(1+\frac{(n+2)^2(n+1)^2}{16n^2} \Big(\qb-\frac{2}{n+2}\Big)^2+ \cdots \Big) \ .\vs{-5}
\ee

All in all, we conclude that the only non-vanishing contribution from the simplified domain to the perturbed structure constant comes from the branch cut and is given by \eqref{int_bcut}.

\subsubsection{Corrections back to the exact domain}\label{int_q_exact}
We now turn our attention to computing the corrections to the simplified domain of integration.  
Consider the integral \eqref{int_neq3} around $q=0$, setting $n=3$. 
The correction integral, defined in \eqref{coorint}, is given by
\vs{-5}\be\vs{-5}\begin{split}
&\frac{(3)(5)}{(2)^{\frac{28}{15}}} \int_{\rm{cor},0}\! dq d\bar{q}\, \frac{1}{q^{\frac{8}{15}}(1-q)^{\frac{4}{5}}(2-5q)^2}\;
\frac{1}{\qb^{\frac{8}{15}}(1-\qb)^{\frac{4}{5}}(2-5\qb)^2} \\[2pt]
 =\, &\frac{(3)(5)}{(2)^{\frac{28}{15}}}\,2 \int_{\theta=0}^{2\pi}\! d\theta \int_{R(\theta)}^{R_{\rm simp}}\!\! dr\,
\frac{1}{r^{\frac{1}{15}}(1+r^2-2r\cos(\theta))^{\frac{4}{5}}(25r^2+r-20r\cos(\theta))^2} \ ,
\end{split}\ee
where $R(\theta)$ is given by \eqref{Rzero} and 
\vs{-5}\be
R_{\rm simp}= \frac{(2)^4(3)^3}{5^5}\,\frac{|z_{23}|}{|z_{12}||z_{13}|}\,\epsilon\ .\vs{-5}
\ee
Both the upper and lower bounds go to zero as $\epsilon\to0$, and so we may expand the above expression for small $r$.  This allows us to do the integral in a rather straightforward way.  The leading order of the $r$ integral goes like $r^{\frac{14}{15}}$ and so is convergent on both bounds of integration as $\epsilon\to0$.  More importantly, the expansion is of the form $\epsilon^{\frac{29}{15}}$ times some positive integer powers $\epsilon^n$: the integral over $\theta$ makes some of these terms zero as well.  However, such an expansion never has an $\epsilon^0$ term.  Similar comments hold for the corrections near $q=1$ and $q=\infty$, simply because only fractional powers of $\epsilon$ appear, missing the integer power $\epsilon^0$.

The only remaining possibility is the correction near $q=2/5$, which, as promised in appendix \ref{HandoffConstants}, is the only singularity in $V^q$ with an integer power divergence. We have   
\vs{-5}\be\vs{-5}\begin{split}\label{corr25}
&  \frac{(3)(5)}{(2)^{\frac{28}{15}}} \int_{\rm{cor},2/5}\!\! dq d\bar{q}\, \frac{1}{q^{\frac{8}{15}}(1-q)^{\frac{4}{5}}(2-5q)^2}\;
\frac{1}{\qb^{\frac{8}{15}}(1-\qb)^{\frac{4}{5}}(2-5\qb)^2} \\[2pt]
 =\,& \frac{(3)(5)}{(2)^{\frac{28}{15}}}\,2 \int_{\theta=0}^{2\pi}\! d\theta \int_{R(\theta)}^{R_{\rm simp}}\!\! dr\,
 \frac{1}{625r^{3}\left(\frac{4}{25}+r^2+\frac{4}{5}r\cos(\theta)\right)^{\frac{8}{15}}\left(\frac{9}{25}+r^2-\frac{6}{5}r\cos(\theta)\right)} \, ,
\end{split}\ee
where now $R(\theta)$ is given by \eqref{R25}, and
\vs{-5}\be
R_{\rm simp}=
\frac{3}{5^{\frac{4}{3}}}\left(\frac{|z_{12}|}{|z_{23}||z_{13}|}\right)^{\frac{1}{3}}\epsilon^{\frac{1}{3}} \ .\vs{-5}
\ee
One may again expand the integrand for small $r$.  Positive powers of $r$ will simply represent a convergent function integrated over a vanishingly small domain, and so give only order $\epsilon^{\frac{1}{3}}$ or higher powers.  Keeping only the negative powers of $r$ we may perform the $r$ integral in \eqref{corr25}, which gives the terms 
\vs{-5}\be
\frac{(3)(5)}{(2)^{\frac{28}{15}}}\! \int_{0}^{2\pi}\hs{-5} d\theta
\bigg(\frac{5}{2^{\frac{31}{15}}3^{\frac{18}{5}}} \frac{|z_{12}|^{-\frac{1}{3}}}
{|z_{23}|^{-\frac{1}{3}}|z_{13}|^{-\frac{-1}{3}}}\cos(\theta) 
\epsilon^{-\frac{1}{3}}\!+\!\frac{13}{(2)^{\frac{46}{15}}(3)^{\frac{13}{5}}(5)^{\frac{1}{3}}}
\big(\cos^2(\theta)-\tfrac{1}{2}\big)\epsilon^0+\cdots\bigg)\!\sim\! 0\ ,
\ee
where in the last step we note that the $\theta$ integral eliminates these terms, leaving no $\epsilon^0$ term.  Thus, there are no corrections to the simplified patch of integration. 
Hence, we conclude that the only non-trivial contribution to the first order perturbation integral of $\delta C_{\sigma_5,\sigma_3,\mO_D}$ comes from the branch cut and is given by \eqref{int_bcut}.

\subsubsection{The general case}\label{genn}

We now consider the perturbation integral \eqref{int_neq3} for generic odd $n$. To begin, we compute the primitive of the holomorphic part of the integrand
\vs{-5}\be\vs{-5}\begin{split}\label{qderivgen}
 &\frac{1}
     {q^{\frac{(n+1)^2}{2n(n+2)}}(1-q)^{\frac{(n+1)^2}{4(n+2)}}
      \big((n+2)q-2\big)^2} =\pa_{q} \Bigg[q^{-\frac{(n+1)^2}{2n(n+2)}+1}\\[2pt]
&\quad\Bigg(\frac{(n+2)(n-1)^2}{4n(n^2+2n-1)} F\Bigg(\genfrac{}{}{0pt}{}{\Big(1-\frac{(n+1)^2}{2n(n+2)}\Big),
\Big(\frac{(n+1)^2}{4(n+2)}\Big)}{ \Big(2-\frac{(n+1)^2}{2n(n+2)}\Big)};q\Bigg)+
\frac{(n+2)}{2n}\frac{(1-q)^{-\frac{(n+1)^2}{4(n+2)}+1}}{(2-(n+2)q)}\Bigg)\Bigg]\ ,
\end{split}\ee
which we use to perform the integral near $q=0$, with no integration constant.  The integral along the real axis $1<q=x<\infty$ is similarly defined using 
\vs{-5}\begin{align}
&\frac{1}
     {x^{\frac{(n+1)^2}{2n(n+2)}}(x-1)^{\frac{(n+1)^2}{4(n+2)}}
      \big((n+2)x-2\big)^2} =\pa_{x} \Bigg[(x-1)^{-\frac{(n+1)^2}{4(n+2)}+1}\\[2pt]
&\Bigg(\hs{-6}-\frac{(n+2)(n-1)^2}{2n^2(n^2-2n-7)} F\Bigg(\!\genfrac{}{}{0pt}{}{\left(1-\frac{(n+1)^2}{4(n+2)}\right),
\left(\frac{(n+1)^2}{2n(n+2)}\right)}{ \left(2-\frac{(n+1)^2}{4(n+2)}\right)};1-x\!\Bigg)\hs{-4} -\!
\frac{(n+2)}{2n}\frac{x^{-\frac{(n+1)^2}{2n(n+2)}+1}}{(2-(n+2)x)}\!\Bigg)\Bigg]\ .\nn
\end{align}
We follow the same steps as in section \ref{int_q_simp}, and find that the branch cut from $q=1$ to $q=\infty$ makes a non-trivial $\epsilon^0$ contribution to the integral.  

We next consider the contribution from the disk excisions. Following the discussion in appendix \ref{HandoffConstants}, we can see that the contributions from the contours all give zero, except possibly the excision around $q=2/(n+2)$, simply because this is the only singular part of the integrand with integer power divergence.  We have already shown that the simplified patch does not give a contribution -- see \eqref{SimpContourn}.

It only remains to find whether the corrections to the simplified patch give any $\epsilon^0$ contribution to the integral. To this end, we only need concern ourselves with the point near $q=2/(n+2)$.  For this, using \eqref{int_neq3}, we may take
\vs{-5}\begin{align}\label{intcorq2n}
&I_{\rm cor}=n(n+2)(n+1)^{\frac{1}{n(n+2)}-1}\\
&\times\int_{\rm{cor},\frac{2}{n+2}}\!\! dq d\qb\, \frac{1}
     {q^{\frac{(n+1)^2}{2n(n+2)}}(1-q)^{\frac{(n+1)^2}{4(n+2)}}
      \big((n+2)q-2\big)^2}\frac{1}
     {\qb^{\frac{(n+1)^2}{2n(n+2)}}(1-\qb)^{\frac{(n+1)^2}{4(n+2)}}
      \big((n+2)\qb-2\big)^2}\ ,\nn
\end{align}
and substitute $q=\frac{2}{2+n}+re^{i\theta}$ to change to polar coordinates.  The upper bound of integral over $r$ is simply $\delta$, the lower bound is $R(\theta)$ with
\vs{-5}\be
R(\theta)=\delta(1+R_1(\theta) \delta +R_2(\theta)\delta^2+ \cdots)\ ,\vs{-5}
\ee
and the $\theta$ integral goes from 0 to $2\pi$.  The entire bound of the integral is near $r=\delta$, and so $q$ is close to $2/(n+2)$ and we may expand the integrand. Eq. \eqref{intcorq2n} then reads
\vs{-5}\be
I_{\rm cor}\!=\!2(n+2)^{\frac{n^2-6n+1}{2n}}2^{-\frac{(n+1)^2}{n(n+2)}} n^{-\frac{(n+1)^2}{4(n+2)}}\!\!
\int_0^{2\pi}\!\! d\theta\! \int_{R(\theta)}^\delta\!\! dr\! \left(\frac{1}{r^3}+
\frac{(n+1)^2(n+2)^2\cos(2\theta)}{8rn^2}+\cdots\right) \ .
\ee
We first integrate in $r$, and expand in $\delta$.  The $\delta^0$ term is the $\epsilon^0$ term, and is found to be
\vs{-5}\be\label{icorn}
I_{\rm cor}\sim 2(n+2)^{\frac{n^2-6n+1}{2n}}2^{-\frac{(n+1)^2}{n(n+2)}} n^{-\frac{(n+1)^2}{4(n+2)}} \int_0^{2\pi} d\theta \bigg(\frac{3}{2}\left(R_1(\theta)\right)^2-R_2(\theta)\bigg) \ .\vs{-5}
\ee
We extract the exact shape of the contour on the $q$ plane following the same procedure explained in section \ref{sec_regulator}, and find
\vs{-5}\be\vs{-5}\begin{split}
&\delta =\left(\frac{12 n^2}{(n+1)(n+2)} \frac{|z_{12}|}{|z_{13}||z_{23}|}\right)^\frac{1}{3} 
\epsilon^{\frac{1}{3}} \ , \qquad
R_1(\theta)= -\frac{(n+2)}{2n}\cos(\theta)\ , \\[2pt]
& R_2(\theta)=-\frac{((1+2n)(3+2n)\cos^2(\theta)-(2n^2+4n+9))(n+2)^2}{40n^2} \ .
\end{split}\ee
Inserting this in \eqref{icorn}, we obtain
\vs{-5}\be
\int_0^{2\pi}d\theta \; \left(\frac{3}{2}\left(R_1(\theta)\right)^2-R_2(\theta)\right)=
\int_0^{2\pi}\!\!d\theta \; \frac{(n+2)^2(2n^2+4n+9)(2\cos^2(\theta)-1)}{40n^2}=0\ .\vs{-5}
\ee
Hence, there are no contributions to \eqref{int_neq3} from corrections to the simplified patch.

All in all, we conclude that the only contribution to the perturbation integral \eqref{int_neq3} is from the integration along the cut from $q=1$ to $q=\infty$. Following the exact same steps as in section \ref{int_q_simp}, we find this contribution to be of the form \footnote{We thank Matthias Gaberdiel for finding a typo in this equation in an earlier version of the manuscript.} 
\vs{-5}\be\hs{-5}\begin{aligned}\label{nplus2_int}
\!\mathcal{I}_n  =&\left[ n(n+2)(n+1)^{\frac{1}{n(n+2)}-1}\right] \left[\frac{(n-1)^2(n+2)}{4n(n^2+2n-1)}\right] \left[\frac{\Gamma\left(2-\frac{(n+1)^2}{2n(n+2)}\right)\Gamma\left(1-\frac{(n+1)^2}{4(n+2)} \right)}{\Gamma\left(2-\frac{(n+1)^2}{4n}\right)}\right]\!  \\
& \left[2\sin\left(\frac{\pi (n+1)^2}{4(n+2)}\right)\right] \left[-\frac{(n+2)(n-1)^2}{2n^2(n^2-2n-7)}\right] \left[\frac{\Gamma\left(2-\frac{(n+1)^2}{4(n+2)}\right)\Gamma\left(\frac{(n+1)^2}{4n}-1\right) }{\Gamma\left(\frac{(n+1)^2}{2n(n+2)}\right)}\right] \ .
\end{aligned}\ee
We have organized the above terms into square brackets to make them easy to track.  The brackets are, in order: the overall factor in front of the integral; the coefficient of the hypergeometric function after performing the holomorphic integral; the constant that gives the analytic continuation of the hypergeometric series from $q=0$ to $q=1$; the sine of the angle associated with the analytic continuation around the cut starting at $q=1$; the coefficient of the hypergeometric series appearing in the antiholomorphic integral restricted to the real line near $q=1$; and the constant that gives the analytic continuation of the hypergeometric series from the antiholomorphic integral, continuing it from $q=1$ to $q=\infty$.  For $n=3$ these match term by term the expression in \eqref{int_bcut}. 

Our last task is to compute the overall factor that must multiply the $\epsilon^0$ part of the integral. Examining \eqref{ClassProductCorrelator}, we see that this factor has contributions from the normalization of the twist operators, and from the total number of Hurwitz factorizations.  Recall that Hurwitz factorizations related by overall conjugation are given by the same map, and so give the same value for the group element specific correlator.  For the connected 4-point functions of single-cycle twist operators with a genus zero cover, the Hurwitz factorization equivalence classes lie in one pure braid group orbit, and all have the same number of elements, computed in \eqref{hequiv}.  Thus, the total number of Hurwitz factorizations is given by the number of the equivalence class members times the Hurwitz number $H$ \eqref{hurwn} (which is the same as the number of equivalence classes). However, the factor of $H$ is {\it not} a multiplicative factor.  Rather, it refers to $H$ different solutions to $\zeta(v)=\zeta_0$.  By changing variables to integrate over $v$, the sum over the single pure braid orbit in \eqref{ClassProductCorrelator} has been accounted for because $v$ has ranged over all values, including all $H$ solutions to $\zeta(v)=\zeta_0$ for a given value of $\zeta_0$. Hence, the overall combinatorial factor that must multiply the perturbation integral to give the shift to the structure constant is just the product of the normalization factors in \eqref{ClassProductCorrelator} and the number of elements in each equivalence class, \eqref{hequiv} 
\be\label{comb}
|\mathcal{C}_{N,2}|^{-\frac12}\;|\mathcal{C}_{N,2}|^{-\frac12}\;|\mathcal{C}_{N,n}|^{-\frac12}\;
|\mathcal{C}_{N,n+2}|^{-\frac12}\;(N-s+1)_{(s)}\ .
\ee
Substituting \eqref{norm}, and taking the large $N$ limit, the overall factor is found to be
\begin{equation}
    N^{s-\frac{1}{2}(2n+6)}\,2\,n^{\frac{1}{2}}(n+2)^{\frac{1}{2}} \, = \, N^{-1}\,2\,n^{\frac{1}{2}}(n+2)^{\frac{1}{2}}\, .
\end{equation}
The shift to the structure constant in the large $N$ limit, using \eqref{nplus2_int}, is therefore given by
\vs{-5}\be\label{nplus2}
\delta C_{\sigma_{n+2},\sigma_n,\mathcal{O}_D} \approx 
-\frac{\lambda}{N}\,2\,n^{\frac{1}{2}}(n+2)^{\frac{1}{2}}\, \mathcal{I}_n \ .\vs{-5}
\ee
Similar analysis as in section \ref{sec_orb_braid} shows that the 3-point functions of normalized twist operators at the orbifold point go as $1/\sqrt N$ in the large $N$ limit -- alternatively see \cite[\S 6.3]{Lunin:2000yv}. Furthermore, the 't Hooft type coupling scales as $\lambda/\sqrt N$ in this limit. Therefore the factor $\lambda/N=(1/\sqrt N)(\lambda/\sqrt N)$ in the above result 
is the same order in $1/N$ as unperturbed single-cycle structure constants, but higher order in the 't Hooft coupling $\lambda/\sqrt{N}$.

\subsection{\texorpdfstring{$\delta C_{\sigma_5,\sigma_3,{\mathcal{O}_4}}$}{TEXT}}\label{3pf534}

We now consider the perturbation integral \eqref{vintgral435} from section \ref{sec435Correlator}, which we repeat below 
\vs{-5}\be\begin{split}\label{int5234}
&\int d^2\zeta \langle\sigma_{5}(\infty,\bar{\infty})\;{\mathcal{O}_D}(\zeta(v),\bar{\zeta}(\bv))\;
\sigma_3(1,1)\;\mathcal{O}_{4}(0,0) \rangle\\
=\,&(2)^{-\frac{31}{3}}(3)^{\frac{5}{2}}(5)^{\frac{7}{6}} \int d^2v
\left(v-\left(-\tfrac{3}{2}\right)\right)^{-\frac{1}{3}}\left(v-(-1)\right)^{\frac{9}{5}}
\big(v-(-\tfrac{3}{4})\big)^{-\frac{11}{4}}v^{\frac{4}{3}}\left(\tfrac{3}{2}-v\right)^{-\frac{4}{5}} \\
&\qquad \qquad \qquad \qquad\times \left(\bv-\left(-\tfrac{3}{2}\right)\right)^{-\frac{1}{3}}
\left(\bv-(-1)\right)^{\frac{9}{5}} \left(\bv-\left(-\tfrac{3}{4}\right)\right)^{-\frac{11}{4}}\bv^{\frac{4}{3}}
\left(\tfrac{3}{2}-\bv\right)^{-\frac{4}{5}}\ ,
\end{split}\ee
where we have organized the above terms to have real values for $0<v<3/2$, i.e. $(v-v_i)$ when $v>v_i$ and  $(v_i-v)$ when $v<v_i$, such that the real power can be taken on the real axis on the interval $0<v<3/2$. 
Furthermore, we have organized the special values of $v$ corresponding to OPE limits in their order on the real axis.  The points of interest are clearly
\vs{-5}\be\label{vi}
(v_1,v_2,v_3,v_4,v_5)=\Big(-\frac{3}{2},-1,-\frac{3}{4},0,\frac{3}{2}\Big)  \ .
\ee
The point $v\!=\!\infty$ must also be considered. The powers $b_i$ associated to the locations $(v-v_i)^{-b_i}$ are
\vs{-5}\be\label{bjs}
(b_1,b_2,b_3,b_4,b_5)=\Big(\frac{1}{3},-\frac{9}{5},\frac{11}{4},-\frac{4}{3},\frac{4}{5}\Big)\ .
\ee

\subsubsection{Integration to Lauricella series}\label{lau}

Following our strategy in section \ref{sec_regulator}, we integrate the holomorphic function in \eqref{int5234} and then use the divergence theorem.  The general form of the holomorphic integral (adapted to $v=0$) is
\vs{-5}\be\label{LaurIntForm}
\int\! dv \, v^{a-1} \prod_{i=1}^{M} (1-\Lambda_i v)^{-b_i}\!=\!\frac{v^a}{a}\, F_D^{(M)}
\bigg(a;\frac{\{\vec{b}\}}{\{b_k\}};a+1;\frac{\{\vec{\Lambda}^{{(k)}}\}}{\{\Lambda^{{(k)}}_k\}}v\bigg)+\,
{\rm const.}\ ,\quad 1\le k\le M\ ,\vs{-5}
\ee
where we used the truncated notations $\frac{\{\vec{b}\}}{\{b_k\}}$ and $\frac{\{\vec{\Lambda}^{(k)}\}}{\{\Lambda_k^{(k)}\}}v$ defined respectively in \eqref{bknotn} and \eqref{lknotn}, 
and $ F_D^{(M)}$ is the Lauricella series
\vs{-5}\be
F_{D}^{(M)}(a;\{b_k\};c;\{x_k\})=\hs{-10}\sum_{i_1,i_2,\cdots,i_{M}=0}^\infty\hs{-10}
 \frac{(a)_{i_1+i_2+\cdots+i_M}(b_1)_{(i_1)} (b_2)_{(i_2)}\cdots(b_M)_{(i_M)}}
 {(c)_{i_1+i_2+\cdots+i_M} (i_1)!(i_2)!\cdots(i_M)!}\;x_1^{i_1} x_2^{i_2}\cdots x_M^{i_M}\ .\vs{-5}
\ee
Here the sets $\{b_k\}$ and $\{x_k\}$ are respectively sets of $M$ indices and $M$ variables (the $M$ variables are all proportional to $v$), and for the case at hand \eqref{vintgral435} we have $M=4$.  While the Lauricella series is fairly well studied, for our purposes it is simply equivalent to taking the integrand and using the binomial expansion on all of the binomial terms in \eqref{LaurIntForm}, and then performing the integral as $\int dv\, v^a=\frac{1}{a+1}v^{a+1}$ term by term. Doing the integral in this naive way gives the Lauricella series on the RHS of \eqref{LaurIntForm}, to which a constant term is added.  Writing the function as a Lauricella series does not provide much additional insight, and simply provides a convenient notation for expressing the series solution around each point of interest.     

One could choose to expand the integrand in \eqref{LaurIntForm} near any of the other points $v_i$ \eqref{vi}. Each of these points will have its own series solution, which may be written in the above form, but again is simply a set of binomial expansions, and is then integrated in the naive way.  One may wish to analytically continue between these regions, and so one must consider the convergence of these series solutions.  

Interestingly, the binomial expansions all have overlapping domains of convergence on the real line.  The singularities and zeros of the integrand along the real line are located at $v=-3/2,-1,-3/4,0,3/2,\infty$ where $-\infty$ and $\infty$ are identified as usual in the complex plane. Choosing a base point of where to integrate from is effectively just shifting the integration variable.  The integrand will still be of the above form for the Lauricella series (or binomial expansion form), just with shifts to all of the linear functions in $v$ appearing in the integrand (and so modifying an overall coefficient, and the values of the $\Lambda_i$).  

Let us consider an example where we define $w=v+3/2$, where now $v=-3/2$ is the base point to integrate from.  The interval between $v=-3/2$ and $v=-1$ is now the interval from $w=0$ to $w=1/2$, and the singularities and zeros appear at $w=0, 1/2,3/4,3/2, 3, \infty$.  The linear terms appearing in the integrand are $w,(1/2-w),(3/4-w),(3/2-w), (3-w)$, each raised to a different power.  The terms other than $w$ can be expanded using the binomial expansion.  Thus, the radius of (absolute) convergence of each of the binomial expansions is $|w|\!<\!1/2,|w|\!<\!3/4,|w|\!<\!3/2,|w|\!<\!3$, where in this case $|w|<1/2$ is the most restrictive.  This is simply because the nearest neighboring point from $w=0$ is $w=1/2$.  If we had instead chosen to look at a variable $\ti{w}=v+1$, then we would have seen that the zeros and singularities of the integrand appear at $\ti{w}=-1/2,0,1/4,1,5/2,\infty$.  Linear terms $(1/2+\ti{w}),(1/4-\ti{w}),(1-\ti{w}),(5/2-\ti{w})$ to various powers can be expanded with binomial expansions, and the most restrictive of the convergence requirements gives $|\ti{w}|<1/4$.  We now see the general rule emerging from this example: the two neighboring points, namely $\ti{w}=-1/2,1/4$, give the most restrictive conditions, since these are the smallest possible gaps.  The smallest of the two, in this case $|\ti{w}|<1/4$, is the most restrictive of the two.  

Thus, the only time that we would run into an issue where the series do not have an overlapping region of convergence would be if the gap between two neighboring points of interest was larger than the gaps on either side: effectively a ``short-long-short'' series of gaps would give a situation where the expansions do not have an overlapping region.  In our case, the gaps are $[1/2,1/4,3/4,3/2]$, which do not have a ``short-long-short'' series of gaps: every gap has a neighboring gap which is larger than the gap itself (counting the implied $\infty$ to the left and right).  Thus, each of these series have a region of overlap with the neighboring series where both series simultaneously converge.  These are in fact absolutely convergent, which means that the integrand can be analytically continued.  Such a statement is a little overkill: we already have the integrand function.  However, it allows us to address convergence of the integrated series as well.    

Consider the binomial expansions being performed.  Each of these is absolutely convergent in a neighborhood as large as the smaller of the two ``gaps'' for which the expansion is adapted.  For example, in  \eqref{vintgral435} near $v=0$ the neighboring ``special points'' are $v=-3/4$ and $v=3/2$, making the gaps $3/4$ and $3/2$.  The smaller of the two is $3/4$ and so each of the binomial expansions is absolutely convergent for $|v|<3/4$.  After integrating as the above, each term has the power of $v$ increased by 1, and then divided by $(a+i_1+i_2+i_3+i_4)$.  Factoring out the additional $v^1$, one arrives at the Lauricella series quoted above.  This means that, term by term for any set of $i_k$, the terms in the Lauricella series are the same as those from the binomial expansion, just divided by $(a+i_1+i_2+i_3+i_4)$.  The convergence issues are at issue only for the case where all of the $i$'s are large, and so the factor $(a+i_1+i_2+i_3+i_4)$ is quite large.  In such a case, the we expect the Lauricella series to be convergent on at least as large an interval as the binomial expansions.  This is simply because there are at most a finite number of terms where $|(a+i_1+i_2+i_3+i_4)|<1$, and so most of the series has  $|(a+i_1+i_2+i_3+i_4)|\gg 1$, helping the convergence.  Thus, the radius of convergence is at least as large as the binomial expansions.  Thus, the integrals also have overlapping bounds where they ``agree'' in a very specific sense, which we now address.   

After doing the binomial expansion near the point of concern $v_i$, each integral \eqref{LaurIntForm} is done such that the series behaves as $(v-v_i)^{-b_i+1}$ near the appropriate $v_i$, setting the constant term to zero.  Thus, while each series is convergent and they must ``agree'' with each other, they suffer the same ambiguity as every integral: they agree up to a constant, and effectively define the analytic continuation from one region to the next.  The different series solutions and how they must agree up to a constant are considered in general in the appendix \ref{HandoffConstants}. While these constant shifts between the regions may be calculable analytically, we have not found a reference where this problem is addressed.  We can, however, address this numerically, and so we can find the difference between the different integrated series to an arbitrary accuracy. Importantly, these constants have nothing to do with the regulation parameter $\epsilon$, and so can be computed independently, and do not interfere with expansions in $\epsilon$.  In fact, we will find that these integration constant differences will turn out to be the information necessary to find the integrals along the cuts, and extract the full $\epsilon^0$ part of the integral we need.  Should the problem of finding these constants be performed analytically (or found in the literature), our answers below will become analytic.  

We now directly express the integral as series solutions around the five points of interest. In all of the expressions, we write a.h. to indicate the antiholomorphic term, which is exactly the same as the holomorphic part of the integrand shown with $v$, simply replacing $v$ with $\bv$. We also set the possible integration constant to zero in each expression, and enclose arguments in brackets $[v-v_i]$ to make the location of the expansion easy to see in the subsequent expansions.  We obtain

\noindent$\bf{(i)}$ Near $v=-3/2$
\vs{-5}{\small\be\begin{split}
&\int dv \left(\left[v+\tfrac{3}{2}\right]\right)^{-\frac{1}{3}}
\left(\tfrac{1}{2}-\left[v+\tfrac{3}{2}\right]\right)^{\frac{9}{5}}
\left(\tfrac{3}{4}-\left[v+\tfrac{3}{2}\right]\right)^{-\frac{11}{4}}
\left(\tfrac{3}{2}-\left[v+\tfrac{3}{2}\right]\right)^{\frac{4}{3}}
\left(3-\left[v+\tfrac{3}{2}\right]\right)^{-\frac{4}{5}}\times {\rm a.h.} \\
& = \prod_{j=2}^{5} (v_j^{(1)})^{-b_j} \frac{\left(v+\frac{3}{2}\right)^{-b_1+1}}{-b_1+1}F_{D}^{(4)}
\bigg(-b_1+1;\frac{\{\vec{b}\}}{\{b_1\}};-b_1+2;
\frac{\{\vec{\Lambda}^{(1)}\}}{\{\Lambda_1^{(1)}\}}\left[v+\tfrac{3}{2}\right]\bigg)\times {\rm a.h.} \\
& \equiv \left(v+\tfrac{3}{2}\right)^{-b_1+1} S_{1,\vec{v}^{(1)}}\left(v+\tfrac{3}{2}\right)\times {\rm a.h.} \ ,
\qquad \qquad \vec{v}^{(1)}=\Big(0,\frac{1}{2},\frac{3}{4},\frac{3}{2},3\Big)\ ,
\end{split}\ee}
$\bf{(ii)}$ near $v=-1$
\vs{-5}{\small\begin{align}
&\int dv \left(\tfrac{1}{2}+\left[v+1\right]\right)^{-\frac{1}{3}}
\left(\left[v+1\right]\right)^{\frac{9}{5}} 
\left(\tfrac{1}{4}-\left[v+1\right]\right)^{-\frac{11}{4}} 
\left(1-\left[v+1\right]\right)^{\frac{4}{3}}
\left(\tfrac{5}{2}-\left[v+1\right]\right)^{-\frac{4}{5}}\times {\rm a.h.} \\
& = (-v_1^{(2)})^{-b_1}\prod_{j=3}^{5} (v_j^{(2)})^{-b_j}
\frac{\left(v+1\right)^{-b_2+1}}{-b_2+1}F_{D}^{(4)}
\bigg(-b_2+1;\frac{\{\vec{b}\}}{\{b_2\}};-b_2+2; 
\frac{\{\vec{\Lambda}^{(2)}\}}{\{\Lambda_2^{(2)}\}}\left[v+1\right]\bigg)\times {\rm a.h.}\nn \\
& \equiv \left(v+1\right)^{-b_2+1} S_{2,\vec{v}^{(2)}}\left(v+1\right)\times {\rm a.h.}\ ,
\qquad \vec{v}^{(2)}=\Big(-\frac{1}{2},0,\frac{1}{4},1,\frac{5}{2}\Big)\ ,\nn
\end{align}}
$\bf{(iii)}$ near $v=-3/4$
\vs{-5}{\small\begin{align}
&\int dv \left(\tfrac{3}{4}+\left[v+\tfrac{3}{4}\right]\right)^{-\frac{1}{3}}
\left(\tfrac{1}{4}+\left[v+\tfrac{3}{4}\right]\right)^{\frac{9}{5}} 
\left(\left[v+\tfrac{3}{4}\right]\right)^{-\frac{11}{4}} 
\left(\tfrac{3}{4}-\left[v+\tfrac{3}{4}\right]\right)^{\frac{4}{3}}
\left(\tfrac{9}{4}-\left[v+\tfrac{3}{4}\right]\right)^{-\frac{4}{5}}\times {\rm a.h.} \\
& = \prod_{j=1}^2(-v_j^{(3)})^{-b_j}\prod_{j=4}^{5} (v_j^{(3)})^{-b_j}
\frac{\left(v+\tfrac{3}{4}\right)^{-b_3+1}}{-b_3+1}F_{D}^{(4)}
\bigg(-b_3+1;\frac{\{\vec{b}\}}{\{b_3\}};-b_3+2; \frac{\{\vec{\Lambda}^{(3)}\}}
{\{\Lambda_3^{(3)}\}}\left[v+\tfrac{3}{4}\right]\bigg)\times {\rm a.h.}\nn \\
&\equiv \left(v+\tfrac{3}{4}\right)^{-b_3+1} S_{3,\vec{v}^{(3)}}
\left(v+\tfrac{3}{4}\right)\times {\rm a.h.}\ ,
\qquad\vec{v}^{(3)}=\Big(-\frac{3}{4},-\frac{1}{4},0,\frac{3}{4},\frac{9}{4}\Big)\ ,\nn
\end{align}}
$\bf{(iv)}$ near $v=0$
\vs{-5}{\small\be\begin{split}\label{v4}
&\int dv 
\left(\tfrac{3}{2}+\left[v\right]\right)^{-\frac{1}{3}}\left(1+\left[v\right]\right)^{\frac{9}{5}} 
\left(\tfrac{3}{4}+\left[v\right]\right)^{-\frac{11}{4}} \left(\left[v\right]\right)^{\frac{4}{3}}
\left(\tfrac{3}{2}-\left[v\right]\right)^{-\frac{4}{5}}\times {\rm a.h.} \\
&= \prod_{j=1}^3(-v_j^{(4)})^{-b_j} (v_5^{(4)})^{-b_5}
\frac{\left(v\right)^{-b_4+1}}{-b_4+1}F_{D}^{(4)}
\bigg(-b_4+1;\frac{\{\vec{b}\}}{\{b_4\}};-b_4+2; \frac{\{\vec{\Lambda}^{(4)}\}}{\{\Lambda_4^{(4)}\}}
\left[v\right]\bigg)\times {\rm a.h.} \\
&\equiv \left(v\right)^{-b_4+1} S_{4,\vec{v}^{(4)}}\left(v\right)\times {\rm a.h.}\ ,
\qquad \vec{v}^{(4)}=\Big(-\frac{3}{2},-1,-\frac{3}{4},0,\frac{3}{2}\Big)\ ,
\end{split}\ee}
$\bf{(v)}$ and near $v=3/2$
\vs{-5}{\small\be\vs{-5}\begin{split}
&\int dv 
\left(3+\left[v-\tfrac{3}{2}\right]\right)^{-\frac{1}{3}}
\left(\tfrac{5}{2}+\left[v-\tfrac{3}{2}\right]\right)^{\frac{9}{5}} 
\left(\tfrac{9}{4}+\left[v-\tfrac{3}{2}\right]\right)^{-\frac{11}{4}} 
\left(\tfrac{3}{2}+\left[v-\tfrac{3}{2}\right]\right)^{\frac{4}{3}}
\left(\left[v-\tfrac{3}{2}\right]\right)^{-\frac{4}{5}}\times {\rm a.h.} \\
&= \prod_{j=1}^4(-v_j^{(4)})^{-b_j} \frac{\left(v-\frac{3}{2}\right)^{-b_5+1}}{-b_5+1}F_{D}^{(4)}
\bigg(-b_5+1;\frac{\{\vec{b}\}}{\{b_5\}};-b_5+2; \frac{\{\vec{\Lambda}^{(5)}\}}{\{\Lambda_5^{(5)}\}}
\left[v-\tfrac{3}{2}\right]\bigg)\times {\rm a.h.} \\
&\equiv \left(v-\tfrac{3}{2}\right)^{-b_5+1} S_{5,\vec{v}^{(5)}}\left(v-\tfrac{3}{2}\right)\times {\rm a.h.}\ ,
\qquad \vec{v}^{(5)}=\Big(-3,-\frac{5}{2},-\frac{9}{4},-\frac{3}{2},0\Big) \ ,
\end{split}\ee}

\noindent where we have used the truncated notations \eqref{bknotn} and \eqref{lknotn}.
We recall that relevant powers $b_i$ are given in \eqref{bjs}, and that, as defined in appendix \ref{HandoffConstants}, $\vec{v}$ and $\vec{\Lambda}$ are related by
\vs{-5}\be
\vec{v}^{(i)}=\Big(v_1^{(i)},v_2^{(i)},v_3^{(i)},v_4^{(i)},v_5^{(i)}\Big), \qquad 
\vec{\Lambda}^{(i)}_j=\frac{1}{v^{(i)}_j} \qquad \mbox{for $j\neq i$} \ .\vs{-10}
\ee

The above statements rigorously define the series $S_{i,\vec{v}^{(i)}}\left(v-v_i\right)$, and the corresponding holomorphic integral $(v-v_i)^{-b_i+1}S_{i,\vec{v}^{(i)}}\left(v-v_i\right)$, although, as mentioned earlier, this is the same as the binomial expansion applied to the holomorphic part of the integrand, integrated naively.  In appendix \ref{HandoffConstants}, we have shown that $S_{i,\vec{v}^{(i)}}$ are related to each other: they are integrals of the same integrand, and so should differ by constants.  We find that for $v$ near the real axis on the given interval
{\small\begin{align}\label{DelCijDefs}  
&\left(v+\tfrac{3}{2}\right)^{-\frac{1}{3}+1}S_{1,\vec{v}^{(1)}}\left(v+\tfrac{3}{2}\right) =
-\left(-(v+1)\right)^{\tfrac{9}{5}+1}S_{2,\vec{v}^{(2)}}\left(v+1\right) + \Delta C_{1,2}\ ,\qquad -\tfrac{3}{2}<v<-1\ , \\
&\left(v+1\right)^{\frac{9}{5}+1}S_{2,\vec{v}^{(2)}}\left(v+1\right) =-\left(-\left(v+\tfrac{3}{4}\right)\right)^{-\frac{11}{4}+1}
S_{3,\vec{v}^{(3)}}\left(v+\tfrac{3}{4}\right)+\Delta C_{2,3}\ ,\quad\;\; -1<v<-\tfrac{3}{4}\ , \nn \\
& \left(v+\tfrac{3}{4}\right)^{-\frac{11}{4}+1}S_{3,\vec{v}^{(3)}}\left(v+\tfrac{3}{4}\right) =-\left(-v\right)^{\frac{4}{3}+1}
S_{4,\vec{v}^{(4)}}\left(v\right)+\Delta C_{3,4}\ ,\qquad\qquad\qquad -\tfrac{3}{4}<v<0\ ,\nn\\
& \left(v\right)^{\tfrac{4}{3}+1}S_{4,\vec{v}^{(4)}}\left(v\right) =\left(-\left(v-\tfrac{3}{2}\right)\right)^{\frac{4}{3}+1}
S_{5,\vec{v}^{(5)}}\left(v-\tfrac{3}{2}\right)+\Delta C_{4,5}\ ,\qquad\qquad\qquad\quad\;\;\; 0<v<\tfrac{3}{2}\ ,\nn
\end{align}}
\!\!where $\Delta C_{i,j}$ are a set of constants that define the continuation and may be found numerically by choosing a point in the region of overlap for the radii of convergence.  We pick the mid point of the overlap.  For instance, $S_{3,\vec{v}^{(3)}}\left(v+\frac{3}{4}\right)$ is convergent on the interval $|v+\frac{3}{4}|<\frac{1}{4}$ because this interval is where the binomial expansions converge.  Similarly, the series $S_{4,\vec{v}^{(4)}}\left(v\right)$ is convergent on the interval $|v|<\frac{3}{4}$.  The two series overlap on the real $v$ axis in the range $-\frac{3}{4}<v<0$.  To find the constant difference between the series, we evaluate each series to a large order, set $v=-\frac{3}{8}$ in each, and then take the difference of the results.  One may also graph the series in this region and see that the difference in the series converges to a constant (numerically, difference in the series produces a very flat graph which varies in a digit orders of magnitude smaller than the individual series vary over the same interval).  This approach quickly determines these constants to high precision.  We find
\vs{-5}\be
\hs{-5}\Delta C_{1,2}\approx 0.3111072\ , \; \Delta C_{2,3}\approx0.4498019\ ,\;
\Delta C_{3,4}\approx -0.6927229\ , \; \Delta C_{4,5}\approx 3.2120015\ . 
\ee

We must next address the continuation to $v=\infty$, where the holomorphic integration in \eqref{int5234} reads \vs{-5}{\small\be\vs{-5}\begin{split}
&\int dv \left(\tfrac{3}{2}+\left[v\right]\right)^{-\frac{1}{3}}\left(1+\left[v\right]\right)^{\frac{9}{5}} 
\left(\tfrac{3}{4}+\left[v\right]\right)^{-\frac{11}{4}}\left(\left[v\right]\right)^{\frac{4}{3}}
\left(\left[v\right]-\tfrac{3}{2}\right)^{-\frac{4}{5}}\times {\rm a.h.} \\
&= -\frac{\left(\frac{1}{v}\right)^{-\frac{5}{4}+1}}{-\tfrac{5}{4}+1} F_D^{(4)}\left(-\frac{5}{4}+1;\frac{\{\vec{b}\}}{\{b_4\}};-\frac{5}{4}+2; \frac{\{\vec{v}^{(4)}\}}{\{v_4^{(4)}\}}\frac{1}{v}\right) \times {\rm a.h.}\\
&\equiv-\left(\tfrac{1}{v}\right)^{-\frac{5}{4}+1} S_{{\rm inf},\vec{v}^{(4)}}\left(\tfrac{1}{v}\right) \times {\rm a.h.}\ ,
\vec{v}^{(4)}=\left(-\frac{3}{2},-1,-\frac{3}{4},0,\frac{3}{2}\right) \ .
\end{split}\ee}
\!\!This rigorously defines the series $\left(\frac{1}{v}\right)^{-\frac{5}{4}+1}\!S_{{\rm inf},\vec{v}^{(4)}}\!\left(\frac{1}{v}\right)$, although, it should be noted that $\vec{v}^{(4)}$ appears in the Lauricella series presentation, rather than $\vec{\Lambda}^{(4)}$, which can be tracked to the variable being used, $1/v$.  In this way the ``inf'' series $S_{{\rm inf},\vec{v}^{(4)}}\!\left(\frac{1}{v}\right)$ is defined slightly differently from the other cases.  Following the discussion in appendix \ref{HandoffConstants}, this expression should agree with the expansion $\left(v-\frac{3}{2}\right)^{\frac{4}{3}+1}\!S_{5,\vec{v}^{(5)}}\!\left(v-\frac{3}{2}\right)$ up to a constant. We find the expression
\vs{-5}\be
\left(v-\tfrac{3}{2}\right)^{\frac{4}{3}+1}S_{5,\vec{v}^{(5)}}\left(v-\tfrac{3}{2}\right)=
-\left(\tfrac{1}{v}\right)^{-\frac{5}{4}+1} S_{{\rm inf},\vec{v}^{(4)}}\left(\tfrac{1}{v}\right) +\Delta C_{5,\infty}
\ee 
which defines the constant $\Delta C_{5,\infty}$.  We have overlapping domains of convergence from $\frac{3}{2}<v<3$ near the real axis.  Taking each series to a large order, evaluating each series at the mid point of this interval $v=\frac{9}{4}$, and then taking the difference between the evaluated series, we obtain
\vs{-5}\be
\Delta C_{5,\infty}\approx -1.0643988 \ .
\ee
The series should also agree up to a constant with the series at the other neighboring point, i.e. $v=-\frac{3}{2}$. Hence, the expression
\vs{-5}\be
\left(-\tfrac{1}{v}\right)^{-\tfrac{5}{4}+1} S_{{\rm inf},\vec{v}^{(4)}}\left(\tfrac{1}{v}\right)=
-\left(-\left(v+\tfrac{3}{2}\right)\right)^{-b_1+1} S_{1,\vec{v}^{(1)}}\left(v+\tfrac{3}{2}\right) + \Delta C_{\infty,1}
\ee
defines the constant $\Delta C_{\infty,1}$.  We numerically evaluate each series to a large order at $v=-\frac{7}{4}$, the mid point of the shared domains of convergence, and find
\vs{-5}\be
\Delta C_{\infty,1}\approx-4.4695813\ .\vs{-5}
\ee

The constants $\Delta C_{i,j}$ satisfy a non-trivial consistency check, which we may evaluate numerically.  This is done by tracing how the constants are transported around the various points, as discussed in appendix \ref{HandoffConstants}.  Working above the real axis, the constants pick up phases $e^{-i\pi b_{j}}$ for all the special points to the right, as we continue past each point. After reaching infinity, the antiholomorphic part of the integrand behaves as $\bv^{-\frac{3}{4}}$, and so continuing back to the negative real $v$ axis picks up an additional phase of $e^{i\pi \frac{3}{4}}$.  All in all, working above the real $v$ axis, the total constant above the negative real $v$ axis continues to
\be\begin{split}
\Delta C_{\uparrow,{\rm tot}}
& =\Delta C_{1,2}e^{-i\pi\left(b_2+b_3+b_4+b_5-\frac{3}{4}\right)} 
+ \Delta C_{2,3}e^{-i\pi\left(b_3+b_4+b_5-\frac{3}{4}\right)} \\
&+ \Delta C_{3,4}e^{-i\pi\left(b_4+b_5-\frac{3}{4}\right)}
+ \Delta C_{4,5}e^{-i\pi\left(b_5-\frac{3}{4}\right)} 
+ \Delta C_{5,\infty}e^{i\pi\left(\frac{3}{4}\right)}\ .
\end{split}\ee 
Evaluating this numerically, we find
\vs{-5}\be
\Delta C_{\uparrow,{\rm tot}}=+4.4695813 + 0.000000 i\ ,\vs{-5}
\ee
i.e. that it is a real number.  The constant below the real axis $\Delta C_{\downarrow,{\rm tot}}$ is simply the complex conjugate of $\Delta C_{\uparrow,{\rm tot}}$, and so the two numbers coincide, making the function continuous on the negative real axis on the interval $-\infty<v<-3/2$.  This is actually what we should expect: the original integration constant was picked to make this be the case, i.e. make the function single valued around $v_1$, of which the negative real line past $v=-3/2$ is a part.  The above computation thus provides a check on the numerically determined numbers $\Delta C_{i,j}$.  Furthermore, continuing from real $v$ near $-\infty$, we see that the remaining constant $\Delta C_{\infty,1}$ cancels $\Delta C_{\uparrow,{\rm tot}}$, exactly getting back to the original expansion $\left(v+\frac{3}{2}\right)^{-b_k+1}\!S_{1,\vec{v}^{(1)}}\!\left(v+\frac{3}{2}\right)$ where we had set the integration constant to zero.  This makes the numeric values of the constants $\Delta C_{i,j}$ self consistent.

\subsubsection{Integration along the cuts}

We now wish to evaluate the integral \eqref{int5234} along the branch cuts.  These all come down to evaluating a constant coefficient written in terms of the $\Delta C_{i,j}$ times an integral between neighboring $v_i$.  There are four integrals to perform, which we label by their interval: $-1<v<-3/4$, $-3/4<v<0$, $0<v<3/2$, and $3/2<v<\infty$.  The top and bottom bounds of each of these intervals are controlled by the excisions inherited from the original $z$ plane. First, we consider the integral
\vs{-5}\be
I_{2,3}=\int_{x\gtrsim -1}^{x\lesssim-\tfrac{3}{4}} dx \; \left(x+\tfrac{3}{2}\right)^{-\frac{1}{3}}\left(x+1\right)^{\frac{9}{5}}
\left(-\left(x+\tfrac{3}{4}\right)\right)^{-\frac{11}{4}}(-x)^{\frac{4}{3}}\left(\tfrac{3}{2}-x\right)^{-\frac{4}{5}}\ .
\ee
We see that any cutoff from below will only introduce finite positive power corrections in $\epsilon$.  Therefore, to obtain the $\epsilon^0$ piece, we may simply lower the lower bound of integration to $x=-1$.  Next, we have that  
\vs{-5}\be\vs{-5}\begin{split}
I_{2,3}
&=\int_{x=-1}^{x\lesssim-\tfrac{3}{4}} dx \; \left(x+\tfrac{3}{2}\right)^{-\frac{1}{3}}\left(x+1\right)^{\frac{9}{5}}
\left(-\left(x+\tfrac{3}{4}\right)\right)^{-\frac{11}{4}}(-x)^{\frac{4}{3}}\left(\tfrac{3}{2}-x\right)^{-\frac{4}{5}}  \\
& = \left[\left(x+1\right)^{\frac{9}{5}+1}S_{2,\vec{x}^{(2)}}\left(x+1\right)\right]_{-1}^{ x\lesssim-\frac{3}{4}} \ .
\end{split}\ee
The bottom bound may simply be evaluated, and we simply get 0.  The top bound may be found by using \eqref{DelCijDefs}, where we find
\vs{-5}\be
I_{2,3}= \left.\left(-\left(-\left(x+\tfrac{3}{4}\right)\right)^{-\frac{7}{4}}S_{3,\vec{x}^{(3)}}\left(x+\tfrac{3}{4}\right)+
\Delta C_{2,3}\right) \right|_{x\lesssim-\tfrac{3}{4}}\ . \vs{-5}
\ee
The upper bound of integration behaves as $(v+\frac{3}{4})\sim \epsilon^{\frac{1}{3}}$ plus series corrections in powers of $\epsilon^\frac{1}{3}$, see the leading order term in \eqref{Rthetam34} and subsequent terms.  This makes the leading order divergence go like $\epsilon^{-7/12}$, however, it does not contain any $\epsilon^0$ terms because $-7/12+n/3\neq$ for any integer $n$.  Thus, the only $\epsilon^0$ contribution is
\vs{-5}\be
I_{2,3,\epsilon^0}=\Delta C_{2,3}\ .\vs{-5}
\ee

The next integral
\be
I_{3,4}=\int_{x\gtrsim -3/4}^{x\lesssim 0} dx \; \left(x+\tfrac{3}{2}\right)^{-\frac{1}{3}}\left(x+1\right)^{\frac{9}{5}}
\left(\left(x+\tfrac{3}{4}\right)\right)^{-\frac{11}{4}}(-x)^{\frac{4}{3}}\left(\tfrac{3}{2}-x\right)^{-\frac{4}{5}}
\ee
follows similarly and gives
\be
I_{3,4,\epsilon^0}=\Delta C_{3,4} \ .\vs{-5}
\ee
The integral
\vs{-5}\be
I_{4,5}=\int_{x\gtrsim 0}^{x\lesssim 3/2} dx \; \left(x+\tfrac{3}{2}\right)^{-\frac{1}{3}}\left(x+1\right)^{\frac{9}{5}}
\left(\left(x+\tfrac{3}{4}\right)\right)^{-\frac{11}{4}}(x)^{\frac{4}{3}}\left(\tfrac{3}{2}-x\right)^{-\frac{4}{5}}
\ee
also follows the same consideration giving
\be
I_{4,5,\epsilon^0}=\Delta C_{4,5} \ .\vs{-5}
\ee
This last integral is in fact convergent on the endpoints, and so does not need to be regulated with $\epsilon$.  Therefore, one can numerically evaluate the integral $I_{4,5}$ directly, and this agrees with the earlier determination of $\Delta C_{4,5}$, providing an independent numerical check.  The last integral  
\vs{-5}\be\vs{-5}\begin{split}
I_{5,\infty}&=\int_{x\gtrsim 3/2}^{x\lesssim \infty} dx \; \left(x+\tfrac{3}{2}\right)^{-\frac{1}{3}}\left(x+1\right)^{\frac{9}{5}}
\left(\left(x+\tfrac{3}{4}\right)\right)^{-\frac{11}{4}}(x)^{\frac{4}{3}}\left(x-\tfrac{3}{2}\right)^{-\frac{4}{5}} \\
&= \left[\left(x-\tfrac{3}{2}\right)^{\frac{4}{3}+1}S_{5,\vec{x}^{(5)}}\left(x-\tfrac{3}{2}\right)\right]^{x\lesssim \infty}_{x\gtrsim 3/2}=
\left.\left(-\left(\tfrac{1}{x}\right)^{-\frac{1}{4}} S_{{\rm inf},\vec{x}^{(4)}}\left(\tfrac{1}{x}\right) +\Delta C_{5,\infty}\right)\right|_{x\leq \infty}\, 
\end{split}\ee
follows the same considerations as the others: the cutoff near infinity goes like $x\sim \epsilon^{-1/5}$, along with a power series in powers of $\epsilon^{1/5}$, see equation \eqref{Rtheta5324inf}.  The leading order term above goes like $\epsilon^{-\frac{1}{20}}$, and the additional powers of $\epsilon^{1/5}$ correcting this have no $\epsilon^0$ term, leaving behind 
\be
I_{5,\infty,\epsilon^0}=\Delta C_{5,\infty} \ .\vs{-5}
\ee
These constants $\Delta C_{i,j}$ combine with the discontinuity coefficients ($\sin(b_i\pi)$) to give the contribution from the cuts --  see appendix \ref{HandoffConstants} for a more general discussion.

\subsubsection{Corrections back to the exact domain}
The arcs in the simplified patch give no contribution to the $\epsilon^0$ term: they give pure power law contributions and because of the power law mismatch always skip the $\epsilon^0$ term.  This is also true for the corrections to the simplified patch in $v$ space, given that we are dealing with a case where none of the $b_i$ are positive integers --  cf. appendix \ref{HandoffConstants}. Thus, the full contribution to the integral \eqref{int5234}} is evaluated by multiplying $i$ times the discontinuity above and below the branch cut, resulting in a coefficient of $-2i\sin(b_i \pi)$.  Taking into account the factor of $i$ from the divergence theorem, we obtain
\vs{-5}\begin{align}
& \int d^2\zeta \langle\sigma_{5}(\infty,\bar{\infty})  {\mathcal{O}_D}(\zeta(v),\bar{\zeta}(\bv)) \sigma_3(1,1) \mathcal{O}_{4}(0,0) \rangle\\
 &\sim (2)^{-\frac{31}{3}}(3)^{\frac{5}{2}}(5)^{\frac{7}{6}}\Big( (2\sin(b_2\pi)\Delta C_{1,2})\Delta C_{2,3}
 +\big(2\sin((b_2+b_3)\pi)\Delta C_{1,2}+2\sin(b_3\pi)\Delta C_{2,3}\big)\Delta C_{3,4} \nn \\
&+\big(2\sin((b_2+b_3+b_4)\pi)\Delta C_{1,2}+2\sin((b_3+b_4)\pi)\Delta C_{2,3}+2\sin(b_4\pi)\Delta C_{3,4}\big)\Delta C_{4,5} \nn \\[3pt]
&+\big(2\sin((b_2+b_3+b_4+b_5)\pi)\Delta C_{1,2}+2\sin((b_3+b_4+b_5)\pi)\Delta C_{2,3}+2\sin((b_4+b_5)\pi)\Delta C_{3,4}\nn \\
&+ 2\sin(b_5\pi)\Delta C_{4,5}\big) \Delta C_{5,\infty} \Big)\approx -1.230997\ ,\nn
\end{align}
where by $\sim$ we mean taking only the $\epsilon^0$ term.  

The techniques used in this section can be used to find the results from section \ref{3pf235} numerically, and compared to the analytic expression \eqref{int_bcut}. We indeed find agreement between the two methods.

We finally append the overall combinatorial factor and normalization factors to the perturbation integral to obtain the final result. Following the analysis above \eqref{comb}, we find that, in the large $N$ limit, this factor is equal to $(2)^{\frac{1}{2}}(3)^{\frac{1}{2}}(4)^{\frac{1}{2}}(5)^{\frac{1}{2}} \frac{1}{N}$. Thus, the first order shift to the normalized structure constant is found to be
\vs{-5}\begin{align}\label{4pf_534}
\delta C_{\sigma_5,\sigma_3,{\mathcal{O}_4}}& \approx
-\frac{\lambda} N\,(2)^{\frac{1}{2}}(3)^{\frac{1}{2}}(4)^{\frac{1}{2}}(5)^{\frac{1}{2}}\hs{-3}
\left[\int\hs{-3} d^2\zeta \langle\sigma_{5}(\infty,\bar{\infty})\;  {\mathcal{O}_D}(\zeta(v),\bar{\zeta}(\bv))\;
\sigma_3(1,1)\;\mathcal{O}_{4}(0,0) \rangle\right]_{\epsilon^0}\nn\\[-5pt]
&\approx 13.48490\, \frac{\lambda}{N}\ .
\end{align}

\section{Discussion}\label{DiscSection}

In this paper we developed a method for the calculation of the first order perturbation of the structure constant in $S_N$ orbifold CFTs where the deformation operator lies in the twisted sector. The perturbed structure constants in a CFT are calculated from regulated integrals of 4-point functions, and so the problem breaks into (a) finding the relevant 4-point function, and (b) performing the integral. In our examples, we considered the large $N$ limit of the holographic Sym$^N(T^4)$ CFT, where the deformation operator lies in the twist-2 sector, and focused on cases where all operators are in single-cycle twist sectors.

We first computed the correlation functions of the single-cycle twist operators at leading order in $1/N$.  To do so, we used the covering space technique of Lunin-Mathur \cite{Lunin:2000yv}, obtaining the maps from \cite{Burrington:2025xsp}, and extracting the correlators using the method of \cite{Dei:2019iym}.  To perform the integrals, we noted that the explicit maps of \cite{Burrington:2025xsp} allow us to find the cross ratio $\zeta$ as a function of the map parameter $v$, i.e. we found a function $\zeta(v)$.  Varying $v$ allows one to vary $\zeta$ and explore the braid group, moving the twist-2 deformation operator around the other twist operators.  In the genus zero single-cycle cases studied here, the pure braid group explores all Hurwitz factorization equivalence classes.  The Hurwitz number $H$ counts the number of these equivalence classes, as well as the number of distinct maps with fixed operator locations.  This is encoded in $\zeta(v)$ by noting that in all correlators we considered, $\zeta(v)=\zeta_0$ has exactly $H$ solutions for each $\zeta_0$, and so $v$ parameterizes all maps.  Therefore, changing variables in the perturbation integral to integrating over $v$, given the explicit form of $\zeta(v)$, accounts for each of these $H$ maps.  This folds part of the sum defining the correlator \eqref{ClassProductCorrelator} into performing the integral over $v$, in fact bypassing the need to solve the order $H$ equation $\zeta(v)=\zeta_0$ to define the correlator \eqref{ClassProductCorrelator}. 

We then tackled the technical details of performing the integrals, which we regulated using a hard disk regulator.  We provided examples of concrete calculations including an infinite family of deformed structure constants which can be calculated analytically due to special group-theoretic simplifications --  see \eqref{nplus2_int} and \eqref{nplus2}.  We also considered a case without these group-theoretic simplifications where we use a hybrid analytic/numeric approach to analyze the integrals -- see \eqref{4pf_534}.

In the main text we have carefully treated the regularization of our results using hard disk regulators.  Another fundamental concern in conformal perturbation theory is renormalization. In our scheme the counter terms needed to define renormalized operators can be found explicitly \cite{Dijkgraaf:1987jt,Burrington:2023vei}. Importantly, this scheme maintains the form of the 2-point and 3-point functions required by conformal symmetry.  However, one may be concerned with other possible scheme dependence.  In \cite{Kutasov:1988xb,Komargodski:2016auf,Behan:2017mwi} the presence of additional terms of the form $\mathcal{O}_D(z) \phi(0,0)=\cdots +A \delta^2(z) \phi'(0,0)+\cdots$ were considered, where $\phi'$ has the same conformal dimensions as $\phi$ and $A$ is a constant.  These extra terms would automatically guarantee that the form of the 2-point and 3-point functions are maintained, and allow some particular modifications to the scheme.  For our calculations, a contact term with $\phi'=\phi$ will not affect the results: the leading order 3-point function is zero.  Further, such a term would modify the normalization of the operators, and we wish to consider normalized operators to properly define shifts to the structure constants.  Next, we investigate the operators $\phi'\neq \phi$ in our correlators, by attempting to construct operators from other twist sectors with the same conformal dimensions and $R$ charge such that the resulting correlator does not vanish, finding no such $\phi'$. Similar considerations show that the mixing matrix $C_{D,i,j}$ for operators with the same conformal dimensions are automatically diagonalized for operators considered in our correlators.

As other anecdotal evidence that our scheme is appropriate, in our earlier results from \cite{Burrington:2023vei} we have seen that the hard disk regulator (with some $\epsilon^0$ counter terms) reproduces the shifts to certain structure constants in the exactly solvable compact boson CFT.  Of course, one would like to establish the proof that the hard disk regulator, along with the counter terms \cite{Burrington:2023vei} are self consistent, and lead to unambigous scheme independent answers.  In the absence of such a proof, one may also wish to enlist other techniques to check these results.  For example, it would be interesting to explore shifts to the structure constants from a holographic perspective.  We will leave such explorations for future.

There are several future directions we may consider next, some of which we list below.

\vs{8}\noindent{\bf Holographic interpretation}

First, the holographic interpretation of these results may lead to a deeper understanding of the worldsheet theory with mixed flux. The explicit worldsheet calculation in \cite{Fiset:2022erp} for the anomalous dimension, which led to perfect matching of the results in the dual CFT, provides a prescription to carry out the worldsheet counterpart of our calculations. The localisation of string correlators onto covering maps of the boundary could also give a physical interpretation of the Hurwitz space parameter (map parameter $v$) over which we integrated in the dual CFT.

\vs{8}\noindent{\bf Higher genera and topology}

A natural expansion of this work would involve higher genus computation to relax the large $N$ limit assumption. The non-planar corrections to anomalous dimensions were recently calculated in \cite{Gaberdiel:2026jor}. The same reasoning can be applied to the deformation of the structure constant, by exploring other terms in \eqref{ClassProductCorrelator} corresponding to Hurwitz factorizations where the covering surface is not a sphere.  The next leading order would be torus topology.   

Recall from the discussion above \eqref{EquivRel} that the topology and connectedness of a given Hurwitz factorization are not affected by the (pure) braid group. 
The advantage of integrating over the Hurwitz space (the appropriate map parameter(s)) is that it simultaneously considers all the inequivalent covering maps. This advantage is evident in our genus zero examples and is expected to apply to higher genus cases. Moreover, the Hurwitz space may be a sphere, or have spheres as parts of the connected components, even for higher genus covering maps.  This suggests again that there may be further simplifications by integrating over map information, rather than integrating over the base space cross ratio.  It should be noted that integration over the map parameters is superior even to integrating over the ramified points in the covering space: in our examples, $t_2$ is insufficient to capture the pure braid group, and in the generic cases, $t_2$ and $v$ are not one-to-one.  Because of this, $\zeta$ cannot be expressed as a function of $t_2$ alone, and one must use $v$.

\vs{8}\noindent{\bf Higher order perturbation}

Having calculated the first order deformation of structure constants, a possible future direction involves the study of second order perturbation theory, which requires a double integral of a 5-point function. This would provide more detailed information about the perturbed theory, on one hand, and about the interplay of Hurwitz theory and symmetric orbifolds, on the other. Indeed, we expect the covering maps to involve two map parameters, and the Hurwitz space to be $\mathbb{CP}^2$ from our explorations of the maps in \cite{Burrington:2022rtr}. The braiding of the two integrated insertions of deformation operators provides a higher order of complexity, the understanding of which would shed more light on the physical intuition around the Hurwitz space. 

\vs{8}\noindent{\bf Other twist-sector deformations}

We have exclusively explored the case where the deformation operator is in the twist-2 sector of the theory.  This is the case for which the maps of \cite{Burrington:2025xsp} are best adapted.  However, considering the OPE limit bringing twist-2 factors together, one can construct twist-3 and higher operators.  This would allow for perturbative exploration of the orbifold models in \cite{Belin:2020nmp,Apolo:2022fya} which use minimal models as the seed CFT.

\vs{8}\noindent{\bf Anomalous dimension and 1/4-BPS states}

The anomalous dimension at second order in perturbation theory can be computed through a double integral of a 4-point function over the position of two deformation operators. As shown in \cite{Keller:2019suk}, in some cases one of the integrals can be independently performed after the $sl(2)$ map to the cross-ratio, leading to the matrix of anomalous dimensions with elements given by
\vs{-5}\be
\label{14bps-int}
-\pi g^2\int d^2\zeta\,\langle    \psi'(\infty,\infty)\;\mO_D(\zeta,\bar \zeta)\;\mO_D(1,1)\;\psi(0,0)  \rangle \ ,\ee
for all operators $\psi$ and $\psi'$ with the same left- and right-moving conformal dimensions.
This happens to be the case for the $1/4$-BPS states studied in \cite{Benjamin:2021zkn,Gaberdiel:2024nge,Bintanja:2026uwk}. The integral in \eqref{14bps-int} is precisely the one that determines the first order change to the structure constant associated with the 3-point function $\langle\psi'(\infty)\,O_D(1)\,\psi(0)\rangle$ -- a similar observation was made in \cite{Lima:2020boh}. Therefore, in these special cases, the same techniques developed in this paper for the calculation of the change to the structure constant can be applied to compute anomalous dimensions at the second order, where the two quantities only differ by a normalization constant. It would be interesting to explore more general families of $1/4$-BPS states with these techniques to shed more light on properties of lifting and fusions between operators in this special sector.

\section*{Acknowledgments}
We thank A.~Dei, F.~Gautason, and K.~Skenderis for helpful discussions.
We are grateful to A.~Dei for sharing useful comments on an early version of the manuscript.
B.A.B is supported by faculty research and development grants from Hofstra University.  
I.G.Z. is supported by a UKRI Future Leaders Fellowship (project reference UKRI2349) and in part by the Science and Technology Facilities Council (Consolidated Grant ST/C004240/1).

Mathematica and Maple were used to compute the numerical integrations, and calculate the overlap constants $\Delta C_{i,j}$ in appendix \ref{HandoffConstants}. ChatGPT was used to find the primitives \eqref{qderiv} and \eqref{qderivgen}, which were then verified by series expansion in Maple and Mathematica.  ChatGPT was also used to make the tikz image \ref{int_q_simp}, and to point us towards the use of the Lauricella series in expressing certain integrals.

\appendix
\section{Deformation operator and related operators}\label{app_def}
In this appendix we provide details on the bosonization of the fermions in the ${\rm Sym}^N(T^4)$ CFT, the definition of the exactly marginal operator $\mO_D$, and related useful formulae.

\subsection{Bosonization and cocycles}\label{app_co}
We bosonize the complex fermions using cocycle factors defined by
\vs{-5}\begin{equation}
    c_{\vec{k}}=\vec{k}\cdot (M\vec{p})=k^iM_{ij}p^j\ ,\vs{-5}
\end{equation}
where $\vec{p}=(p_5,p_6,\tilde{p}_5, \tilde{p}_6)$ are the momentum zero modes associated with the free bosons $\vec{\phi}=(\phi_5,\phi_6,\tilde{\phi}_5, \tilde{\phi}_6)$. Then, fermionic fields take the form 
\vs{-5}\begin{equation}
    e^{i\pi c_{\vec{k}}}e^{i \vec{k}\cdot\vec{\phi}}\ .\vs{-5}
\end{equation}
Based on the consistency conditions explained in \cite{Burrington:2015mfa}, we choose the matrix
\vs{-5}\begin{equation}
    M = \frac{1}{2}\begin{pmatrix}
        1&1&-1&1\\-1&-1&1&1\\1&-1&-1&-1\\ -1&-1&1&1
    \end{pmatrix}\ .\vs{-5}
\end{equation}
With this matrix, the bosonized fermions take the form
\vs{-5}\begin{align}
&\psi^{+\dot{1}}=e^{-i\frac{\pi}{2}(-p_5-p_6+\tilde{p}_5+\tilde{p}_6)}e^{-i\phi_6}\, ,   \quad &\psi^{-\dot{1}}=e^{-i\phi_5}e^{-i\frac{\pi}{2}(p_5+p_6-\tilde{p}_5+\tilde{p}_6)} \ , \\
&\psi^{+\dot{2}}=e^{i\frac{\pi}{2}(p_5+p_6-\tilde{p}_5+\tilde{p}_6)}e^{i\phi_5}\, , \quad & \psi^{-\dot{2}}=-e^{i\phi_6}e^{i\frac{\pi}{2}(-p_5-p_6+\tilde{p}_5+\tilde{p}_6)}\ ,
\end{align}
and similarly for the right movers  
\vs{-5}\begin{align}
&\tilde{\psi}^{\dot{+}\dot{1}}
= e^{-i\frac{\pi}{2}(-p_5-p_6+\tilde{p}_5+\tilde{p}_6)}
  e^{-i\tilde{\phi}_{6}}\, ,
\quad
&\tilde{\psi}^{\dot{-}\dot{1}}
= 
  e^{-i\tilde{\phi}_{5}} e^{-i\frac{\pi}{2}(p_5-p_6-\tilde{p}_5-\tilde{p}_6)}\, ,
\\
&\tilde{\psi}^{\dot{+}\dot{2}}
= e^{i\frac{\pi}{2}(p_5-p_6-\tilde{p}_5-\tilde{p}_6)}
  e^{i\tilde{\phi}_{5}}\, ,
\quad
&\tilde{\psi}^{\dot{-}\dot{2}}
= -
  e^{i\tilde{\phi}_{6}}e^{i\frac{\pi}{2}(-p_5-p_6+\tilde{p}_5+\tilde{p}_6)}\, .
\end{align}
For the left-moving fermions, the index $\alpha=\{\pm\}$ labels the $SU(2)_L$ R-symmetry representation, while for the right-moving fermions $\dot{\alpha}=\{\dot{\pm}\}$ labels the corresponding $SU(2)_R$ representation. The internal symmetry is
$SO(4)_I\simeq SU(2)_1\times SU(2)_2$
with $A$ and $\dot{A}$ denoting doublet indices of $SU(2)_1$ and $SU(2)_2$, respectively.

Even-cycle twist insertions lift to spin fields on the covering space. The spin fields relevant for the calculations below are 
\vs{-5}\begin{align}
    S^{\dot{1}\dot{1}} &=   e^{\frac{i}{2}(-\phi_5-\phi_6-\tilde{\phi}_5-\tilde{\phi}_6)}e^{i\frac{\pi}{2}(p_6-\pt_6)}\ ,\\
    S^{\dot{1}\dot{2}} &= (-i)\,  e^{\frac{i}{2}(-\phi_5-\phi_6+\tilde{\phi}_5+\tilde{\phi}_6)}e^{i\frac{\pi}{2}(-p_6-\pt_6)}\ ,\\
     S^{\dot{2}\dot{1}} &=  (+i) e^{\frac{i}{2}(\phi_5+\phi_6-\tilde{\phi}_5-\tilde{\phi}_6)}e^{i\frac{\pi}{2}(p_6+\pt_6)}\ , \\
     S^{\dot{2}\dot{2}} &= (-1)   e^{\frac{i}{2}(\phi_5+\phi_6+\tilde{\phi}_5+\tilde{\phi}_6)}e^{i\frac{\pi}{2}(-p_6+\pt_6)}\ ,
\end{align}
which satisfy the OPE
\vs{-5}\begin{equation}
\label{eq:SpinFieldOPE}
    S^{\dot A\dot B}(t_1,\bar t_1)
S^{\dot C\dot D}(t_2,\bar t_2)
\sim
-\frac{\epsilon^{\dot{A}\dot{C}}\epsilon^{\dot{B}\dot{D}}}{|t_{12}|}\ .\vs{-5}
\end{equation}
Finally, the bosonic fields $X^{\dot A A}$ are normalized such that
\vs{-5}\begin{equation}
\label{eq:BosonOPE}
    \pa X^{\dot{A}A}(z)\pa X^{\dot{B}B}(w)\sim \frac{\epsilon^{\dot{A}\dot{B}}\epsilon^{AB}}{(z-w)^2}\ .\vs{-5}
\end{equation}

\subsection{Deformation operator}
Based on our conventions for the ${\rm Sym}^N(T^4)$ CFT, we construct the normalized deformation operator -- see also \cite[section 2.3]{Burrington:2012yq}. For concreteness, we choose the operator which is a singlet under the R-symmetry and the internal symmetry.  The deformation operator has a non-trivial lift to the covering space given by
\vs{-5}\be\vs{-5}\begin{split}
& \mathcal{O}_D=\frac{1}{\sqrt{8}}\epsilon_{AB} G^{A-}_{-\frac{1}{2}} 
\widetilde{G}^{B\dot{-}}_{-\frac{1}{2}} \sigma_{2}^{+\dot{+}}
\rightarrow \mathcal{O}_D^\uparrow  \\[-3pt]
    &\mathcal{O}_D^\uparrow= -\frac{i}{\sqrt{8}}\,|b|^{-\frac{5}{4}}\,\epsilon_{AB}\epsilon_{\dot A \dot C}\epsilon_{\dot{B}\dot{D}}
\pa X^{\dot{A}A}\,
\pab X^{\dot{B}B}\,
S^{\dot C\dot D}\ ,
\end{split}\ee
where $G^{\alpha A} = \sqrt{2}\,\psi^{\alpha\dot{\alpha}}\partial X^{\dot{\beta}A}\epsilon_{\dot{\alpha}\dot{\beta}}$, the notation $\rightarrow$ means the lift to the cover, $\mathcal{O}_D^\uparrow$ denotes the operator on the cover, and $b$ is the coefficient of the leading order term in the expansion $z-z_0=bt^2$.  
Based on the OPEs in \eqref{eq:SpinFieldOPE}-\eqref{eq:BosonOPE}, which required the definition of appropriate cocycles, we can calculate the 2-point function of the deformation operator
\vs{-5}\be
    \langle\mathcal{O}^\uparrow_D(t_1,\bar{t}_1) \mathcal{O}^\uparrow_D(t_2,\bar{t}_2) \rangle_t = 
    \frac{1}{8}\frac{\delta^A_A\delta^{\dot{A}}_{\dot{A}}\delta^{\dot{B}}_{\dot{B}}}{|b_{t_1}|^{\frac{5}{4}} |b_{t_2}|^{\frac{5}{4}}}\;
\frac{1}{|t_1|^{5}|t_2|^{5}}= \frac{1}{|b_{t_1}|^{\frac{5}{4}} |b_{t_2}|^{\frac{5}{4}}}\;
\frac{1}{|t_1|^{5}|t_2|^{5}}\ .
\ee
One can generalize the above expression to the case where $n$ is even  
\be\vs{-5}\begin{split}
& \mathcal{O}_n =\frac{n}{2\sqrt{8}}\epsilon_{AB} G^{A-}_{-\frac{1}{n}} 
\widetilde{G}^{B\dot{-}}_{-\frac{1}{n}} \sigma_{n}^{+\dot{+}} 
\rightarrow \mathcal{O}_n^\uparrow\ ,\label{GGOn} \\[-2pt]
& \mathcal{O}_n^\uparrow = -\frac{i}{\sqrt{8}}\,|b|^{-\frac{5}{2n}}\,\epsilon_{AB}\epsilon_{\dot A \dot C}\epsilon_{\dot{B}\dot{D}}
\pa X^{\dot{A}A}\,
\pab X^{\dot{B}B}\,
S^{\dot C\dot D}\ ,\nn
\end{split}\ee
where $\sigma_{n}^{+\dot+}$ refers to the twist-$n$ operator that lifts to the Ramond-Ramond vacuum on the cover with left- and right-moving R charges $+\dot{+}$.  
In the construction of \cite{Lunin:2001pw}, the $\sigma_{n}^{+{\dot{+}}}$ operators are the twist-$n$ sector super chiral primaries, stripped of the string of operators $J^+_{-p/n}$, with $p$ even, which are used to construct the super chiral primaries from the Ramond-Ramond vacuum.  One can start with the super chiral primaries and apply a string of operators $J^{-}_{+p/n}$ ($p$ even) to arrive at this operator, and so they are algebraically related to the super chiral primary.

\section{Integration bounds in \texorpdfstring{$q$}{TEXT} space for \texorpdfstring{$\langle\sigma_5\;\mO_D\;\sigma_3\;\mO_D\rangle$}{TEXT}}\label{Rtheta}
In this appendix we list the expansions for the excised regions in the $q$ space corresponding to disks cut out in the $\zeta$ plane at $\zeta=0$, 1, and $\infty$ -- cf. \eqref{diskDef} -- for the perturbation integral \eqref{int_neq3} with $n=3$. The procedure is explained in section \ref{sec_regulator}.

\subsection{\texorpdfstring{Near $\zeta=0$}{TEXT}}\label{zetaNear0}
We find the solutions to
\vs{-5}\be
\zeta=\frac{(5q-2)^3(25q^2-70q+54)}{3125(1-q)^4q}=0\ .
\ee
1. $q=\frac25$, $q-\frac25=R(\theta)e^{i\theta}$ (multiplicity 3) 
\vs{-5}\begin{align}
&R(\theta)\!=\!
\frac{3}{5^{\frac{4}{3}}}\bigg(\frac{|z_{12}|}{|z_{23}||z_{13}|}\bigg)^{\frac{1}{3}}\!\epsilon^{\frac{1}{3}}\!-\!
\frac{3}{2(5)^{\frac{5}{3}}}\bigg(\frac{|z_{12}|}{|z_{23}||z_{13}|}\bigg)^{\frac{2}{3}}\!\!\cos(\theta)\epsilon^{\frac{2}{3}}\!-\!
\frac{3^2(21\cos^2(\theta)-13)}{2^3\,5^3}\bigg(\frac{|z_{12}|}{|z_{23}||z_{13}|}\bigg)^{\frac{3}{3}}\epsilon^{\frac{3}{3}}\nn \\[3pt]
&+\bigg(\frac{\cos(\theta)(400\cos^2(\theta)-213)}{2^3\,5^{\frac{10}{3}}}+\frac{\cos(3\theta+\phi_{23}-\phi_{12})}
{5^{\frac{4}{3}}}\frac{|z_{23}|}{|z_{12}|}\bigg) \bigg(\frac{|z_{12}|}{|z_{23}||z_{13}|}\bigg)^{\frac{4}{3}}
\epsilon^{\frac{4}{3}}+\ldots\ .\label{R25}
\end{align}

\noindent2. Roots of $(25q^2-70q+54)$, $q_{\pm}=\frac{7}{5}\pm \frac{i}{\sqrt{5}}$, $(q-q_{\pm})=R(\theta)e^{i\theta}$ (multiplicity 1 each)
\vs{-5}\begin{align}
R(\theta)=\frac{3^4}{2^2\,5^3} \frac{|z_{12}|}{|z_{23}||z_{13}|} \epsilon&+
\frac{3^4}{2^5\,5^6} \bigg(5\times127\cos(\theta)\pm2(5)^{\frac{1}{2}}\sin(\theta)\nn \\
&+2^3\,5^3\frac{|z_{23}|}{|z_{12}|}\cos(\theta+\phi_{23}-\phi_{12})
\bigg)\bigg(\frac{|z_{12}|}{|z_{23}||z_{13}|}\bigg)^2 \epsilon^2 + \ldots\ .
\end{align}

\subsection{\texorpdfstring{Near $\zeta=1$}{TEXT}}\label{zeta1}
We solve the equation
\vs{-5}\be
\zeta-1=\frac{27(25q-16)}{3125(1-q)^4q}=0\ .
\ee
1. $q=\frac{16}{25}$, $(q-\frac{16}{25})=R(\theta)e^{i\theta}$ (multiplicity 1)
\vs{-5}\begin{align}
&R(\theta)=\frac{2^4\,3^5}{5^7} \frac{|z_{13}|}{|z_{23}||z_{12}|} \epsilon+
\bigg(-\frac{2^4\,3^8\,11\cos(\theta)}{5^{11}}\nn \\[3pt]
& \hs{140} +\frac{2^4\,3^5}{5^7}\frac{|z_{23}|\cos(\theta+\phi_{23}-\phi_{13})}{|z_{13}|}\bigg)
\bigg(\frac{|z_{13}|}{|z_{23}||z_{12}|}\bigg)^2 \epsilon^2 +\cdots\ .
\end{align}
2. $q=\infty$, $\frac{1}{q}=R(\theta)e^{i\theta}$ (multiplicity 4)
\vs{-5}\begin{align}
&R(\theta)= \bigg(\frac{5}{3}\bigg)^{\frac{3}{4}}\bigg(\frac{|z_{13}|}{|z_{23}||z_{12}|}\bigg)^{\frac{1}{4}}\!
\epsilon^{\frac{1}{4}}-\frac{7}{3^{\frac{1}{2}}5^{\frac{1}{2}}}
\bigg(\frac{|z_{13}|}{|z_{23}||z_{12}|}\bigg)^{\frac{2}{4}}\!\!\cos(\theta) \epsilon^{\frac{2}{4}}+\\[2pt]
&\frac{67\cos^2(\theta)+187}{2(3)^{\frac{5}{4}}5^{\frac{7}{4}}}
\bigg(\frac{|z_{13}|}{|z_{23}||z_{12}|}\bigg)^{\frac{3}{4}}\!\epsilon^{\frac{3}{4}} + \frac{2960\cos^3(\theta)-8961\cos(\theta)}{3^3\,5^3}
\bigg(\frac{|z_{13}|}{|z_{23}||z_{12}|}\bigg)^{\frac{4}{4}}\!\epsilon^{\frac{4}{4}}+\nn\\[2pt]
&\bigg(\frac{7643\cos^4(\theta)-67118\cos^2(\theta)+275041}{2^3(3)^{\frac{11}{4}}5^{\frac{17}{4}}}+
\frac{5^{\frac{3}{4}}\cos(4\theta +\phi_{23}-\phi_{13})|z_{23}|}{2^2\,3^{\frac{3}{4}}|z_{13}|}\bigg)\!
\bigg(\frac{|z_{13}|}{|z_{23}||z_{12}|}\bigg)^{\frac{5}{4}}\!\epsilon^{\frac{5}{4}} \!+\!\ldots\ .\nn\label{Rinf}
\end{align}

\subsection{\texorpdfstring{Near $\zeta=\infty$}{TEXT}}\label{zetainf}
We have\vs{-10}
\begin{align}
\zeta=\frac{(5q-2)^3(25q^2-70q+54)}{3125(1-q)^4q}=\infty\ .
\end{align}
1. $q=1$, $(q-1)=R(\theta)e^{i\theta}$, multiplicity 4
\vs{-5}\begin{align}
& R(\theta)= \bigg(\frac{3}{5}\bigg)^{\frac{5}{4}} \bigg(\frac{|z_{23}|}{|z_{13}||z_{12}|}\bigg)^{\frac{1}{4}}\!
\epsilon^{\frac{1}{4}} +\frac{2^2\,3^{\frac{1}{2}}}{5^{\frac{5}{2}}}\cos(\theta)\!
\bigg(\frac{|z_{23}|}{|z_{13}||z_{12}|}\bigg)^{\frac{2}{4}}\!\epsilon^{\frac{2}{4}}-\label{R1}\\[2pt]
&\frac{2^2(28\cos^2(\theta)-17)}{3^{\frac{1}{4}}\,5^{\frac{15}{4}}}
\bigg(\frac{|z_{23}|}{|z_{13}||z_{12}|}\bigg)^{\frac{3}{4}}\!\epsilon^{\frac{3}{4}}
+ \frac{2^2\big(740\cos^3(\theta)-659\cos(\theta)\big)}{3(5)^5}
\bigg(\frac{|z_{23}|}{|z_{13}||z_{12}|}\bigg)^{\frac{4}{4}}\!\epsilon^{\frac{4}{4}}+\nn\\[2pt]
&\!\bigg(\frac{385592\cos^4(\theta)\!-\!335352\cos^2(\theta)\!+\!34599}{2^2\,3^{\frac{7}{4}}\,5^{\frac{25}{4}}} 
\!+\!\frac{3^{\frac{5}{4}}\cos(4\theta+\phi_{12}-\phi_{23})|z_{12}|}{2^2\,5^{\frac{5}{4}}|z_{23}|}\bigg)\!
\bigg(\frac{|z_{23}|}{|z_{13}||z_{12}|}\bigg)^{\frac{5}{4}}\!\epsilon^{\frac{5}{4}}\!+\!\ldots\ .\nn
\end{align}
2. $q=0$, $q=R(\theta)e^{i\theta}$, multiplicity 1 
\vs{-5}\begin{align}
&R(\theta)= \frac{2^4\,3^3}{5^5}\frac{|z_{23}|}{|z_{12}||z_{13}|}\epsilon-\bigg(\frac{2^7\,3^3(7)37\cos(\theta)}{5^{10}}\nn \\
&\kern 10em+\frac{2^4\,3^3|z_{12}|\cos(\theta+\phi_{12}-\phi_{23})}{5^5|z_{23}|}\bigg)
\bigg(\frac{|z_{23}|}{|z_{12}||z_{13}|}\bigg)^2\epsilon^2+\ldots\ .\label{Rzero}
\end{align}

\section{Integration bounds in \texorpdfstring{$v$}{TEXT} space for \texorpdfstring{$\langle\sigma_5\;\mO_D\;\sigma_3\;\mO_4\rangle$}{TEXT}}\label{Rtheta2}

In this appendix we list the expansions for the excised regions in the $v$ space corresponding to disks cut out in the $\zeta$ plane at $\zeta=0$, 1, and $\infty$ for the perturbation integral \eqref{vintgral435}. The important cutoffs in $v$ space are determined by
\begin{align}
&\zeta(v)=z(t_2)=-\frac{(4v+3)^3(3v^2+2v-3)}{(v+1)^6(2v-3)^4}\ , \label{zetaOvnewAppx} \\
&\zeta(v)-1=-\frac{v^4(2v+3)^2(4v^4-12v^3-3v^2+26v+15)}{(v+1)^6(2v-3)^4} \nn \ .
\end{align}
For the integrand at hand, see \eqref{int5234}, we observe that the important points to consider are $v=-3/2, -1, -3/4, 0, 3/2, \infty$.  We organize these by their corresponding locations for $\zeta$.  

\subsection{Near \texorpdfstring{$\zeta=0$}{TEXT}}\label{zetaNear0new}
Examining
\vs{-5}\be
\zeta(v)=-\frac{(4v+3)^3(3v^2+2v-3)}{(v+1)^6(2v-3)^4}\ ,
\ee
we have $v=-3/4$ and $v=\infty$ as the special points in this case.\\
1. $v=-3/4$, $(v+3/4)=R(\theta)e^{i\theta}$, multiplicity 3
\begin{align}\label{Rthetam34}
&R(\theta)=\frac{(3)^2}{(2)^6(5)^{\frac{1}{3}}}\left(\frac{|z_{12}|}{|z_{23}|z_{13}|}\right)^{\frac{1}{3}}\epsilon^{\frac{1}{3}}
+\frac{(3)}{(2)^6(5)^{\frac{2}{3}}}\left(\frac{|z_{12}|}{|z_{23}|z_{13}|}\right)^{\frac{2}{3}}\cos(\theta)\epsilon^{\frac{2}{3}}  \\
& + \frac{(3)^3}{(2)^{12}(5)^{2}}(94\cos^2(\theta)+33) \left(\frac{|z_{12}|}{|z_{23}|z_{13}|}\right)^{\frac{3}{3}}\epsilon^{\frac{3}{3}} \nn \\
& +\left(\frac{(3)\cos(\theta)(2540\cos^2(\theta)+3399)}{(2)^{14}(5)^{\frac{7}{3}}} +\frac{(3)\frac{|z_{23}|}{|z_{12}|}\cos(3\theta+\phi_{23}+\phi_{12})}{(2)^6(5)^{\frac{1}{3}}}\right) \left(\frac{|z_{12}|}{|z_{23}|z_{13}|}\right)^{\frac{4}{3}}\epsilon^{\frac{4}{3}}+ \ldots\ .\nn
\end{align}
2. $v=\infty$, $\frac{-1}{v}=R(\theta)e^{i\theta}$, multiplicity 5
\vs{-5}\begin{align}\label{Rtheta5324inf}
&R(\theta)=\frac{1}{(2)^{\frac{2}{5}}(3)^{\frac{1}{5}}} \left(\frac{|z_{12}|}{|z_{23}||z_{13}|}\right)^{\frac{1}{5}}\epsilon^{\frac{1}{5}}
+ \frac{7}{(2)^{\frac{14}{5}}(3)^{\frac{7}{5}}}\cos(\theta) \left(\frac{|z_{12}|}{|z_{23}||z_{13}|}\right)^{\frac{2}{5}}\epsilon^{\frac{2}{5}} \\
&-\frac{479\cos^2(\theta)-313}{(2)^{\frac{31}{5}}(3)^{\frac{13}{5}}}
\left(\frac{|z_{12}|}{|z_{23}||z_{13}|}\right)^{\frac{3}{5}}\!\epsilon^{\frac{3}{5}} 
-\frac{43(64\cos^2(\theta)-13)}{(2)^{\frac{38}{5}}(3)^{\frac{19}{5}}}\cos(\theta)
\left(\frac{|z_{12}|}{|z_{23}||z_{13}|}\right)^{\frac{4}{5}}\epsilon^{\frac{4}{5}} \nn \\
& +\frac{(537919\cos^4(\theta)-847914\cos^2(\theta)+312963)}{(2)^{13}(3)^{5}}
\left(\frac{|z_{12}|}{|z_{23}||z_{13}|}\right)^{\frac{5}{5}}\epsilon^{\frac{5}{5}} \nn \\
& + \Bigg(\frac{4687968\cos^5(\theta)-1835520\cos^3(\theta)+311255\cos(\theta)}{(2)^{\frac{62}{5}}(3)^{\frac{31}{5}}5}
+ \frac{|z_{23}|}{|z_{12}|}\frac{\cos(5\theta+\phi_{23}-\phi_{12})}{(2)^{\frac{2}{5}}(3)^{\frac{1}{5}}(5)}\Bigg)\nn\\
&\times\left(\frac{|z_{12}|}{|z_{23}||z_{13}|}\right)^{\frac{6}{5}}\epsilon^{\frac{6}{5}}+\ldots\ .\nn
\end{align}

\subsection{Near \texorpdfstring{$\zeta=1$}{TEXT}}\label{zetaNear1new}
Examining
\vs{-5}\be
\zeta(v)-1=-\frac{v^4(2v+3)^2(4v^4-12v^3-3v^2+26v+15)}{(v+1)^6(2v-3)^4}
\ee
we see the special points here are $v=0$ and $v=-3/2$.\\
1. $v=0$, $v=R(\theta)e^{i\theta}$, multiplicity 4
\vs{-5}\begin{align}
&R(\theta)=\frac{(3)^{\frac{1}{4}}}{(5)^{\frac{1}{4}}}
\left(\frac{|z_{13}|}{|z_{23}||z_{12}|}\right)^{\frac{1}{4}}\!\epsilon^{\frac{1}{4}}\!
+\!\frac{\cos(\theta) }{(3)^{\frac{1}{2}}(5)^{\frac{3}{2}}}
\left(\frac{|z_{13}|}{|z_{23}||z_{12}|}\right)^{\frac{2}{4}}\!\epsilon^{\frac{2}{4}}\!
-\!\frac{389\cos^2(\theta)-196}{(2)(3)^{\frac{5}{4}}(5)^{\frac{11}{4}}}\left(\frac{|z_{13}|}{|z_{23}||z_{12}|}\right)^{\frac{3}{4}}\!\epsilon^{\frac{3}{4}} \nn \\
& -\frac{(2)^2(90\cos^3(\theta)-19\cos(\theta))}{(3)^{2}(5)^{4}}\!
\left(\frac{|z_{13}|}{|z_{23}||z_{12}|}\right)^{\frac{4}{4}}\!\epsilon^{\frac{4}{4}} \!
+\!\Bigg(\frac{462239\cos^4(\theta)-467784\cos^2(\theta)+154158}{(2)^{3}(3)^{\frac{11}{4}}(5)^{\frac{21}{4}}} \nn \\
&-\frac{|z_{23}|}{|z_{13}|}\frac{(3)^{\frac{1}{4}}\cos(4\theta+\phi_{23}-\phi_{13})}{(2)^2(5)^{\frac{1}{4}}}\Bigg)
\left(\frac{|z_{13}|}{|z_{23}||z_{12}|}\right)^{\frac{5}{4}} \epsilon^{\frac{5}{4}}+\ldots\ .
\end{align}
2. $v=-3/2$, $(v+3/2)=R(\theta)e^{i\theta}$, multiplicity 2
\vs{-5}\begin{align}
R(\theta)&=\frac{1}{(2)^{\frac{1}{2}}(3)^{\frac{1}{2}}(5)^{\frac{1}{2}}} \left(\frac{|z_{13}|}{|z_{23}|z_{12}|}\right)^{\frac{1}{2}}\epsilon^{\frac{1}{2}}
+ \frac{(11)}{(2)(3)^{2}(5)}\cos(\theta) 
\left(\frac{|z_{13}|}{|z_{23}|z_{12}|}\right)^{\frac{2}{2}}\epsilon^{\frac{2}{2}} \\
& +\Bigg(\frac{(392\cos^2(\theta)+167)}{(2)^{\frac{7}{2}}(3)^{\frac{7}{2}}(5)^{\frac{3}{2}}}+ \frac{|z_{23}|}{|z_{13}|}\frac{\cos(2\theta+\phi_{23}-\phi_{13})}{(2)^{\frac{3}{2}}(3)^{\frac{1}{2}}(5)^{\frac{1}{2}}}\Bigg)
\left(\frac{|z_{13}|}{|z_{23}|z_{12}|}\right)^{\frac{3}{2}}\epsilon^{\frac{3}{2}} + \ldots\ .\nn
\end{align}

\subsection{Near \texorpdfstring{$\zeta=\infty$}{TEXT}}\label{zetaNearInfnew}
Examining\vs{-5}
\be
\frac{1}{\zeta(v)}=-\frac{(v+1)^6(2v-3)^4}{(4v+3)^3(3v^2+2v-3)}
\ee
we have $v=-1$ and $v=3/2$ as the special points in this case.\\
1. $v=-1$, $(v+1)=R(\theta)e^{i\theta}$, multiplicity 6
\begin{align}
&R(\theta)=\frac{(2)^{\frac{1}{6}}}{(5)^{\frac{2}{3}}}
\left(\frac{|z_{23}|}{|z_{13}||z_{12}|}\right)^{\frac{1}{6}}\epsilon^{\frac{1}{6}}
+\frac{(2)^{\frac{1}{3}}(7)}{(5)^{\frac{7}{3}}}\cos(\theta)
\left(\frac{|z_{23}|}{|z_{13}||z_{12}|}\right)^{\frac{2}{6}}\epsilon^{\frac{2}{6}}\nn \\
& - \frac{(3)}{(2)^{\frac{3}{2}}(5)^{4}}(204\cos^2(\theta)-151) \left(\frac{|z_{23}|}{|z_{13}||z_{12}|}\right)^{\frac{3}{6}}\epsilon^{\frac{3}{6}} +\frac{(3440\cos^3(\theta)+2817\cos(\theta))}{(2)^{\frac{1}{3}}(3)(5)^{\frac{17}{3}}}
\left(\frac{|z_{23}|}{|z_{13}||z_{12}|}\right)^{\frac{4}{6}}\epsilon^{\frac{4}{6}} \nn \\
& +\frac{(256328\cos^4(\theta)-1637568\cos^2(\theta)+1047141)}{(2)^{\frac{25}{6}}(3)(5)^{\frac{22}{3}}}
\left(\frac{|z_{23}|}{|z_{13}||z_{12}|}\right)^{\frac{5}{6}}\epsilon^{\frac{5}{6}} \nn \\
& +\frac{(3)^3(47849\cos^5(\theta)-67870\cos^3(\theta)+152653\cos(\theta))}{(5)^9}
\left(\frac{|z_{23}|}{|z_{13}||z_{12}|}\right)^{\frac{6}{6}}\epsilon^{\frac{6}{6}} \nn \\
& +\Bigg( \frac{1675566496\cos^6(\theta)-10127492280\cos^4(\theta) +8264052540\cos^2(\theta)+636093405}{(2)^{\frac{35}{6}}(3)^2(5)^{\frac{32}{3}}} \nn \\
& - \frac{|z_{12}|}{|z_{23}|}\frac{\cos(6\theta+\phi_{12}-\phi_{23})}{(2)^{\frac{5}{6}}(3)(5)^{\frac{2}{3}}}\Bigg)
\left(\frac{|z_{23}|}{|z_{13}||z_{12}|}\right)^{\frac{7}{6}}\epsilon^{\frac{7}{6}}+ \ldots \ .
\end{align}
2. $v=3/2$, $(v-3/2)=R(\theta)e^{i\theta}$, multiplicity 4
\begin{align}
&R(\theta)=\frac{(3)^{\frac{9}{4}}}{(5)^{\frac{3}{2}}}
\left(\frac{|z_{23}|}{|z_{13}||z_{12}|}\right)^{\frac{1}{4}}\epsilon^{\frac{1}{4}}
+\frac{(3)^{\frac{3}{2}}(19)}{(5)^{4}}\cos(\theta)
\left(\frac{|z_{23}|}{|z_{13}||z_{12}|}\right)^{\frac{2}{4}}\epsilon^{\frac{2}{4}}\nn \\
& - \frac{(3)^{\frac{3}{4}}}{(2)(5)^{\frac{13}{2}}}(11669\cos^2(\theta)-6376) \left(\frac{|z_{23}|}{|z_{13}||z_{12}|}\right)^{\frac{3}{6}}\epsilon^{\frac{3}{4}} +\frac{(2)^3(150265\cos^3(\theta)-126127\cos(\theta))}{(5)^9}\nn\\
&\times\left(\frac{|z_{23}|}{|z_{13}||z_{12}|}\right)^{\frac{4}{4}}\epsilon^{\frac{4}{4}} -\Bigg( \frac{1717614641\cos^4(\theta)-1924954896\cos^2(\theta)+243473952}{(2)^{3}(3)^{\frac{3}{4}}(5)^{\frac{23}{2}}} \nn \\
&+ \frac{|z_{12}|}{|z_{23}|}\frac{(3)^{\frac{9}{4}}\cos(4\theta+\phi_{12}-\phi_{23})}{(2)^{2}(5)^{\frac{3}{2}}}\Bigg)
\left(\frac{|z_{23}|}{|z_{13}||z_{12}|}\right)^{\frac{5}{4}}\epsilon^{\frac{5}{4}}+ \ldots \ .
\end{align}

\section{Sewing together series and integrals} \label{HandoffConstants}

In this appendix we analyze the specific series used in section \ref{3pf534} to compute the perturbation integral \eqref{vintgral435}.  We proceed in the following way.  We have a list of locations, assumed to be on the real line, where the integrand goes to 0 or infinity by a real power law.  We list these in order from smallest to largest, i.e. the {\it real} $v_j$ obey $v_1<v_2<v_3\ldots$, and we shift to a variable $v$ to set $v_k=0$.  Thus, we consider the case of a holomorphic integral\vs{-5}
\be
I_{k}\equiv\!\int\! dv\, \prod_{j=1}^{k-1} (v-v_j)^{-b_j}\,v^{-b_k}\!\!\prod_{j=k+1}^{M}\! (v_j-v)^{-b_j}\ .
\ee
We note that $v_j-v\!<\!0$ for $j\!<\!k$ and $v_j-v\!>\!0$ for $j\!>\!k$.  Hence, we are clearly considering a case for the $k^{\rm th}$ gap between the $k^{\rm th}$ special point and the $(k+1)^{\rm th}$ special point, i.e. we choose each of the terms to be real on the interval $0<v<v_{k+1}$ when $v$ is real, defining the branches in this way.  One can rephrase the above integral as
\vs{-5}\begin{align}\label{appxLaur1}
&I_{k}=\prod_{j=1}^{k-1}(-v_j)^{-b_j}\prod_{j=k+1}^{M} (v_j)^{-b_j}\! \int dv \,
\prod_{j=1}^{k-1} (1-\Lambda_j v)^{-b_j}\, v^{-b_k}\!\!\prod_{j=k+1}^{M}\!(1-\Lambda_j v)^{-b_j} \\
& =\prod_{j=1}^{k-1}(-v_j)^{-b_j}\hs{-7}\prod_{j=k+1}^{M}\hs{-5} (v_j)^{-b_j}\!
\frac{v^{-b_k+1}}{-b_k+1}F_{D}^{(M)}\!
\bigg(-b_k+1;\frac{\{\vec{b}\}}{\{b_k\}};-b_k+2; \frac{\{\vec{\Lambda}^{{(k)}}\}}{\{\Lambda_k^{{(k)}}\}}v\bigg)
\!\equiv v^{-b_k+1}\, S_{k,\vec{v}^{(k)}}(v)\ ,\nn
\end{align}
where $1\le k\le M$, and $F_{D}^{(M)}$ is the Lauricella series\vs{-5}
\be
\hs{-4}F_{D}^{(M)}(a;\{b_k\};c;\{x_k\})=\hs{-10}\sum_{i_1,i_2,\cdots,i_{M}=0}^\infty\hs{-12}
\frac{(a)_{i_1+i_2+\cdots+i+i_M}(b_1)_{(i_1)} (b_2)_{(i_2)}\cdots(b_M)_{(i_M)}}
{(c)_{i_1+i_2+\cdots+i_M} (i_1)!(i_2)!\cdots(i_M)!}\;x_1^{i_1} x_2^{i_2}\cdots x_M^{i_M}\ ,\vs{-5}
\ee
and the vector $\vec{v}^{(k)}$ has entries
\vs{-5}\be\label{vecvk}
(\vec{v}^{(k)})_i=v_i-v_k\ ,
\ee
i.e. contains the locations of the special points, zeroed around the $k^{\rm th}$ special point. Furthermore, in \eqref{appxLaur1} we have defined\vs{-5}
\be
\Lambda_j=\frac{1}{v_j}\ ,\qquad\qquad \frac{1}{\Lambda_j}<\frac{1}{\Lambda_{j+1}}\ ,\vs{-10}
\ee
remembering that $1/\Lambda_{k}=v_k=0$.  We have also used a truncated notation where $\frac{\{\vec{b}\}}{\{b_k\}}$ is a list of $N$ of the $b_j$, skipping $b_k$, i.e.\vs{-5}
\be\label{bknotn}
\frac{\{\vec{b}\}}{\{b_{k}\}}=(b_1,b_2,\cdots,b_{k-1},b_{k+1},\cdots,b_{N+1}) \ .\vs{-5}
\ee
Similarly, the notation $\frac{\{\vec{\Lambda}^{{(k)}}\}}{\{\Lambda^{{(k)}}_k\}}v$ is a notation to give the $N$ arguments of the Lauricella series, $\Lambda_j(v-v_j)$, but skipping the $k^{\rm th}$ entry (which is ill defined), i.e.
\vs{-5}\be\vs{-5}\begin{split}\label{lknotn}
&\frac{\{\vec{\Lambda}^{{(k)}}\}}{\{\Lambda_k^{(k)}\}}(v-v_k)=\\
&\hs{10}\left(\Lambda_1^{(k)}(v-v_k),\Lambda_2^{(k)}(v-v_k),\cdots,\Lambda_{k-1}^{(k)}(v-v_k), 
\Lambda_{k+1}^{(k)}(v-v_k),\cdots,\Lambda_{N+1}^{(k)}(v-v_k)\right) \ .
\end{split}\ee
We have set a possible integration constant in \eqref{appxLaur1} to zero.  

We note that while the Lauricella series is studied elsewhere, we will not have much use for it, other than being a way of expressing the solution to the integral as a series.  Thus, we will often use the truncated notation $I_k=v^{-b_k+1}S_{k,\vec{v}^{(k)}}(v)$ to express this series solution.  As mentioned in the main text, it is equivalent to expanding all of the binomial terms using the binomial expansion, and integrating the expression.  For us, all that matters is that our case in the main text has overlapping radii of convergence for the various series, making it easy to analytically continue.  

We now set about establishing the relationship between the various series solutions expressed near each point.  We first consider the change of variables $q=v_{k+1}-v$, and find\vs{-5}
\vs{-5}\be
I_k=-\int \! dq\, \prod_{j=1}^{k-1}\, ((v_{k+1}-v_j)-q)^{-b_j}(v_{k+1}-q)^{-b_k}q^{-b_{k+1}}\!\!
\prod_{j=k+2}^{M} (v_j-v_{k+1}+q)^{-b_j}  \ .\vs{-5}
\ee
We next define 
\be
\ti{v}_j=v_{k+1}-v_j\ ,\qquad \ti{\Lambda}_j=\frac{1}{\ti{v}_j}\ , \qquad\qquad j\neq k+1\ ,\vs{-5}
\ee
and obtain
\vs{-5}{\begin{align}
I_k &=-\prod_{j=1}^{k}(\ti{v}_j)^{-b_j}\!\!\prod_{j=k+2}^{M}\!(-\ti{v}_j)^{-b_j}\!\int\! dq\, \prod_{j=1}^{k}
(1-\ti{\Lambda}_jq)^{-b_j}q^{-b_{k+1}}\!\! \prod_{j=k+2}^{M}\! 
(1-\ti{\Lambda}_j q)^{-b_j}\label{appxLaur2}\nn\\[-2pt]
&= \!-\!\prod_{j=1}^{k}(\ti{v}_j)^{-b_j}\hs{-8}\prod_{j=k+2}^{M}\hs{-5}
(-\ti{v}_j)^{-b_j} \frac{(v_{k+1}-v)^{-b_{k+1}+1}}{-b_{k+1}+1}\\[-5pt]
&\hs{70}\times F_{D}^{(M)}\!\Big(\!-\!b_{k+1}+1;\frac{\{\vec{b}\}}{\{b_{k+1}\}};-b_{k+1}+2;
\frac{\{\vec{\ti{\Lambda}}^{{(k)}}\}}{\{\ti{\Lambda}_k^{{(k)}}\}}(v_{k+1}-v)\Big)\ ,\nn 
\end{align}}
\hs{-4}where again we have suppressed a possible integration constant on both sides.  We note that $\ti{v}_j>0$ for $k<k+1$ and $\ti{v}_j<0$ for $k>k+1$, and so the real power is to be taken in both cases.  We have now performed the integral in two different ways. Hence, the expressions \eqref{appxLaur1} and \eqref{appxLaur2} may differ by at most a constant.  

Before relating them, though, we note that \eqref{appxLaur2} begins to look like the form of  $I_{k+1}$ with all of the special points shifted appropriately.  To make this more concrete, we recall that in \eqref{vintgral435} we are really considering a vector to use in the divergence theorem
\vs{-5}{\begin{align}\label{Vv_i}
V^v&=-\prod_{j=1}^{k}(\ti{v}_j)^{-b_j}\hs{-8}\prod_{j=k+2}^{M}\hs{-5}
(-\ti{v}_j)^{-b_j} \frac{(v_{k+1}-v)^{-b_{k+1}+1}}{-b_{k+1}+1}\nn\\[-8pt]
&\hs{70}\times F_{D}^{(N)}\Big(-b_{k+1}+1;\frac{\{\vec{b}\}}{\{b_{k+1}\}};-b_{k+1}+2;
\frac{\{\vec{\ti{\Lambda}}\}}{\{\ti{\Lambda}_k\}}(v_{k+1}-v)\Big) \\[-3pt]
&\hs{70}\times\, \prod_{j=1}^{k-1}\; (\bv-v_j)^{-b_j}\;\bv^{-b_k}\,
(v_{k+1}-\bv)^{-b_{k+1}}\hs{-4}\prod_{j=k+2}^{M}\! (v_j-\bv)^{-b_j}\ .\nn
\end{align}}

\vs{-10}\noindent Since the $v_j$ are all real, the above expression is well defined near the real line between $v_k=0<v<v_{k+1}$ and in this neighborhood all powers are taken to be real.  We note that the combination $(v_{k+1}-v)^{-b_{k+1}+1}(v_{k+1}-\bv)^{-b_{k+1}}$ suffers no branch cut when circling the point $v=v_{k+1}$ and so we may simply reverse the signs of these two terms to define $V^v$, paying attention to the extra power on the holomorphic side, by continuing $V^v$ to the real axis with $v>v_{k+1}$.  Along with the substitutions $v_j'=-\ti{v}_j$ and $\Lambda_j'=-\ti{\Lambda}_j$, we find that for real $v>v_{k+1}$ the function continues to
\vs{-5}{\begin{align}\label{Vv}
&V^{v}=\prod_{j=1}^{k}(-{v}_j')^{-b_j}\hs{-5}\prod_{j=k+2}^{M}\hs{-3}({v}_j')^{-b_j}
\frac{(v-v_{k+1})^{-b_{k+1}+1}}{-b_{k+1}+1}\nn\\
&\times F_{D}^{(M)}\Big(-b_{k+1}+1;\frac{\{\vec{b}\}}{\{b_{k+1}\}};-b_{k+1}+2;
\frac{\{\vec{{\Lambda}}'\}}{\{{\Lambda}_k'\}}(v-v_{k+1})\Big)\\
& \times \prod_{j=1}^{k-1}\;(\bv-v_j)^{-b_j}\;\bv^{-b_k}(\bv-v_{k+1})^{-b_{k+1}}\hs{-4}\prod_{j=k+2}^{M} (v_j-\bv)^{-b_j}\nn\\
&=(v-v_{k+1})^{-b_{k+1}+1} S_{k+1,\vec{v}'^{(k+1)}}(v-v_{k+1})\!
\prod_{j=1}^{k-1} (\bv-v_j)^{-b_j}\;\bv^{-b_k}\;(\bv-v_{k+1})^{-b_{k+1}}\hs{-6}
\prod_{j=k+2}^{M}\hs{-4} (v_j-\bv)^{-b_j}\ ,\nn
\end{align}}
\vs{-15}

\noindent where the zeros for $S_{k+1,\vec{v}'^{(k+1)}}$ are the appropriate shifted locations of special points $v'_j=v_j-v_{k+1}$.

\begin{figure}[t!]
\begin{center}
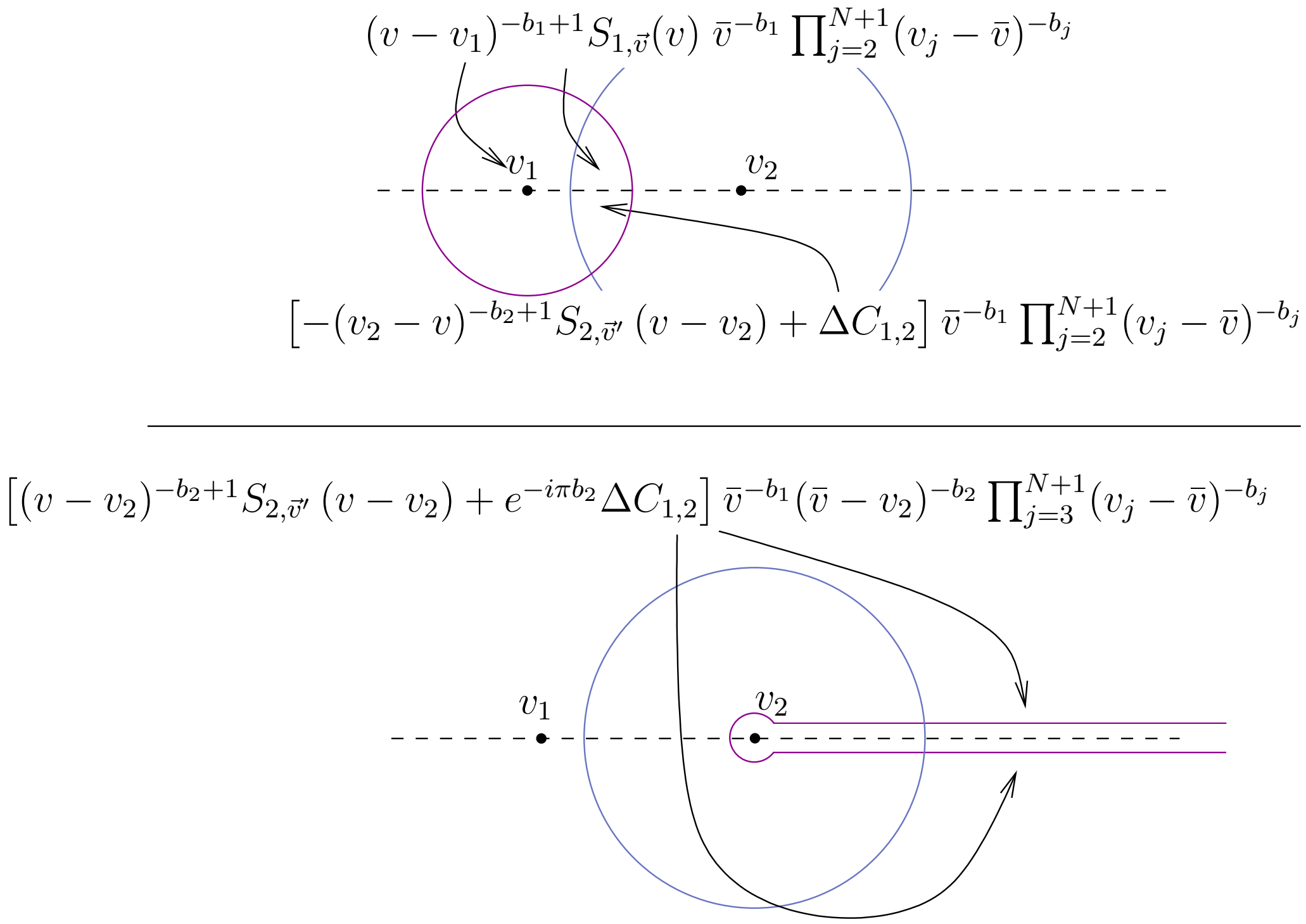
\caption{The first diagram shows the radii of convergence for the series based at $v_1$ and $v_2$.  A specific choice of constant $\Delta C_{1,2}$ must be made to have the integrals agree in overlap.  This constant leads to a discontinuity in the vector $V^v$ used in the divergence theorem above and below the real axis beyond $v=v_2$, shown in the second diagram.  The blue circle in the second diagram represents the function $(v-v_2)^{-b_2+1}S_{2,\vec{v}'}(v-v_2)\bv^{-b_1}(\bv-v_2)^{-b_2} \prod_{j=3}^{M} (v_j-\bv)^{-b_j}$ which must now be analytically continued to $v_3$ and beyond.  The purple double line in the second diagram represents the constant $\Delta C_{1,2}$. \label{Handoff1}}
\end{center}
\end{figure}

Using \eqref{appxLaur1} and \eqref{Vv}, we obtain
\vs{-5}\be
v^{-b_k+1} S_{k,\vec{v}^{(k)}}(v)=-(v_{k+1}-v)^{-b_{k+1}+1} 
S_{k+1,\vec{v}'^{(k+1)}}(v-v_{k+1})+ \Delta C_{k,k+1} \vs{-5}
\ee
for the interval $v_k=0<v<v_{k+1}$.  We have named the constant that the functions may differ by as $\Delta C_{k,k+1}$. The constants that appear as the differences will be important for determining the integral over the regulated domain.  To see how they give the final result, we consider the first case in the series of integrals
\vs{-5}\be
I_{1}=\int \!dv\; v^{-b_1}\prod_{j=2}^{M} (v_j-v)^{-b_j}=v^{-b_1+1} S_{1,\vec{v}^{(1)}}(v)\ ,\vs{-10}
\ee
where $\vec{v}^{(k)}$ is defined in \eqref{vecvk}. The integral $I_1$ corresponds to the vector
\vs{-5}\be
V^v=v^{-b_1+1} S_{1,\vec{v}^{(1)}}(v) \; \bv^{-b_1}\prod_{j=2}^{M} (v_j-\bv)^{-b_j} \ .\vs{-5}
\ee
We take this as our basis to define which integration constants should be taken elsewhere in the complex plane. Using the overlapping radii of convergence between $v=v_{1}=0$ and $v=v_{2}$, we have
\vs{-10}\be\label{appxVqFirstShift}
V^v=\left(-(v_{2}-v)^{-b_2+1} S_{2,\vec{v}^{(2)}}(v-v_2)+\Delta C_{1,2}\right) \; \bv^{-b_1}(v_2-\bv)^{-b_2}
\prod_{j=3}^{M} (v_j-\bv)^{-b_j} \ .\vs{-5}
\ee
The term involving $S_{2,\vec{v}^{(2)}}$ is periodic around $v=v_2$, however, the term involving $\Delta C_{1,2}$ is not.  When continuing to $v$ real but $v>v_2$, $V^v$ continues to
\vs{-8}\be\vs{-12}\begin{split}
V^v& =(v-v_{2})^{-b_2+1} S_{2,\vec{v}^{(2)}}(v-v_2) \; \bv^{-b_1}(v_2-\bv)^{-b_2}
\prod_{j=3}^{M} (v_j-\bv)^{-b_j}\\[-10pt]
 &\hs{150}+\Delta C_{1,2}\;\bv^{-b_1}e^{-i\pi b_2} (\bv-v_2)^{-b_2}\prod_{j=3}^{M} (v_j-\bv)^{-b_j}\ ,
\end{split}\ee
where the branch is to be read as
\vs{-5}\be\vs{-5}\begin{split}
&v= v_2 + Re^{i\phi}  \;\;\rightarrow (v-v_2)^{-b_2}=R^{-b_2}e^{-i\phi b_2}, \qquad\;\, \phi \in [0..2\pi)\ ,\\
&\bv= v_2 + Re^{-i\phi} \rightarrow (\bv-v_2)^{-b_2}=R^{-b_2}e^{i\phi b_2}, \qquad\quad \phi \in [0..2\pi)\ ,
\end{split}\ee
guaranteeing that $V^v$ is real on the real $v$ axis between $v=v_1=0$ and $v=v_2$.  Above and below the real line between $v=v_2$ and $v=v_3$ we have
\vs{-5}\be\vs{-10}\begin{split}
& \lim_{\delta\rightarrow 0} \big(V^v(v=x+i\delta)-V^v(v=x-i\delta)\big) \\[-8pt]
&\qquad  = (-2i)\sin(\pi b_2)\,\Delta C_{1,2}\; x^{-b_1}(x-v_2)^{-b_2} \prod_{j=3}^{M} (v_j-x)^{-b_j}
\qquad \mbox{for} \qquad v_2<x<v_3 \ .
\end{split}\ee
See figure \ref{Handoff1}.

As we go around the other points, we continue to pick up phases. We find (for real $x$)
\vs{-5}\begin{align}
& \lim_{\delta\rightarrow 0} \big(V^v(v=x+i\delta)-V^v(v=x-i\delta)\big)_{\Delta C_{1,2}} \\[-7pt]
& \qquad  = (-2i)\sin\Big(\pi \sum_{j=2}^k b_j\Big)\,\Delta C_{1,2}\; \prod_{j=1}^k\, (x-v_j)^{-b_j}\!\prod_{j=k+1}^{M} (v_j-x)^{-b_j}
\qquad \mbox{for} \quad v_k<x<v_{k+1}  \ ,\nn
\end{align}
where we have used the extra subscript to the right of the limit to indicate that we are simply picking off the part of the contribution proportional to $\Delta C_{1,2}$. However, this only accounts for the constant ``hand off'' in the patch between the first and second special points.  The remaining term
\vs{-15}\be
V_{(2)}^v =(v-v_{2})^{-b_2+1} S_{2,\vec{v}^{(2)}}(v-v_{2}) \;
\bv^{-b_1}(v_2-\bv)^{-b_2}\prod_{j=3}^{M} (v_j-\bv)^{-b_j}\vs{-10}
\ee
is well-defined for $v$ near the real line and $v_2<v<v_3$.  Continuing to $v>v_3$, it picks up a constant term
\vs{-15}\be
V_{(2)}^v =(-(v_{3}-v)^{-b_3+1} S_{3,\vec{v}^{(3)}}(v-v_3)+\Delta C_{2,3}) \; \bv^{-b_1}(v_2-\bv)^{-b_2}\prod_{j=3}^{M}(v_j-\bv)^{-b_j}\ .\vs{-5}
\ee
By the same argument, we find that the contribution from $\Delta C_{2,3}$ is\vs{-5}
\begin{align}
& \lim_{\delta\rightarrow 0} \big(V^v(v=x+i\delta)-V^v(v=x-i\delta)\big)_{\Delta C_{2,3}} \\[-4pt]
& \qquad  = (-2i)\sin\Big(\pi \sum_{j=3}^k b_j\Big)\Delta C_{2,3}\;\prod_{j=1}^k\, (x-v_j)^{-b_j} \prod_{j=k+1}^{M} (v_j-x)^{-b_j}\ ,
\qquad \mbox{for} \quad v_k<x<v_{k+1}  \ . \nn
\end{align}

\begin{center}
\begin{figure}[ht!]
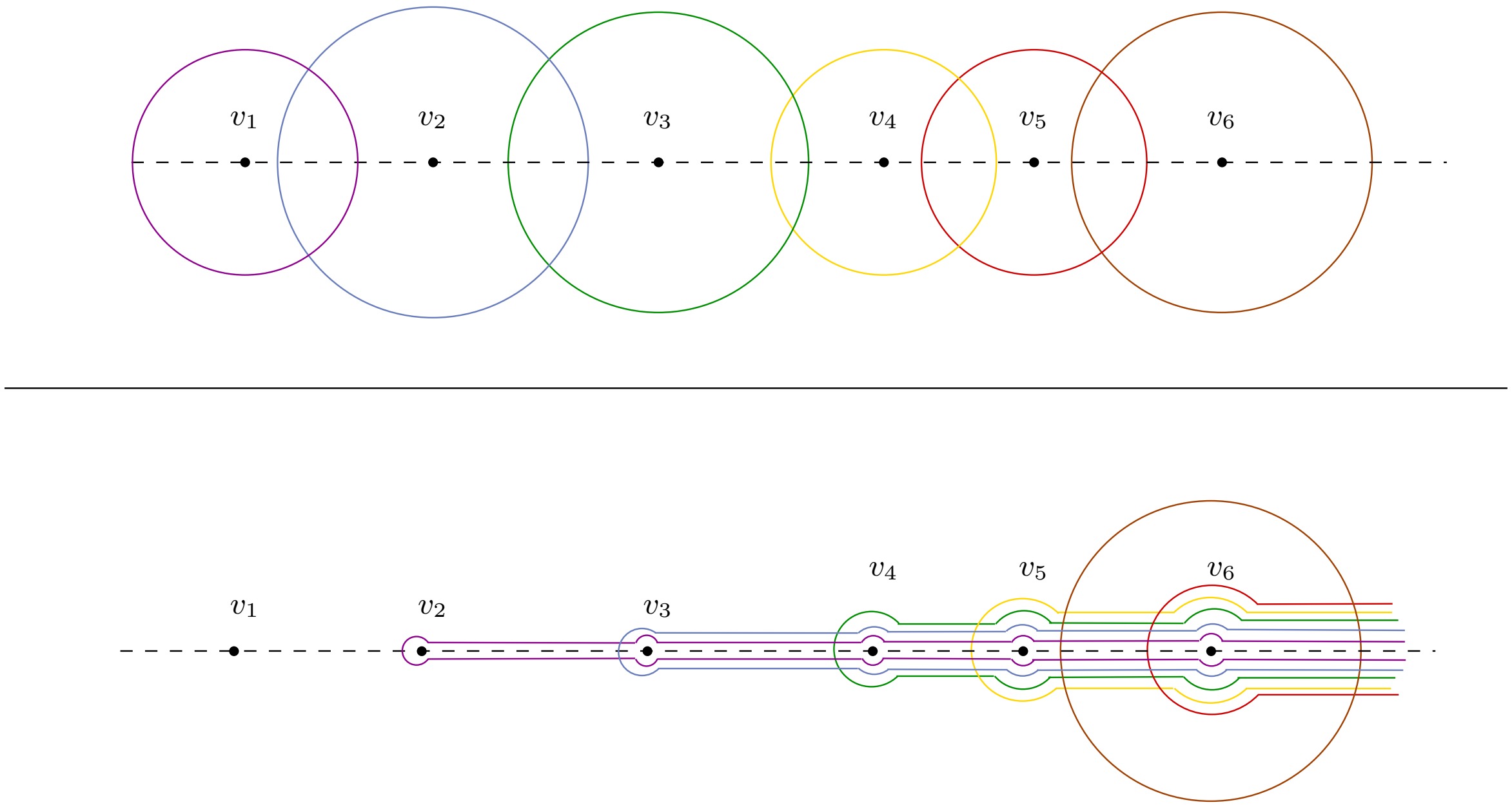
\caption{In the first part of the diagram, we show the radii of convergence for the various series based at the points $v_j$.  The constants that are enforced by analytic continuation lead to discontinuities above and below the real line, represented by the double lines in the second part of the diagram. \label{Handoff2}}
\end{figure}
\end{center}

\vs{-5}We can now read the general pattern, and observe that
\vs{-5}\be
\lim_{\delta\rightarrow 0} (V^v(v=x+i\delta)-V^v(v=x-i\delta))_{\Delta C_{p,p+1}}= 0 \quad \mbox{for} \quad x< v_{p+1}\ ,\vs{-10}
\ee
and
\vs{-5}\begin{align}
& \lim_{\delta\rightarrow 0} \big(V^v(v=x+i\delta)-V^v(v=x-i\delta)\big)_{\Delta C_{p,p+1}}   \\[-4pt]
&  = (-2i)\sin\Big(\pi \kern-0.5em\sum_{j=p+1}^k \kern-0.5em b_j\Big)\Delta C_{p,p+1} \prod_{j=1}^k (x-v_j)^{-b_j} \prod_{j=k+1}^{M} (v_j-x)^{-b_j}
\quad  \mbox{for} \quad v_{p+1}\leq v_k<x<v_{k+1}  \ . \nn
\end{align}
Therefore, the contribution along the branch cut between $v_k$ and $v_{k+1}$ by the divergence theorem is given by the integral along $x$ between $v_k$ and $v_{k+1}$ (keeping in mind $k\geq 2$)\vs{-5}
\be
 I_{{\rm cut},k,k+1}=2 \sum_{p=1}^{k-1} C_{p,p+1}\sin\Big(\pi \sum_{j=p+1}^k b_j\Big)\!
 \int_{x_{\rm min}\gtrsim v_{k}}^{x_{\rm max}\lesssim v_{k+1}}\!\! dx \; \prod_{j=1}^k\, (x-v_j)^{-b_j}\!\prod_{j=k+1}^{M} (v_j-x)^{-b_j}\ .\vs{-5}
\ee
See figure \ref{Handoff2}. Patching on to the point at infinity is better left to explicit examples, and so we refer back to the main text.  In this case, one will also need the constant $C_{M,\infty}$, similar to the above. 

\vs{-35}So far have focused on the cuts.  However, we must also address the endpoints of the cuts, as well as the arcs around the special points $v_j$.  For the time being, we consider the simplified patch in each case, where the excisions are all of the form $|v-v_i|=\delta_i$, and $\delta_i$ depends on the $|z_{ij}|$ and $\epsilon$ to some power. Let us first examine the part of the excision above the real $v$ line near the $k^{\rm th}$ point.  Here, we will generally have $V^v$ as
\vs{-10}\begin{align}
V^v&=(v-v_k)^{-b_k+1} \left[S_{k,\vec{v}^{(k)}}(v-v_k)\right] \prod_{j=1}^{k-1} (\bv-v_j)^{-b_j} (\bv-v_k)^{-b_k}
\prod_{j=k+1}^{M} (v_j-\bv)^{-b_j} \nn \\[-5pt]
&  + \sum_{j=1}^{k-1}\Delta C_{j,j+1}e^{\left(-i\sum_{i=j+1}^k b_i \pi\right)}
\prod_{j=1}^{k-1} (\bv-v_j)^{-b_j} (\bv-v_k)^{-b_k} \prod_{j=k+1}^{M} (v_j-\bv)^{-b_j}\ ,
\end{align}
where $v^{(k)}_j=v_j-v_k$, empty products should be read as 1, empty sums should be read as 0, and branches are chosen such that powers of linear functions of $v$ and $\bv$ on the real line on the interval $v_k<v<v_{k+1}$ are taken to be real.  Inserting\vs{-5}
\be
v=v_k+\delta_k e^{i\theta}, \qquad \bv=v_k+\delta_k e^{-i\theta}\ ,\vs{-5}
\ee 
we find that on the excision, with the choice of branch structure, the integration gives\vs{-5}
\vs{-5}\begin{align}\label{Vvcont}
&\int i V^v d\bv =\!\!\int d\theta \delta_k^{-2b_k+2}\left[S_{k,\vec{v}^{(k)}}
(\delta_k e^{i\theta})\right]\prod_{j=1}^{k-1} (\delta_k e^{-i\theta}-v_j^{(k)})^{-b_j}\!
\prod_{j=k+1}^{N+1} (v_j^{(k)}-\delta_k e^{-i\theta})^{-b_j}  \\[-3pt]
&+ \int d\theta \delta_k^{-b_k+1} e^{i(b_k-1)\theta}\sum_{j=1}^{k-1}\Delta C_{j,j+1}\;
e^{\left(-i\sum_{i=j+1}^k b_i \pi\right)}\prod_{j=1}^{k-1} (\delta_k e^{-i\theta}-v_j^{(k)})^{-b_j}\!\!
\prod_{j=k+1}^{N+1} (v_j^{(k)}-\delta_k e^{-i\theta})^{-b_j} \ .\nn
\end{align}
We seek the $\epsilon^0$ term, which is the same as finding the $(\delta_k)^0$ term.  In the term involving the $\Delta C_{j,j+1}$, we observe that the form of the power series is $\delta_k^{-b_k+1}$ times an integer power series in $\delta_k$.  In cases where $b_k$ is non-integer, these terms do not contain a constant $(\delta_k)^0$ term, and so contain no $\epsilon^0$ term, and so can be dropped.

Similarly, the integral on the first line of \eqref{Vvcont} is a power series of the form $(\delta_k)^{-2b_k+2}$ times an integer power series in $\delta_k$.  This will only have a $(\delta_k)^0$ term in the case where $-2b_k+2$ is an integer, i.e. $b_k$ is integer or half integer. Setting $-2b_k+2\!=\!-n$, we find that $n$ must be a non-negative integer to have a $(\delta_k)^0$ term.  This term must be integrated over the arc from $\theta=-\pi$ to $\theta=0$ above the real line, and from $\theta=0$ to $\theta=-\pi$ below the real line.  This amounts to an integration from $\theta=-\pi$ to $\theta=\pi$, or a full integral over $\theta$ in the clockwise direction, and requires that the total Fourier mode must be zero.  We consider taking $\left[S_{k,\vec{v}^{(k)}}(\delta_k e^{i\theta})\right]$ at order $(\delta_k)^{m_s}e^{im_s\theta}$, and a term from $\prod_{j=1}^{k-1} (\delta_k e^{-i\theta}-v_j^{(k)})^{-b_j}\prod_{j=k+1}^{M} (v_j^{(k)}-\delta_k e^{-i\theta})^{-b_j} $ at order $(\delta_k)^{m_p}e^{-im_p\theta}$, such that $m_s+m_p=n$ and $m_s-m_p=0$.  Thus, $2m_s=n$ and so $n$ must be even, in which case $2b_k$ must be even, i.e. $b_k$ must be a positive integer. 

All in all, we conclude that only terms with $b_k$ a positive integer can contribute.  For $b_k=1$, this is a bit problematic, and will lead to log type divergences, however, this is not a case we encounter in the main text.  This is expected because any would-be log corrections, coming from the change to the conformal dimensions in 3-point functions, multiply a structure constant which is zero at leading order.  For cases of non-integer $b_k$, the contours around the excisions do not contribute to the $\epsilon^0$ term for the simplified domain, and this covers most of the cases in the main text.  

The correction to the simplified domain follows a similar pattern.  To calculate them, we consider the $v-v_k=R(\theta)e^{i\theta}$ contours, which determine the excision order by order in $\delta_k$
\vs{-5}\be
R(\theta)=\delta_k(1+\delta_k r_1(\theta)+\delta_k^2 r_2(\theta)+ \cdots) \ .\vs{-5}
\ee     
For the excision near $v_k$, we find
\vs{-5}\begin{align}
&\int_{{\rm cor},k}\!\! d^2 v\, \prod_{j=1}^{k-1}\, (v-v_j)^{-b_j} (v-v_k)^{-b_k}\!\!\prod_{j=k+1}^{M}\!
(v_j-v)^{-b_j}\prod_{j=1}^{k-1}\, (\bv-v_j)^{-b_j} (\bv-v_k)^{-b_k}\!\! 
\prod_{j=k+1}^{M}\!(v_j-\bv)^{-b_j} \nn \\[-3pt]
&= 2\int_{0}^{2\pi} d\theta \int_{\delta_k}^{R(\theta)}\hs{-5}dr\;r^{1-2b_k}\hs{-5}
\prod_{j=1,j\neq k}^{M}\! \left(r^2-2rv_j^{(k)}r\cos(\theta)+(v_j^{(k)})^2\right)^{-b_j} \ .
\end{align}
Since $r$ is small over the entire integration range, we may expand the integrand in powers of $r$, and integrate.  This will give terms of the form $r^{-2b_k+2+n}$. Evaluating at the end points yields terms like 
\vs{-5}\be
R(\theta)^{{-2b_k+2+n}}-\delta_k^{-2b_k+2+n}=\delta_k^{-2b_k+2+n}
\left((1+\delta_k r_1(\theta)+\delta_k^2 r_2(\theta)+\cdots)^{-2b_k+2+n}-1\right) \ .\vs{-5}
\ee
In cases when $-2b_k$ is not an integer, a $(\delta_k)^0$ term never appears, and so there is no $\epsilon^0$ term.  When $-2b_k+2+n$ is an integer, it must be a negative integer $-m$, and so we must expand the function $\left((1+\delta_k r_1(\theta)+\delta_k^2 r_2(\theta)+\cdots)^{-2b_k+2+n}-1\right)$ to $m^{\rm th}$ order, and then perform the $\theta$ integral to obtain the $\epsilon^0$ piece.  In cases where $-2b_k+2+n=-1$, we get log terms. However, $\ln(R(\theta)/\delta_k)=0+\cdots$ is still a power series expansion in $\delta_k$ with only positive powers, and so may be dropped.

We must next analyze the remaining integrals along the cuts for the simplified domain, namely,
\vs{-10}\be
\int_{v_{k}+\delta_{k}}^{v_{k+1}-\delta_{k+1}}\!\! dx \; \prod_{j=1}^k\, (x-v_j)^{-b_j}\!\! 
\prod_{j=k+1}^{M} (v_j-x)^{-b_j}\vs{-5}
\ee
and find the $\epsilon^0$ piece.  Since this integral is of the same form as before, we find a series solution near $x=v_k$
\vs{-5}\be
\int_{v_{k}+\delta_{k}}^{v_{k+1}-\delta_{k+1}}\!\! dx \; \prod_{j=1}^k\, (x-v_j)^{-b_j}\!\!
\prod_{j=k+1}^{M} (v_j-x)^{-b_j}
\!=\! \left[(x-v_k)^{-b_k+1}S_{k,\vec{v}^{(k)}}(x-v_k)\right]_{{v_{k}+\delta_{k}}}^{v_{k+1}+\delta_{k+1}} \ .\vs{-5}
\ee
The bottom bound is easy to analyze because the power series is adapted to this point. The top bound we ``hand off'' using the constants that patch the regions together, and obtain
\vs{-5}\begin{align}
&\int_{v_{k}+\delta_{k}}^{v_{k+1}-\delta_{k+1}}\!\! dx \; \prod_{j=1}^k\, (x-v_j)^{-b_j}\!\! \prod_{j=k+1}^{M} (v_j-x)^{-b_j}  \\
&= -(\delta_{k+1})^{-b_{k+1}+1}S_{k+1,\vec{v}^{(k+1)}}(-\delta_{k+1})+\Delta C_{k,k+1}-(\delta_k)^{-b_k+1}S_{k,\vec{v}^{(k)}}(\delta_k){{v_{k}+\delta_{k}}}^{v_{k+1}+\delta_{k+1}} \ . \nn
\end{align}

\vs{-10}\noindent We again see that the power series in $\delta_k$ and $\delta_{k+1}$ do not have $\epsilon^0$ terms unless $b_k$ or $b_{k+1}$ is a positive integer: when neither are positive integers, the above simply collapses to $\Delta C_{k,k+1}$.  The only case in the main text where we face a positive integer $b_k$ is in section \ref{3pf235}.  By choosing the $q$ variable and integrating from $q=0$, the integral has not yet picked up a discontinuity across the real $q$ axis by the time $q=2/5$ is reached: an integer $b_2=2$ does not introduce any discontinuity, and so the would-be integral in section \ref{3pf235} of the above form simply has a coefficient of 0 because no discontinuity is present.  This is the main reason we use the $q$ variable for section \ref{3pf235}.  

All in all, we see that most of the terms in the main text simply cannot contribute: the power series in the corrections simply do not ``line up'' with having an $\epsilon^0$ term.  The only cases which need special attention are cases when $b_k$ is a positive integer when looking at the simplified domain, and $2b_k$ is a positive integer for the corrections to the simplified domain.

\small\baselineskip=.87\baselineskip
\bibliographystyle{utphys}
\bibliography{3ptExample.bib}

\end{document}